\pdfoutput=1

\documentclass{article}

\usepackage[table]{xcolor}
\usepackage{microtype}
\usepackage{graphicx}
\usepackage{booktabs}
\usepackage{array}
\usepackage{multirow}
\usepackage{enumitem}
\usepackage[libraries=none]{gradbars}
\usepackage{xurl}
\usepackage{hyperref}

\usepackage[preprint]{icml2026}

\usepackage{amsmath}
\usepackage{amssymb}
\usepackage{mathtools}
\usepackage{amsthm}

\definecolor{sagehighlight}{HTML}{E5F1EF}

\gradbarsstyle{icmlcs}{preset=paper, width=9.5mm, height=1.15ex, min=48, max=70, label=none, baseline=center, theme=blue}
\gradbarsstyle{icmlmmlu}{preset=paper, width=9.5mm, height=1.15ex, min=32, max=58, label=none, baseline=center, theme=blue}
\gradbarsstyle{icml7b}{preset=paper, width=10.5mm, height=1.15ex, min=79.5, max=83.0, label=none, baseline=center, theme=blue}
\gradbarsstyle{icmltime}{preset=paper, width=8.5mm, height=1.15ex, min=0, max=385, label=none, baseline=center, better=lower, thresholds={50,150}}
\gradbarsstyle{icmlwire}{preset=paper, width=8.5mm, height=1.15ex, min=0, max=390, label=none, baseline=center, better=lower, thresholds={80,150}}
\gradbarsstyle{icmlnll}{preset=paper, width=12mm, height=1.15ex, min=0.20, max=1.10, label=none, baseline=center, theme=teal}
\gradbarsstyle{icmlgsm}{preset=paper, width=14mm, height=1.2ex, min=15, max=46, label=none, baseline=center, theme=blue}
\gradbarsstyle{icmlerr}{preset=paper, width=14mm, height=1.2ex, min=0, max=0.42, label=none, baseline=center, better=lower, thresholds={0.18,0.28}}

\theoremstyle{plain}
\newtheorem{theorem}{Theorem}[section]
\newtheorem{proposition}{Proposition}[section]
\newtheorem{lemma}{Lemma}[section]
\newtheorem{corollary}{Corollary}[section]
\newtheorem{assumption}{Assumption}[section]
\theoremstyle{remark}
\newtheorem{remark}{Remark}[section]

\usepackage[capitalize,noabbrev]{cleveref}
\crefname{theorem}{Theorem}{Theorems}
\Crefname{theorem}{Theorem}{Theorems}
\crefname{proposition}{Proposition}{Propositions}
\Crefname{proposition}{Proposition}{Propositions}
\crefname{lemma}{Lemma}{Lemmas}
\Crefname{lemma}{Lemma}{Lemmas}
\crefname{corollary}{Corollary}{Corollaries}
\Crefname{corollary}{Corollary}{Corollaries}
\crefname{assumption}{Assumption}{Assumptions}
\Crefname{assumption}{Assumption}{Assumptions}
\crefname{remark}{Remark}{Remarks}
\Crefname{remark}{Remark}{Remarks}

\renewcommand{\algorithmicrequire}{\textbf{Input:}}
\renewcommand{\algorithmicensure}{\textbf{Output:}}

\newcommand{\method}{\textnormal{\textsc{Dual-EF}}}
\newcommand{\methodr}{\textnormal{\textsc{Dual-EF-R}}}
\newcommand{\cfodelta}{\textnormal{\textsc{CFO-Delta}}}
\newcommand{\R}{\mathbb{R}}
\newcommand{\E}{\mathbb{E}}
\newcommand{\vecop}{\operatorname{vec}}
\newcommand{\clip}{\operatorname{clip}}
\newcommand{\rank}{\operatorname{rank}}
\newcommand{\range}{\operatorname{range}}
\newcommand{\rowsp}{\operatorname{row}}

\setlist[itemize]{leftmargin=*,itemsep=1pt,topsep=2pt,parsep=0pt}
\setlist[enumerate]{leftmargin=*,itemsep=1pt,topsep=2pt,parsep=0pt}

\icmltitlerunning{On the Observability of Heterogeneous Federated LoRA under Secure Aggregation}
\AtBeginDocument{\hypersetup{pdfsubject={Preprint}, pdfauthor={Shuai Wang, Zuobin Ying, Youliang Tian, Qiuxian Li, Renwan Bi, Jinbo Xiong, Fenghua Li, and Shouling Ji}}}

\begin{document}

\twocolumn[
\icmltitle{On the Observability of Heterogeneous Federated LoRA under Secure Aggregation via Tangent-Space Error Feedback}

\begin{icmlauthorlist}
\icmlauthor{Shuai Wang}{gzu}
\icmlauthor{Zuobin Ying}{cityum}
\icmlauthor{Youliang Tian}{gzu}
\icmlauthor{Qiuxian Li}{gzu}\\
\icmlauthor{Renwan Bi}{mju}
\icmlauthor{Jinbo Xiong}{fjut}
\icmlauthor{Fenghua Li}{iie}
\icmlauthor{Shouling Ji}{zju}
\end{icmlauthorlist}
\icmlaffiliation{gzu}{Guizhou University, Guiyang, China}
\icmlaffiliation{cityum}{City University of Macau, Macau, China}
\icmlaffiliation{mju}{Minjiang University, Fuzhou, China}
\icmlaffiliation{fjut}{Fujian University of Technology, Fuzhou, China}
\icmlaffiliation{iie}{Institute of Information Engineering, Chinese Academy of Sciences, Beijing, China}
\icmlaffiliation{zju}{Zhejiang University, Hangzhou, China}
\icmlcorrespondingauthor{Youliang Tian}{yltian@gzu.edu.cn}
\icmlkeywords{Federated Learning, Low-Rank Adaptation, Secure Aggregation, Error Feedback, Heterogeneous Ranks}

\vskip 0.12in
]

\printAffiliationsAndNotice{}

\begin{abstract}
Single-invocation, fixed-width additive secure aggregation (SecAgg) imposes an observability boundary on heterogeneous-rank federated LoRA: which product-space updates can be measured linearly without exposing client ranks, and when can omitted directions re-enter the global adapter? Factor averaging incurs bilinear cross-client errors, pre-product masking leaves non-canceling cross-terms, two-stage sketches abort under inter-stage dropout, and oblique sketches amplify low-bit noise via pseudoinverses. We propose \method{}, pairing a static frozen-tail Common Function Origin (\cfodelta{}) with orthonormal tangent aggregation and dual-sided error feedback in one SecAgg call. Truncated-SVD alignment bounds sub- and equal-rank normal residuals by $O(H^2\eta_{\mathrm{loc}}^2)$ while super-rank slots admit first-order normal innovation. On regular rounds after bootstrap, clients upload orthonormal tangent projections at $1.00\times$ the rank-$k$ interface with unit fixed-basis perturbation gain ($\kappa{=}1.0$, zero inversion), while private normal caches and a server truncation buffer carry omitted directions across rounds. We prove full-participation conservation and partial-participation drift, a fixed-width linear observability bound ($\le k^2$ normal dimensions) with an unobservable kernel trajectory and conditional $L$-step release contraction, and conditional Riemannian tangent stationarity under idealized local SGD. Experiments on Qwen2.5-1.5B, OpenChat-3.5-7B, and native Flower \texttt{SecAgg+} verify competitive utility at lower SecAgg upload, matched $8$-bit accuracy at $61\%$ less upload than shrunk sketches, and stronger dropout resilience.
\end{abstract}

\section{Introduction}
\label{sec:introduction}

\begin{figure*}[!t]
\centering
\includegraphics[width=0.58\textwidth]{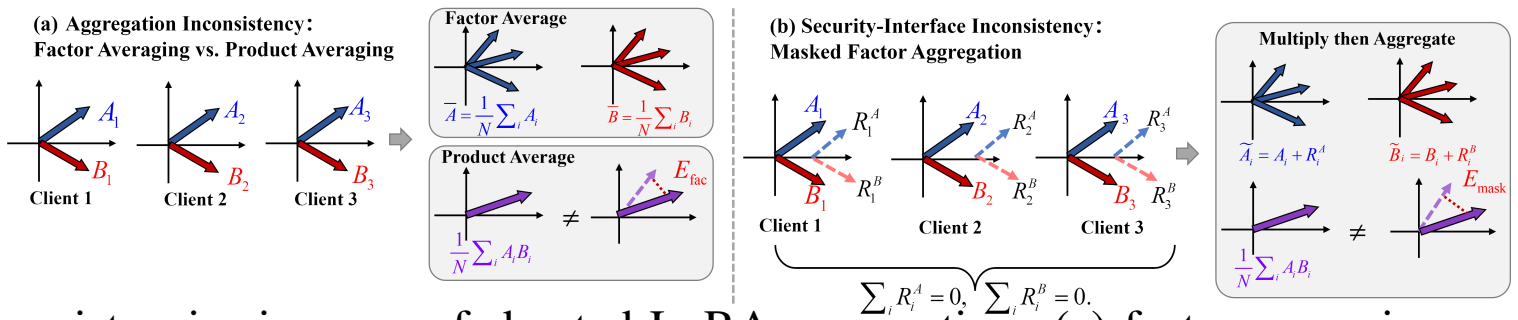}
\vspace{-10pt}
\caption{Two coupled inconsistencies in secure federated LoRA aggregation: (a) factor averaging error $E_{\mathrm{fac}}$ \eqref{eq:intro-factor-error}; (b) pre-product factor-mask cross-terms $E_{\mathrm{mask}}$ \eqref{eq:intro-mask-error}.}
\label{fig:AggError}
\vspace{-11pt}
\end{figure*}

Federated fine-tuning adapts a pretrained model across decentralized clients without sharing raw data \citep{mcmahan2017fedavg}. Because full LLM fine-tuning exceeds device budgets \citep{brown2020language,xu2024fwdllm}, LoRA \citep{hu2021lora,houlsby2019parameter,lester2021power} adapts each weight as $W_0 + BA$ with $B \in \R^{d^o \times r}$, $A \in \R^{r \times d^i}$, and $r \ll \min(d^o, d^i)$, letting devices choose heterogeneous ranks $r_i$ \citep{cho2024hetlora,fang2025federated} that break FedAvg's uniform layout. Deployed platforms such as Gboard \citep{bonawitz2019towards,xu2023gboard,bonawitz2017secagg} and enterprise LLM tuning \citep{openai2024finetuning}, alongside adapter reconstruction attacks \citep{msrc2023sas,petrov2024dager,chen2026reconstructing}, require aggregate-only visibility together with unequal ranks, exposing two coupled interface inconsistencies (\cref{fig:AggError}).

As shown in \cref{fig:AggError}, factor-wise averaging \citep{zhang2024fedit} deviates from $\sum_i \alpha_i B_i A_i$ by an \emph{aggregation inconsistency} $E_{\mathrm{fac}} := (\sum_i \alpha_i B_i)(\sum_j \alpha_j A_j) - \sum_i \alpha_i B_i A_i$:
\begin{equation}
E_{\mathrm{fac}} = \sum_{i \neq j} \alpha_i \alpha_j B_i A_j + \sum_i (\alpha_i^2 - \alpha_i) B_i A_i,
\label{eq:intro-factor-error}
\end{equation}
persisting at equal ranks via rotational non-identifiability $BA = (B\mathcal{T})(\mathcal{T}^{-1}A)$ and worsening under zero-padding, while freezing $A$ \citep{sun2024ffalora} restricts the trainable subspace. Simultaneously, pre-product SecAgg \citep{bonawitz2017secagg,liu2022sash} with zero-sum masks $\sum_i R_i^A = \sum_i R_i^B = 0$ leaves $\sum_i (B_i{+}R_i^B)(A_i{+}R_i^A) - \sum_i B_i A_i = E_{\mathrm{mask}}$, a \emph{security-interface inconsistency}
\begin{equation}
E_{\mathrm{mask}} = \sum_i \big(B_i R_i^A + R_i^B A_i + R_i^B R_i^A\big),
\label{eq:intro-mask-error}
\end{equation}
requiring linear measurements of locally paired products without dense $d^o \times d^i$ uploads.

Existing methods satisfy only subsets of these goals (\cref{sec:related-work}): plaintext aggregators \citep{wang2024flora,bai2024flexlora} expose factors, SecAgg factor schemes \citep{fang2025federated,zhang2026fedrot,singhal2025fedsb} upload $r_{\max}$-width tensors or freeze outer bases, two-stage sketches \citep{wen2025fedask} abort under inter-stage dropout, and single-stage oblique sketches \citep{tropp2017practical} invert ill-conditioned cores ($\kappa \approx 27.6$) that amplify low-bit noise. Under single-invocation fixed-width SecAgg, the central question is \emph{which product-space updates are observable across heterogeneous ranks and when omitted modes can re-enter the global adapter}.

We propose \method{} (\cref{fig:workflow}) around one core thesis: \emph{single-invocation fixed-width SecAgg defines an observability boundary for heterogeneous LoRA updates, so \method{} aggregates the observable tangent component with unit-norm stability and carries temporarily unobservable normal and rank-truncated components across rounds via separated client and server error feedback.} \method{} uses a static frozen-tail Common Function Origin (\cfodelta{}) for origin alignment, uploads orthonormal projections onto public $(U^t, V^t)$ at $1.00\times$ the uniform rank-$k$ interface on regular rounds ($t{>}t_{\mathrm{boot}}$) without inversion, and maintains private normal caches $e_i^t$ plus a server buffer $E_{\mathrm{srv}}^t$ (with optional $\tau$-refresh).

Our contributions are three-fold:
\begin{itemize}
\item \textbf{Rank-aware geometry (\cref{sec:geometry}).} Formalizing \cfodelta{} for SecAgg tangent aggregation, \cref{thm:rank-decomposition} proves $O(H^2\eta_{\mathrm{loc}}^2)$ normal residuals for $r_i \le a_t$ vs.\ generic first-order innovation for $r_i > a_t$.
\item \textbf{Probe-free tangent SecAgg (\cref{sec:tangent-measurement}).} Regular-round orthonormal projections remove matrix inversion with unit perturbation gain ($\kappa{=}1.0$, \cref{prop:non-amplifying}) in one SecAgg call.
\item \textbf{Dual-EF preservation and guarantees (\cref{sec:dual-ef,sec:cache-refresh,sec:theory,sec:experiments}).} Separated client normal and server truncation buffers yield conservation (\cref{thm:conservation}), partial-participation drift (\cref{prop:partial-participation}), fixed-width observability and $L$-step release bounds (\cref{prop:kernel-coverage}), local-SGD Riemannian stationarity (\cref{lem:lora-coercivity,thm:convergence}), and confidentiality (\cref{prop:security}), validated on $1.5$B/$7$B LLMs, direct baselines, component ablations, and native Flower \texttt{SecAgg+}.
\end{itemize}

\section{Problem Background, Threat Model, and Related Work}
\label{sec:setup}

\subsection{Federated LoRA Objective and System Model}
\label{sec:system-definition}

Consider $N$ clients with private datasets $\{\mathcal{D}_i\}_{i=1}^N$, weights $p_i > 0$ ($\sum_{i=1}^N p_i = 1$), and one server. For a frozen layer $W_0 \in \R^{d^o \times d^i}$ with local loss $F_i(M) := \E_{\xi \sim \mathcal{D}_i}[\ell(W_0 + M; \xi)]$, we seek a rank-$k$ adapter $M \in \R^{d^o \times d^i}$ ($k \ll \min(d^o, d^i)$) minimizing $F(M) := \sum_{i=1}^N p_i F_i(M)$. At round $t \ge 1$, the server holds $M^t = B^t A^t$ with reduced SVD
\begin{equation}
M^t = U^t \Sigma^t (V^t)^\top, \quad U^t \in \R^{d^o \times a_t}, \; V^t \in \R^{d^i \times a_t},
\label{eq:global-svd}
\end{equation}
where $a_t = \rank(M^t) \le k$, $(U^t)^\top U^t = (V^t)^\top V^t = I_{a_t}$, and $\Sigma^t = \operatorname{diag}(\sigma_1^t, \dots, \sigma_{a_t}^t)$. Client $i$ holds local rank $r_i \in [1, r_{\max}]$; an invited cohort $\mathcal{A}_t$ yields survivors $\mathcal{U}_t \subseteq \mathcal{A}_t$ unmasking when $|\mathcal{U}_t| \ge t_{\mathrm{th}}$ with weights $\alpha_i^t = n_i / \sum_{u \in \mathcal{U}_t} n_u$. Here $\|\cdot\|_F, \|\cdot\|_2$ denote Frobenius/spectral norms and $[X]_r = \mathcal{T}_r(X)$ is best rank-$r$ SVD.

\subsection{Threat Model and Single-Invocation Secure Aggregation}
\label{sec:threat}

We adopt the semi-honest SecAgg model of SHE-LoRA \citep{liu2026shelora}, relying on additive SecAgg $\Pi_{\mathrm{SA}}$ within its collusion and dropout thresholds \citep{bonawitz2017secagg,liu2022sash}. A coalition $\mathcal{C}_t = \{\mathsf{Srv}\} \cup \mathcal{C}_t^{\mathrm{cl}}$ sees public states, bases, metadata, and the released sum while trying to infer honest data, factors, ranks $r_i$, or caches $e_i^t$. Every upload therefore uses one fixed public shape in $\mathbb{Z}_P^{d_t^{\mathrm{enc}}}$ inside \emph{one invocation} of $\Pi_{\mathrm{SA}}$ per round. By contrast, two-stage sketches \citep{wen2025fedask} derive $\Psi^t$ from Stage~I and must bind Stage~II to $\mathcal{U}_t$, so post-Stage-I dropout aborts after Stage-I disclosure or leaks cohort differences while biasing reconstruction. Confidentiality is conditional on $\Pi_{\mathrm{SA}}$; DP, malicious clients, and side channels lie outside scope.

\subsection{Related Work}
\label{sec:related-work}

\paragraph{Heterogeneous and exact federated LoRA.}
FedIT \citep{zhang2024fedit} averages factors directly and incurs $E_{\mathrm{fac}}$ \eqref{eq:intro-factor-error}, while FFA-LoRA \citep{sun2024ffalora} and Fed-SB \citep{singhal2025fedsb} freeze bases at the cost of expressivity. Plaintext schemes such as FLoRA \citep{wang2024flora}, FlexLoRA \citep{bai2024flexlora}, FedEx-LoRA \citep{singhal2024fedexlora}, and FedHL \citep{peng2025fedhl} expose individual factors or rely on server-side reference calibration. Closest to \cfodelta{}'s sub-rank forward path, FedHera \citep{xiao2026fedhera} uses a gated frozen tail $\lambda_i B_{\mathrm{tail}} A_{\mathrm{tail}}$ that reduces to a static tail at $\lambda_i = 1$; distinct from FedHera's dynamic gating and plaintext aggregation, \method{} formalizes this static tail for SVD-aligned tangent compression inside one fixed-width SecAgg call. HetLoRA \citep{cho2024hetlora} truncates without origin alignment, while FSLoRA \citep{fang2025federated} and FedRot-LoRA \citep{zhang2026fedrot} upload $r_{\max}$-width factors.

\paragraph{Secure sketching, compression, and error feedback.}
Adapter inversion \citep{petrov2024dager,chen2026reconstructing,bossy2026memorization} motivates SecAgg \citep{bonawitz2017secagg,liu2026shelora}. FedASK \citep{wen2025fedask} uses two-stage product sketching with inter-stage dropout fragility, while single-stage bilateral sketches such as SeFoRA \citep{xia2026sefora} and oblique projections \citep{tropp2017practical} resample random probes per round without heterogeneous-rank normal geometry, dual-sided error feedback, or formal SecAgg guarantees (amplifying low-bit noise via pseudoinverses). PowerSGD \citep{vogels2019powersgd} and bidirectional EF \citep{tang2019doublesqueeze,richtarik2021ef21} buffer linear residuals; \method{} adapts manifold tangent projection \citep{vandereycken2013lowrank} to heterogeneous LoRA products, separating unobserved client normal residuals ($\mathcal{N}_t$) from server rank-$k$ retraction tails in one SecAgg call.

\section{Common Function Origin and Rank-Dependent Geometry}
\label{sec:geometry}

\subsection{Common Function Origin (\cfodelta{})}
\label{sec:cfo}

Truncating $M^t$ to $[M^t]_{\min(r_i, a_t)}$ for sub-rank clients ($r_i{<}a_t$), as in HetLoRA and FlexLoRA, shifts their starting function away from $W_0{+}M^t$, whereas zero-initialized residuals over frozen $M^t$ (FLoRA) lose warm-start preconditioning. \cfodelta{} preserves both without editing $W_0$: from \eqref{eq:global-svd} ($O((d^o{+}d^i)k^2)$ on server), let $m_i = \min(r_i, a_t)$ and split $M^t = C_{i,0}^t + T_i^t$ with $C_{i,0}^t = [M^t]_{m_i}$. Client $i$ keeps $T_i^t = U_{:, m_i+1:a_t}^t \Sigma_{m_i+1:a_t}^t (V_{:, m_i+1:a_t}^t)^\top$ as a frozen rank-$(a_t{-}m_i)$ branch ($T_i^t{=}0$ if $r_i{\ge}a_t$) and initializes trainable rank-$r_i$ factors as
\begin{align}
B_{i,0}^t &= \begin{cases}
U_{:,1:r_i}^t (\Sigma_{1:r_i}^t)^{1/2}, & r_i \le a_t,\\[1pt]
\big[U^t (\Sigma^t)^{1/2},\; 0_{d^o \times (r_i - a_t)}\big], & r_i > a_t,
\end{cases} \notag\\
A_{i,0}^t &= \begin{cases}
(\Sigma_{1:r_i}^t)^{1/2} (V_{:,1:r_i}^t)^\top, & r_i \le a_t,\\[2pt]
\begin{bmatrix} (\Sigma^t)^{1/2} (V^t)^\top \\ R_i^t \end{bmatrix}, & r_i > a_t,
\end{cases}
\label{eq:cfo-init}
\end{align}
where $R_i^t \in \R^{(r_i - a_t) \times d^i}$ is Kaiming-uniform and unit scaling ($\alpha_{\mathrm{LoRA}}/r_i \equiv 1$) is absorbed into the factors. We position \cfodelta{} as \emph{function-origin alignment for single-invocation SecAgg tangent aggregation}: for $r_i{<}a_t$, freezing $T_i^t$ matches the static $\lambda_i{=}1$ tail of FedHera \citep{xiao2026fedhera} (distinct from FedHera's dynamic gating and plaintext aggregation, and FedHL's server-side reference calibration \citealp{peng2025fedhl}), anchoring all ranks at $W_{i,\mathrm{eff}}^{t,0} = W_0{+}T_i^t{+}B_{i,0}^t A_{i,0}^t = W_0{+}M^t$. After $H$ steps yielding $(B_{i,H}^t, A_{i,H}^t)$, client $i$'s functional displacement is
\begin{equation}
\Delta_i^t := B_{i,H}^t A_{i,H}^t - B_{i,0}^t A_{i,0}^t.
\label{eq:cfo-delta}
\end{equation}

\subsection{Rank-Dependent Tangent--Normal Update Decomposition}
\label{sec:rank-theorem}

Let $P_{U^t} = U^t (U^t)^\top$ and $P_{V^t} = V^t (V^t)^\top$. On the fixed-rank manifold at $M^t$ \citep{vandereycken2013lowrank}, any $X \in \R^{d^o \times d^i}$ splits orthogonally into $P_{\mathcal{T}_t^0}(X) := P_{U^t} X + (I - P_{U^t}) X P_{V^t}$ and $P_{\mathcal{N}_t^0}(X) := (I - P_{U^t}) X (I - P_{V^t})$, satisfying $P_{\mathcal{T}_t^0}(X) + P_{\mathcal{N}_t^0}(X) = X$ and $\|X\|_F^2 = \|P_{\mathcal{T}_t^0}(X)\|_F^2 + \|P_{\mathcal{N}_t^0}(X)\|_F^2$. \cref{thm:rank-decomposition} characterizes $\Delta_{i,N}^t := P_{\mathcal{N}_t^0}(\Delta_i^t)$.

\begin{theorem}[Rank-dependent tangent--normal update decomposition]
\label{thm:rank-decomposition}
Suppose (i) $M^t = U^t \Sigma^t (V^t)^\top$ has effective rank $a_t \ge 1$; (ii) client $i$ initializes $(B_{i,0}^t, A_{i,0}^t)$ via the truncated-SVD aligned \cfodelta{} rule \eqref{eq:cfo-init} under consistent unit LoRA scaling; and (iii) $H$ local steps with step size $\eta_{\mathrm{loc}} > 0$ yield factor displacements $\delta B_i^t = B_{i,H}^t - B_{i,0}^t$ and $\delta A_i^t = A_{i,H}^t - A_{i,0}^t$ satisfying $\|\delta B_i^t\|_F \le \Upsilon_B H \eta_{\mathrm{loc}}$ and $\|\delta A_i^t\|_F \le \Upsilon_A H \eta_{\mathrm{loc}}$ (holding under SGD with bounded gradients $\|G_{i,h}^t\|_F \le G_{\max}$ and factor bound $F_0$ for $\eta_{\mathrm{loc}} H G_{\max} \le \ln 2$, and under AdamW with bounded gradients and adaptive preconditioner entries bounded by $P_{\max} \le \epsilon^{-1}$). Then:
\begin{enumerate}
\item \textbf{Part I (Sub-rank and equal-rank, $r_i \le a_t$).} First-order normal cross-terms vanish identically: $\Delta_{i,N}^t = (I - P_{U^t}) \delta B_i^t \delta A_i^t (I - P_{V^t})$ and
\begin{equation}
\|\Delta_{i,N}^t\|_F \le \Upsilon_B \Upsilon_A H^2 \eta_{\mathrm{loc}}^2 = O(H^2 \eta_{\mathrm{loc}}^2).
\label{eq:part1-bound}
\end{equation}
\item \textbf{Part II (Super-rank clients, $r_i > a_t$).} Writing $\delta B_i^t = [\delta B_{\parallel}^t,\; \delta B_{\mathrm{ext}}^t]$ with $\delta B_{\mathrm{ext}}^t \in \R^{d^o \times (r_i - a_t)}$ and $R_{i,\perp}^t := R_i^t (I - P_{V^t})$,
\begin{equation}
\begin{aligned}
\Delta_{i,N}^t &= (I - P_{U^t}) \delta B_{\mathrm{ext}}^t R_{i,\perp}^t \\
&\quad + (I - P_{U^t}) \delta B_i^t \delta A_i^t (I - P_{V^t}).
\end{aligned}
\label{eq:part2-decomp}
\end{equation}
For $H=1$ SGD step with local matrix gradient $G_i^t$, the first-order term equals $-\eta_{\mathrm{loc}}(I - P_{U^t}) G_i^t (R_i^t)^\top R_{i,\perp}^t$: whenever this matrix is nonzero, $\|\Delta_{i,N}^t\|_F = \Theta(\eta_{\mathrm{loc}})$ as $\eta_{\mathrm{loc}} \to 0$, whereas degenerate gradients with $\range(G_i^t) \subseteq \range(U^t)$ or $G_i^t (R_i^t)^\top = 0$ revert to $O(\eta_{\mathrm{loc}}^2)$.
\end{enumerate}
\end{theorem}

\begin{figure}[!t]
\centering
\includegraphics[width=0.72\columnwidth]{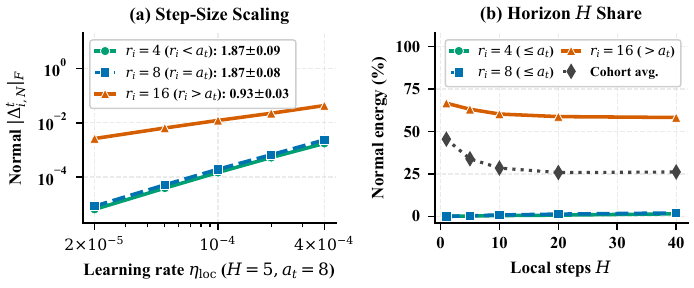}
\vspace{-10pt}
\caption{Verification of \cref{thm:rank-decomposition} on Qwen2.5-1.5B ($a_t=8$, BoolQ). (a) AdamW ($H=5$) log-log normal scaling (95\% CIs; \cref{tab:gate3-slope-ci}). (b) Normal energy share over $H \in [1, 40]$.}
\label{fig:rank-decomposition}
\vspace{-11pt}
\end{figure}

Proofs and the degenerate counterexample appear in \cref{app:proof-thm1}. Quadratic cancellation stems solely from \emph{truncated-SVD alignment} ($(I{-}P_{U^t})B_{i,0}^t = 0$, $A_{i,0}^t(I{-}P_{V^t}) = 0$ for $r_i \le a_t$), while \cfodelta{}'s frozen tail $T_i^t$ independently removes sub-rank origin shifts (\cref{thm:convergence}). Super-rank clients ($r_i > a_t$) admit first-order normal innovation whenever $(I{-}P_{U^t})G_i^t(R_i^t)^\top R_{i,\perp}^t \neq 0$. On Qwen2.5-1.5B ($a_t{=}8$, \cref{fig:rank-decomposition}), AdamW fits mirror this split: $r_i \in \{4, 8\}$ show slopes $2.00$ ($H{=}1$) and $1.87$ ($H{=}5$, $R^2{>}0.999$) with $<2.0\%$ normal energy through $H{=}40$, whereas $r_i{=}16$ shows slope $0.93$ and $58.3\%$--$68.9\%$ normal energy.

\section{Probe-Free Tangent Aggregation with Dual-Sided Error Feedback}
\label{sec:method}

\begin{figure*}[!t]
\centering
\includegraphics[width=0.90\textwidth]{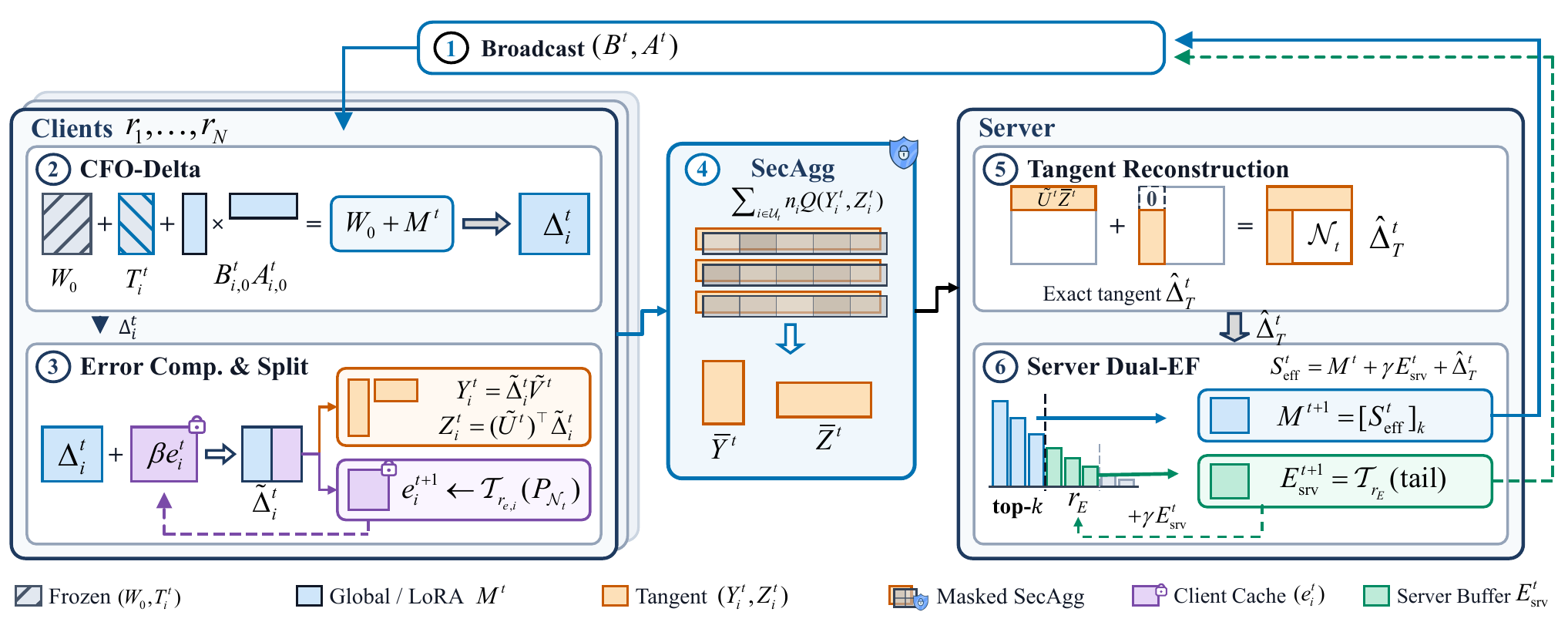}
\vspace{-9pt}
\caption{Six-step regular-round \method{} workflow (\cref{alg:dual-ef}): \textcircled{\scriptsize 1}~broadcast $(B^t, A^t)$ (+ opt.\ $\tau$-refresh); \textcircled{\scriptsize 2}~\cfodelta{} training from $W_0{+}M^t$; \textcircled{\scriptsize 3}~error compensation and orthogonal split; \textcircled{\scriptsize 4}~1-round masked SecAgg; \textcircled{\scriptsize 5}~L-shaped tangent reconstruction; \textcircled{\scriptsize 6}~spectral split into $M^{t+1}$ and $E_{\mathrm{srv}}^{t+1}$.}
\label{fig:workflow}
\vspace{-11pt}
\end{figure*}

\subsection{Orthonormal Tangent Measurement and Non-Amplifying Reconstruction}
\label{sec:tangent-measurement}

\cref{fig:workflow} illustrates one regular round. Starting at $M^1{=}0$, \method{} runs (retrying on abort) a one-time single-round orthonormal bootstrap ($s_{\mathrm{R}}{=}k{+}p_{\mathrm{R}}, s_{\mathrm{L}}{=}k{+}p_{\mathrm{L}}$) until a committed round $t_{\mathrm{boot}}$ yields positive-rank $M^{t_{\mathrm{boot}}+1}$ and $E_{\mathrm{srv}}^{t_{\mathrm{boot}}+1}$ (\cref{alg:dual-ef}). On every regular round $t > t_{\mathrm{boot}}$, public column-orthonormal bases $(\widetilde{U}^t, \widetilde{V}^t) \in \R^{d^o \times s_t} \times \R^{d^i \times s_t}$ contain $(U^t, V^t)$; in probe-free rounds, $(\widetilde{U}^t, \widetilde{V}^t) = (U^t, V^t)$ ($s_t = a_t \le k$) are recovered directly from broadcast $(B^t, A^t)$ at zero extra downlink.

Let $\widetilde{\Delta}_i^t = \Delta_i^t + \beta e_i^t$ denote client $i$'s error-compensated update, where $\beta \in [0, 1]$ and $e_i^t = B_{e,i}^t A_{e,i}^t$ ($\rank(e_i^t) \le r_{e,i}$, $e_i^1 = 0$) is its private normal cache. Concatenating $(B_{i,H}^t, -B_{i,0}^t, \beta B_{e,i}^t)$ and $(A_{i,H}^t, A_{i,0}^t, A_{e,i}^t)$ into $(\widetilde{B}_i^t, \widetilde{A}_i^t)$ allows client $i$ to evaluate two compact projections through factor chains without forming dense matrices:
\begin{equation}
Y_i^t = \widetilde{B}_i^t \big(\widetilde{A}_i^t \widetilde{V}^t\big), \qquad
Z_i^t = \big((\widetilde{U}^t)^\top \widetilde{B}_i^t\big) \widetilde{A}_i^t,
\label{eq:factor-chain-tan}
\end{equation}
with $Y_i^t \in \R^{d^o \times s_t}$ and $Z_i^t \in \R^{s_t \times d^i}$. When $s_t = k$, \eqref{eq:factor-chain-tan} contains $(d^o + d^i)k$ scalars---$1.00\times$ a rank-$k$ LoRA adapter, independent of $r_i$ and $|\mathcal{U}_t|$. Surviving clients $i \in \mathcal{U}_t$ clip and quantize unweighted $(Y_i^t, Z_i^t)$ before $n_i$-weighting in one SecAgg call (\eqref{eq:app-fixed-point-enc}, \cref{app:secagg-proof}), yielding $(\overline{Y}^t, \overline{Z}^t)$. With $P_{\mathcal{T}_t}(X) = P_{\widetilde{U}^t} X + (I{-}P_{\widetilde{U}^t}) X P_{\widetilde{V}^t}$ and $P_{\mathcal{N}_t}(X) = (I{-}P_{\widetilde{U}^t}) X (I{-}P_{\widetilde{V}^t})$, the server reconstructs
\begin{equation}
\widehat{\Delta}_T^t = \widetilde{U}^t \overline{Z}^t + \big(I - \widetilde{U}^t (\widetilde{U}^t)^\top\big) \overline{Y}^t (\widetilde{V}^t)^\top.
\label{eq:tan-recon}
\end{equation}

\begin{proposition}[Non-amplifying orthonormal tangent reconstruction]
\label{prop:non-amplifying}
Suppose $(\widetilde{U}^t)^\top \widetilde{U}^t = I_{s_t}$ and $(\widetilde{V}^t)^\top \widetilde{V}^t = I_{s_t}$, and let clipping and fixed-point quantization perturb the weighted aggregates by $\overline{Y}^t = \overline{\widetilde{\Delta}}^t \widetilde{V}^t + \mathcal{E}_Y^t$ and $\overline{Z}^t = (\widetilde{U}^t)^\top \overline{\widetilde{\Delta}}^t + \mathcal{E}_Z^t$, where $\overline{\widetilde{\Delta}}^t = \sum_{i \in \mathcal{U}_t} \alpha_i^t \widetilde{\Delta}_i^t$. Then \eqref{eq:tan-recon} satisfies $\widehat{\Delta}_T^t = P_{\mathcal{T}_t}(\overline{\widetilde{\Delta}}^t) + \varepsilon_{\mathrm{quant}}^t$ with
\begin{align}
\|\varepsilon_{\mathrm{quant}}^t\|_F &= \sqrt{\|\widetilde{U}^t \mathcal{E}_Z^t\|_F^2 + \|(I - P_{\widetilde{U}^t}) \mathcal{E}_Y^t (\widetilde{V}^t)^\top\|_F^2} \notag\\
&\le \sqrt{\|\mathcal{E}_Z^t\|_F^2 + \|\mathcal{E}_Y^t\|_F^2}.
\label{eq:unit-norm-transfer}
\end{align}
\end{proposition}

Unlike oblique sketches whose core pseudoinverse amplifies noise by $\|(\Psi^t Q_Y)^\dagger\|_2 \gg 1$ ($\overline{Y}^t{=}Q_Y R_Y$ in $\Psi^t \overline{Y}^t{=}\Psi^t \overline{\Delta}^t \Omega^t$; \cref{app:proof-prop1}), regular-round \eqref{eq:tan-recon} ($t{>}t_{\mathrm{boot}}$) needs no inversion with fixed-basis perturbation gain $\kappa{=}1.0$ (operator norm $\le 1$); the sole pseudoinverse is at $t_{\mathrm{boot}}$. Here $\kappa{=}1.0$ bounds fixed-basis reconstruction gain rather than a system condition number; clipping, quantization, and encoding still enter $(\mathcal{E}_Y^t, \mathcal{E}_Z^t)$.

\subsection{Dual-Sided Error Feedback and Conservation Law}
\label{sec:dual-ef}

Tangent projection omits the client normal residual $P_{\mathcal{N}_t}(\widetilde{\Delta}_i^t)$, while retracting the aggregated server sum back to rank $k$ omits singular modes above $k$. \method{} retains both omitted components across rounds in factor space:
\begin{enumerate}
\item \textbf{Client normal cache.} Each surviving client $i \in \mathcal{U}_t$ compresses its normal residual to rank $r_{e,i} = r_i$ via factor-space QR-SVD:
\begin{equation}
e_i^{t+1} = \mathcal{T}_{r_{e,i}}\!\big((I - P_{\widetilde{U}^t}) \widetilde{\Delta}_i^t (I - P_{\widetilde{V}^t})\big).
\label{eq:client-cache}
\end{equation}
Absent or dropped clients ($i \notin \mathcal{U}_t$) retain $e_i^{t+1} = e_i^t$.
\item \textbf{Server truncation cache.} With server damping $\gamma \in [0, 1]$ and buffer rank $r_E = 2k$, the server forms $S_{\mathrm{eff}}^t = M^t + \gamma E_{\mathrm{srv}}^t + \widehat{\Delta}_T^t$ and splits its spectrum into
\begin{equation}
M^{t+1} = [S_{\mathrm{eff}}^t]_k, \qquad E_{\mathrm{srv}}^{t+1} = \mathcal{T}_{r_E}\!\big(S_{\mathrm{eff}}^t - M^{t+1}\big).
\label{eq:server-cache}
\end{equation}
\end{enumerate}

Under full participation with fixed weights $\{p_i\}_{i=1}^N$, define $D_t := \sum_{i=1}^N p_i \Delta_i^t$, $C_t := \sum_{i=1}^N p_i e_i^t$, $E_t := E_{\mathrm{srv}}^t$, virtual iterate $V_t := M^t + E_t + C_t$, and separate buffer residuals $R_{\mathrm{srv}}^t := (S_{\mathrm{eff}}^t - M^{t+1}) - E_{t+1}$ and $R_{\mathrm{cli}}^t := \sum_{i=1}^N p_i [P_{\mathcal{N}_t}(\widetilde{\Delta}_i^t) - e_i^{t+1}]$.

\begin{theorem}[Dual-sided error feedback conservation and error decomposition]
\label{thm:conservation}
Under full participation with fixed weights $\{p_i\}_{i=1}^N$, for any column-orthonormal measurement bases $(\widetilde{U}^t, \widetilde{V}^t)$ and any $\beta, \gamma \in [0, 1]$, the virtual iterate $V_t = M^t + E_t + C_t$ obeys
\begin{equation}
\begin{aligned}
V_{t+1} - V_t &= D_t + (\gamma - 1) E_t + (\beta - 1) C_t \\
&\quad + \varepsilon_{\mathrm{quant}}^t - R_{\mathrm{srv}}^t - R_{\mathrm{cli}}^t.
\end{aligned}
\label{eq:virtual-recursion}
\end{equation}
\end{theorem}

\cref{thm:conservation} (\cref{app:proof-thm2}) separates all deviations from uncompressed averaging under full participation with fixed weights: damping $(\gamma{-}1)E_t, (\beta{-}1)C_t$, transport noise $\varepsilon_{\mathrm{quant}}^t$, and buffer tails $R_{\mathrm{srv}}^t, R_{\mathrm{cli}}^t$ (setting $\beta{=}\gamma{=}1$ without noise/tails gives $V_{t_0+T} = V_{t_0} + \sum_{t=t_0}^{t_0+T-1} D_t$, where $V_{t_0} = M^{t_0} + E_{t_0}$). Under partial participation, FedAvg survivor renormalization shifts cohort weights, so \cref{prop:partial-participation} (\cref{app:partial-participation}) isolates cohort-weight drift $\Xi_{\mathrm{part}}^t := \sum_{i \in \mathcal{U}_t}(p_i - \alpha_i^t)[P_{\mathcal{N}_t}(\widetilde{\Delta}_i^t) - e_i^t]$ alongside Horvitz--Thompson weighting. With damping $\beta, \gamma \in [0, 1)$, both buffers stay uniformly bounded:

\begin{corollary}[Uniform buffer boundedness under damping]
\label{cor:buffer-bounded}
Suppose $\beta, \gamma \in [0, 1)$, post-bootstrap $e_i^{t_0} = 0$, arbitrary $E_{t_0} = E_{\mathrm{srv}}^{t_0}$, $\|\Delta_i^t\|_F \le \Delta_{\max}$, and $\|\varepsilon_{\mathrm{quant}}^t\|_F \le \varepsilon_{\mathrm{q}}$. Since truncated SVD and $P_{\mathcal{N}_t}$ contract Frobenius norm and $\|S_{\mathrm{eff}}^t - [S_{\mathrm{eff}}^t]_k\|_F \le \|S_{\mathrm{eff}}^t - M^t\|_F$ by Eckart--Young--Mirsky optimality, all $s \ge 0$ obey $\|e_i^{t_0+s}\|_F \le \frac{1-\beta^s}{1-\beta}\Delta_{\max}$ and
\begin{equation}
\|E_{t_0+s}\|_F \le \gamma^s \|E_{t_0}\|_F + \frac{1 - \gamma^s}{1 - \gamma}\!\left(\frac{\Delta_{\max}}{1 - \beta} + \varepsilon_{\mathrm{q}}\right).
\label{eq:buffer-bounds}
\end{equation}
\end{corollary}

\begin{remark}[Boundedness vs.\ release]
\label{rem:bounded-vs-release}
\cref{cor:buffer-bounded} holds even if $(\widetilde{U}^t, \widetilde{V}^t)$ freezes, where $P_{\mathcal{T}_t}(e_i^t) \equiv 0$ and caches decay only via $(1-\beta)$ without entering $M^{t+1}$; release must be verified directly.
\end{remark}

\subsection{Normal-Cache Recoverability and Optional Buffer-Subspace Refresh}
\label{sec:cache-refresh}

\begin{figure}[!t]
\centering
\includegraphics[width=0.72\columnwidth]{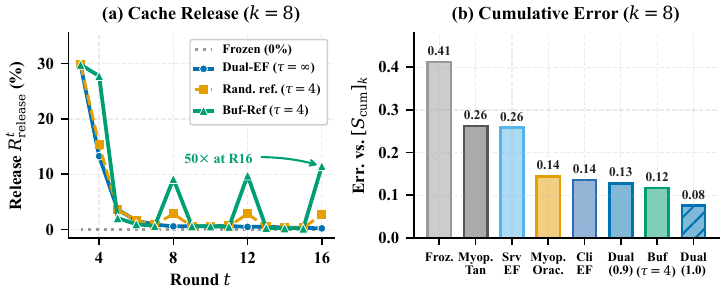}
\vspace{-10pt}
\caption{Cache recoverability over 16 Qwen2.5-1.5B rounds ($k=8$, 8 modules; \cref{tab:gate-c4-full}). (a) Release $R_{\mathrm{release}}^t$ under pure tangent vs.\ $\tau=4$ buffer refresh ($\kappa=1.0$). (b) Cumulative rank-$k$ error attribution.}
\label{fig:cache-release}
\vspace{-11pt}
\end{figure}

To measure cache re-entry, we track $R_{\mathrm{stale}}^t := 1 - R_{\mathrm{release}}^t$, client-local ratio $R_{\mathrm{cache}}^t := \sum_i p_i \|e_i^t\|_F / (\sum_i p_i \|\Delta_i^t\|_F + \epsilon)$, and
\begin{equation}
R_{\mathrm{release}}^t := \frac{\sum_i p_i \|P_{\mathcal{T}_t}(e_i^t)\|_F^2}{\sum_i p_i \|e_i^t\|_F^2 + \epsilon}.
\label{eq:release-metrics}
\end{equation}
Across 16 Qwen2.5-1.5B rounds (\cref{fig:cache-release}), freezing $(U^t, V^t)$ drives release to zero and inflates error to $0.4127$, whereas dynamic \method{} ($\tau{=}\infty$) releases $23.3\%$--$56.5\%$ of $e_i^t$ in Rounds~3--4 ($k \in \{4, 8, 32\}$), cutting error from $0.2618$ (Myopic Tan) to $0.1359$ (Client-EF) and $0.1277$ (\method{}), ahead of Myopic Oracle ($0.1438$). Later, when updates scale as $O(\eta_{\mathrm{eff}})$ and the singular gap $\sigma_k(M^t) - \sigma_{k+1}(M^t)$ grows linearly with $t$ (growing $\|M^t\|_F$ alone does not suffice, e.g., $\operatorname{diag}(t,1,0)$ at $k{=}2$), Wedin's $\sin\Theta$ theorem \citep{wedin1972perturbation} bounds rotation by $O(1/t)$, matching the observed $O(1/t^2)$ decay of $R_{\mathrm{release}}^t$ to $0.23\%$ at Round~16.

\begin{proposition}[Fixed-width observability limit, kernel trajectory, and conditional release]
\label{prop:kernel-coverage}
Let $\mathcal{L}_t(X) := (X\widetilde{V}^t, (\widetilde{U}^t)^\top X)$ so $\ker(\mathcal{L}_t) = \mathcal{N}_t$, and let $a_t = k$.
(i) \emph{Fixed-width linear observability bound:} For any single-round linear operator $\mathcal{A}: \R^{d^o \times d^i} \to \R^m$ with $m = k(d^o{+}d^i)$ that exactly recovers $P_{\mathcal{T}_t}(X)$ for all $X$, injectivity on $\mathcal{T}_t$ ($\dim\mathcal{T}_t = k(d^o{+}d^i{-}k)$) and $\mathcal{A}(\mathcal{T}_t) \cap \mathcal{A}(\mathcal{N}_t) = \{0\}$ force
\begin{equation}
\rank(\mathcal{A}|_{\mathcal{N}_t}){\le}k^2,\;\; \dim(\ker\mathcal{A}{\cap}\mathcal{N}_t){\ge}(d^o{-}k)(d^i{-}k){-}k^2,
\label{eq:obs-dim-bound}
\end{equation}
leaving $\le 16$ linearly observable normal directions of $2{,}347{,}024$ on a $1536{\times}1536$ rank-$4$ layer (without ruling out nonlinear or multi-round schemes).
(ii) \emph{Unobservable trajectory:} If $M^t{=}e_1 e_1^\top$, $E_{\mathrm{srv}}^t{=}0$, $e_i^t{=}\alpha_t e_2 e_2^\top$ ($\alpha_t{\ge}0$), $e_j^t{=}0$ ($j{\neq}i$), and $\forall s{\ge}t$, $\Delta_i^s{=}c_s e_2 e_2^\top$ ($c_s{\ge}0, c_t{>}0$), $\Delta_j^s{=}0$, then $\mathcal{L}_s(\widetilde{\Delta}_i^s){=}(0,0)$, leaving $M^s{\equiv}e_1 e_1^\top$, $E_{\mathrm{srv}}^s{\equiv}0$, and $P_{\mathcal{T}_s}(e_i^s){\equiv}0$ for all $s{\ge}t$ and $\tau{\ge}1$.
(iii) \emph{$L$-step release contraction:} If $\|P_{\mathcal{N}_{t+L-1}}\!\cdots P_{\mathcal{N}_t}(X)\|_F^2 \le (1{-}\rho)\|X\|_F^2$ ($\rho \in (0, 1]$) on active cache support, an active client with $R_{\mathrm{cli},i}^s{=}0$ and zero new normal injection over $[t, t{+}L{-}1]$ obeys $\|e_i^{t+L}\|_F^2 \le (1{-}\rho)\beta^{2L}\|e_i^t\|_F^2$ and releases $\sum_{s=t}^{t+L-1}\|P_{\mathcal{T}_s}(\beta e_i^s)\|_F^2 \ge \rho \beta^{2L}\|e_i^t\|_F^2$ (\cref{app:proof-thm2}).
\end{proposition}

\paragraph{Deterministic $\tau$-periodic refresh and bootstrap retry.}
By \cref{prop:kernel-coverage}(i)--(ii), fixed-width linear operators miss almost all normal dimensions in one round and deterministic bases miss permanently orthogonal trajectories. In practice, rank-$>k$ innovations land in $E_{\mathrm{srv}}^t$: on regular rounds $t > t_{\mathrm{boot}}$ with $t \equiv 0 \pmod\tau$ and $E_{\mathrm{srv}}^t \neq 0$, appending top-$p$ orthonormal vectors $(U_{\mathrm{buf}}^t, V_{\mathrm{buf}}^t)$ of $(I{-}P_{U^t}) E_{\mathrm{srv}}^t$ and $E_{\mathrm{srv}}^t (I{-}P_{V^t})$ forms $\widetilde{U}^t{=}[U^t, U_{\mathrm{buf}}^t], \widetilde{V}^t{=}[V^t, V_{\mathrm{buf}}^t]$ ($s_t{=}a_t{+}p$; at $t_{\mathrm{boot}}{=}1, \tau{=}4$, R04/08/12/16 give $1.25\times$ amort.\ / $1.267\times$ over 15R), preserving \cref{prop:non-amplifying,thm:conservation} while lifting late release to $9.2\%$--$11.5\%$ ($k{=}8$) and $13.8\%$--$27.1\%$ across 56 live layers (\cref{app:extended-experiments}). At $M^1{=}0$ ($\mathsf{bootstrapped}{\gets}\mathsf{false}$), a public-seed bootstrap retries on abort ($|\mathcal{U}_t|{<}t_{\mathrm{th}}$) rather than stalling at $a_t{=}0$; once $\rank(M^{t_{\mathrm{boot}}+1}){>}0$, regular rounds ($t{>}t_{\mathrm{boot}}, \kappa{=}1.0$) commit $e_i^{\mathrm{cand}}$ iff $i \in \mathcal{U}_t$ and roll back on abort (\cref{alg:dual-ef}, \cref{app:protocol-repro}).

\begin{table*}[!t]
\centering
\caption{Multi-task heterogeneous-rank federated LoRA on Qwen2.5-1.5B (ranks $[2,2,4,4,8,8,16,16]$, 16R, 12-bit SecAgg; MMLU trains on \texttt{auxiliary\_train}, evaluates on disjoint \texttt{val}; dense server evaluations and held-out MMLU \texttt{test} results in \cref{tab:new-baselines-detail,tab:mmlu-test-audit}). Uplink ($t{\ge}2$) normalizes to $\mathsf{sz}(k)$ (\methodr{}: $1.25\times$ amort.; SHE-LoRA: CKKS vs.\ 32-bit ring payload, \cref{tab:new-baselines-detail}); $k{=}4$: 3-seed mean $\pm$ SD ($k{=}8$: $s{=}20261204$).}
\label{tab:main_multitask}
\small
\renewcommand{\arraystretch}{0.75}
\setlength{\tabcolsep}{3.4pt}
\resizebox{\textwidth}{!}{%
\begin{tabular}{lllccclc}
\toprule
\multirow{2}{*}{Interface \& Method} & \multirow{2}{*}{Uplink ($k{=}4 \,/\, 8$)} & \multicolumn{2}{c}{8-Task CS ($k{=}4$, 3-seed)} & \multicolumn{2}{c}{8-Task CS ($k{=}8$, 1-seed)} & \multicolumn{2}{c}{MMLU 57-Subj ($k{=}4$, 3-seed)} \\
\cmidrule(lr){3-4}\cmidrule(lr){5-6}\cmidrule(lr){7-8}
 & & Acc (\%) $\uparrow$ & NLL $\downarrow$ & Acc (\%) $\uparrow$ & NLL $\downarrow$ & Acc (\%) $\uparrow$ & NLL $\downarrow$ \\
\midrule
FedIT (ZeroPad, $r_{\max}{=}16$) & $4.00\times / 2.00\times$ & \gradbar[style=icmlcs,error=0.50]{65.17}\,$65.17{\scriptstyle\pm 0.50}$ & $0.6123{\scriptstyle\pm 0.0509}$ & $65.06$ & $0.6105$ & \gradbar[style=icmlmmlu,error=1.39]{52.11}\,$52.11{\scriptstyle\pm 1.39}$ & $0.5133{\scriptstyle\pm 0.0307}$ \\
FFA-LoRA (Frozen-$A$, $r_{\max}{=}16$) & $1.47\times / 0.74\times$ & \gradbar[style=icmlcs,error=0.68]{51.31}\,$51.31{\scriptstyle\pm 0.68}$ & $6.8393{\scriptstyle\pm 0.1515}$ & $51.12$ & $6.8325$ & \gradbar[style=icmlmmlu,error=0.27]{35.07}\,$35.07{\scriptstyle\pm 0.27}$ & $4.6135{\scriptstyle\pm 0.0371}$ \\
FedRot-LoRA ($\mathrm{SO}(r_i)$, $\lambda{=}0.4$) & $4.00\times / 2.00\times$ & \gradbar[style=icmlcs,error=0.99]{66.08}\,$66.08{\scriptstyle\pm 0.99}$ & $0.4603{\scriptstyle\pm 0.0485}$ & $66.44$ & $0.4424$ & \gradbar[style=icmlmmlu,error=0.83]{52.71}\,$52.71{\scriptstyle\pm 0.83}$ & $0.4130{\scriptstyle\pm 0.0216}$ \\
FSLoRA (Random-$r_i$, rank-$r_{\max}$) & $4.00\times / 2.00\times$ & \gradbar[style=icmlcs,error=0.35]{66.12}\,$66.12{\scriptstyle\pm 0.35}$ & $\mathbf{0.2274}{\scriptstyle\pm 0.0014}$ & $66.19$ & $\mathbf{0.2292}$ & \gradbar[style=icmlmmlu,error=0.33]{54.48}\,$54.48{\scriptstyle\pm 0.33}$ & $\mathbf{0.2517}{\scriptstyle\pm 0.0023}$ \\
SHE-LoRA (Selective CKKS HE, $1$--$10\%$) & $11.0\times / 5.5\times$ & \gradbar[style=icmlcs,error=0.11]{66.81}\,$66.81{\scriptstyle\pm 0.11}$ & $0.2475{\scriptstyle\pm 0.0014}$ & $66.38$ & $0.2468$ & \gradbar[style=icmlmmlu,error=0.91]{55.29}\,$55.29{\scriptstyle\pm 0.91}$ & $0.2724{\scriptstyle\pm 0.0007}$ \\
FedASK (2-Stage SecAgg + $\Psi^t$) & $2.00\times / 1.50\times {+} \Psi^t$ & \gradbar[style=icmlcs,error=0.54]{67.48}\,$67.48{\scriptstyle\pm 0.54}$ & $0.2763{\scriptstyle\pm 0.0117}$ & $66.88$ & $0.2473$ & \gradbar[style=icmlmmlu,error=0.68]{55.39}\,$55.39{\scriptstyle\pm 0.68}$ & $0.2874{\scriptstyle\pm 0.0122}$ \\
Oblique-1Stage (Bilateral, $\kappa{\approx}27.6$) & $2.55\times / 1.78\times$ & \gradbar[style=icmlcs,error=0.31]{66.58}\,$66.58{\scriptstyle\pm 0.31}$ & $\mathbf{0.2490}{\scriptstyle\pm 0.0044}$ & $66.81$ & $0.2344$ & \gradbar[style=icmlmmlu,error=0.82]{55.41}\,$55.41{\scriptstyle\pm 0.82}$ & $0.2596{\scriptstyle\pm 0.0072}$ \\
Tan-Norm-JS (1-Stage Shrunk) & $2.55\times / 1.78\times$ & \gradbar[style=icmlcs,error=1.00]{67.12}\,$67.12{\scriptstyle\pm 1.00}$ & $0.2517{\scriptstyle\pm 0.0036}$ & $67.00$ & $\mathbf{0.2337}$ & \gradbar[style=icmlmmlu,error=0.53]{55.67}\,$55.67{\scriptstyle\pm 0.53}$ & $0.2663{\scriptstyle\pm 0.0060}$ \\
No-EF (Probe-Free, \cfodelta{}) & $\mathbf{1.00\times / 1.00\times}$ & \gradbar[style=icmlcs,error=0.63]{67.52}\,$\mathbf{67.52}{\scriptstyle\pm 0.63}$ & $0.2599{\scriptstyle\pm 0.0087}$ & $67.00$ & $0.2373$ & \gradbar[style=icmlmmlu,error=0.40]{55.48}\,$55.48{\scriptstyle\pm 0.40}$ & $0.2680{\scriptstyle\pm 0.0103}$ \\
\rowcolor{sagehighlight} \textbf{\method{}} (Ours, $\tau{=}\infty$) & $\mathbf{1.00\times / 1.00\times}$ & \gradbar[style=icmlcs,theme=teal,error=0.70]{67.12}\,$67.12{\scriptstyle\pm 0.70}$ & $0.2502{\scriptstyle\pm 0.0028}$ & $\mathbf{67.25}$ & $0.2355$ & \gradbar[style=icmlmmlu,theme=teal,error=0.38]{55.82}\,$55.82{\scriptstyle\pm 0.38}$ & $\mathbf{0.2589}{\scriptstyle\pm 0.0095}$ \\
\rowcolor{sagehighlight} \textbf{\methodr{}} (Ours, $\tau{=}4$) & $1.25\times / 1.25\times$ & \gradbar[style=icmlcs,theme=teal,error=0.22]{67.25}\,$67.25{\scriptstyle\pm 0.22}$ & $0.2495{\scriptstyle\pm 0.0032}$ & $66.88$ & $0.2339$ & \gradbar[style=icmlmmlu,theme=teal,error=0.49]{55.88}\,$\mathbf{55.88}{\scriptstyle\pm 0.49}$ & $0.2631{\scriptstyle\pm 0.0054}$ \\
\midrule
\textit{FLoRA (Plaintext Base-Merge)} & \textit{Plaintext} & \gradbar[style=icmlcs,theme=gray,error=0.90]{60.35}\,$60.35{\scriptstyle\pm 0.90}$ & $2.6196{\scriptstyle\pm 0.0127}$ & $61.38$ & $2.6049$ & \gradbar[style=icmlmmlu,theme=gray,error=0.50]{46.98}\,$46.98{\scriptstyle\pm 0.50}$ & $1.9094{\scriptstyle\pm 0.0078}$ \\
\textit{FlexLoRA (Plaintext SVD)} & \textit{Plaintext} & \gradbar[style=icmlcs,theme=gray,error=0.31]{66.75}\,$66.75{\scriptstyle\pm 0.31}$ & $0.2505{\scriptstyle\pm 0.0029}$ & $66.88$ & $0.2553$ & \gradbar[style=icmlmmlu,theme=gray,error=0.38]{55.94}\,$55.94{\scriptstyle\pm 0.38}$ & $0.2728{\scriptstyle\pm 0.0012}$ \\
\textit{FedHera (Plaintext ATW Tail)} & \textit{Plaintext} & \gradbar[style=icmlcs,theme=gray,error=0.43]{66.73}\,$66.73{\scriptstyle\pm 0.43}$ & $0.2401{\scriptstyle\pm 0.0015}$ & $66.19$ & $0.2348$ & \gradbar[style=icmlmmlu,theme=gray,error=0.67]{55.65}\,$55.65{\scriptstyle\pm 0.67}$ & $0.2600{\scriptstyle\pm 0.0017}$ \\
\textit{FedHL (Plaintext Unbiased Ref.)} & \textit{Plaintext} & \gradbar[style=icmlcs,theme=gray,error=0.55]{66.08}\,$66.08{\scriptstyle\pm 0.55}$ & $0.2341{\scriptstyle\pm 0.0026}$ & $66.94$ & $0.2296$ & \gradbar[style=icmlmmlu,theme=gray,error=0.62]{55.80}\,$55.80{\scriptstyle\pm 0.62}$ & $0.2490{\scriptstyle\pm 0.0015}$ \\
\textit{CFO-Oracle-$k$ (Plaintext + \cfodelta{})} & \textit{Plaintext} & \gradbar[style=icmlcs,theme=gray,error=0.80]{66.65}\,$66.65{\scriptstyle\pm 0.80}$ & $0.2382{\scriptstyle\pm 0.0045}$ & $67.06$ & $0.2296$ & \gradbar[style=icmlmmlu,theme=gray,error=0.21]{55.47}\,$55.47{\scriptstyle\pm 0.21}$ & $0.2575{\scriptstyle\pm 0.0062}$ \\
\bottomrule
\end{tabular}}
\vspace{-10pt}
\end{table*}

\section{Convergence and Security Analysis}
\label{sec:theory}

\subsection{Riemannian Tangent-Space Stationarity of Deployed Adapter $M^t$}
\label{sec:convergence}

Under a rank-$k$ constraint, $\|\nabla F(M^t)\|_F$ fails as a stationarity metric: for $F(X) = \frac{1}{2}\|X - \operatorname{diag}(2,1)\|_F^2$ ($k{=}1$), the minimizer $M^\star = \operatorname{diag}(2,0)$ has $\|P_{\mathcal{T}^0}(\nabla F(M^\star))\|_F = 0$ yet $\|\nabla F(M^\star)\|_F = 1$. Local SGD LoRA steps precondition gradients via $\mathcal{P}_{i,t}(G) := B_{i,0}^t (B_{i,0}^t)^\top G + G (A_{i,0}^t)^\top A_{i,0}^t$. Because \cfodelta{} \eqref{eq:cfo-init} anchors every client at $W_0{+}M^t$, $\mathcal{P}_t(G) := \sum_i p_i \mathcal{P}_{i,t}(G)$ satisfies Riemannian coercivity $\langle G, \mathcal{P}_t(G) \rangle_F \ge \mu_t \|P_{\mathcal{T}_t^0}(G)\|_F^2 + \|G\|_{K_{\mathrm{ext}}^t}^2$, where $\mu_t := w_{\ge k} \sigma_k(M^t)$ ($w_{\ge k} := \sum_{i: r_i \ge k} p_i > 0$) links rank-$k$-covering client weight to the smallest global singular value (\cref{lem:lora-coercivity}, \cref{app:proof-thm3}). Write $D_t = -\eta_{\mathrm{eff}} g_t$ ($\eta_{\mathrm{eff}} = H\eta_{\mathrm{loc}}$), $R_t := V_t - M^t$, $e_{\mathrm{het}}^t := \sum_i p_i (\mathcal{P}_{i,t} - \mathcal{P}_t)(\nabla F_i(M^t))$, and $\varepsilon_t := (\gamma{-}1)E_t + (\beta{-}1)C_t + \varepsilon_{\mathrm{quant}}^t - R_{\mathrm{srv}}^t - R_{\mathrm{cli}}^t$. Let $t_0 := t_{\mathrm{boot}} + 1$ be the first post-bootstrap regular round ($\rank(M^{t_0}){=}k$, $e_i^{t_0}{=}0$, $V_{t_0}{=}M^{t_0}{+}E_{\mathrm{srv}}^{t_0}$), and let $\E_t[\cdot] := \E[\cdot \mid \mathcal{F}_t]$ condition on $(M^t, E_t, \{e_i^t\}, \{R_i^t\})$ (averaging over round-$t$ minibatches; seed averaging is analyzed in \cref{app:proof-thm3}).

\begin{assumption}[Smoothness and bounded gradients]
\label{ass:smooth}
Each $F_i: \R^{d^o \times d^i} \to \R$ is $L$-smooth, $F = \sum_{i=1}^N p_i F_i$ is bounded below by $F^\star$, and $\|\nabla F(M^t)\|_F \le G_{\max}$.
\end{assumption}

\begin{assumption}[Local SGD \cfodelta{} dynamics]
\label{ass:direction}
In each regular round $t \ge t_0$, each client $i$ runs $H \ge 1$ local SGD steps from \eqref{eq:cfo-init} with unbiased minibatch gradients ($\E[G_{i,h}^t \mid \mathcal{F}_{t,h}] = \nabla F_i(M_{i,h}^t)$, $\|G_{i,h}^t\|_F \le G_{\max}$), non-degenerate global spectrum $0 < \sigma_{\min} \le \sigma_k(M^t) \le \sigma_1(M^t) \le \sigma_{\max}$ ($w_{\ge k} > 0$, so $\mu_t \ge \mu_{\min} := w_{\ge k}\sigma_{\min} > 0$), super-rank seed bound $\|K_{\mathrm{ext}}^t\|_2 \le \kappa_R$, stochastic update variance $\E_t\|g_t - \E_t[g_t]\|_F^2 \le \sigma_g^2$, and rank-preconditioned heterogeneity $\|e_{\mathrm{het}}^t\|_F \le \zeta_{\mathrm{het}}$ (vanishing identically when $F_i = F$ or $r_i \equiv k$).
\end{assumption}

\begin{theorem}[Riemannian tangent stationarity along actual LoRA updates]
\label{thm:convergence}
Under \cref{ass:smooth,ass:direction} and full participation over $T$ regular rounds starting from post-bootstrap $t_0$, let $0 < \eta_{\mathrm{eff}} \le \min\big\{\frac{\mu_{\min}}{128 L \sigma_{\max}^2}, \frac{1}{8 L \kappa_R}, \frac{1}{4L}, \frac{\ln 2}{G_{\max}}\big\}$ and $\Gamma_t^2 := \E\|V_t - M^t\|_F^2$. Then multi-step LoRA drift obeys $\|d_{\mathrm{loc}}^t\|_F \le C_{\mathrm{loc}} H \eta_{\mathrm{loc}}$ (\cref{lem:lora-coercivity}), and
\begin{align}
\MoveEqLeft[0.6] \frac{1}{T}\sum_{t=t_0}^{t_0+T-1} \E\big[\mu_t \|P_{\mathcal{T}_t^0}(\nabla F(M^t))\|_F^2\big] \notag\\
&\le \frac{2(\E[F(V_{t_0})] - F^\star)}{\eta_{\mathrm{eff}} T} + 2 L \eta_{\mathrm{eff}} \sigma_g^2 + \frac{C_L L^2}{T}\sum_{t} \Gamma_t^2 \notag\\
&\; + C_{\mu} \big(\zeta_{\mathrm{het}}^2 + C_{\mathrm{loc}}^2 H^2 \eta_{\mathrm{loc}}^2\big) + 2 G_{\max} C_{\mathrm{loc}} H \eta_{\mathrm{loc}} \notag\\
&\; + \frac{2 G_{\max}}{T}\sum_{t} \E\|P_{\mathcal{N}_t^0}(e_{\mathrm{het}}^t)\|_F \notag\\
&\; + \frac{1}{T}\sum_{t}\!\Big(\frac{C_{\mu}\E\|\varepsilon_t\|_F^2}{2\eta_{\mathrm{eff}}^2} + \frac{2 G_{\max}\E\|P_{\mathcal{N}_t^0}(\E_t[\varepsilon_t])\|_F}{\eta_{\mathrm{eff}}}\Big),
\label{eq:stationarity-bound}
\end{align}
where sums run over $t \in \{t_0, \dots, t_0{+}T{-}1\}$, $C_{\mu} := \frac{8}{\mu_{\min}}{+}4$, $C_L := 2(\frac{8\sigma_{\max}^2}{\mu_{\min}}{+}\kappa_R{+}1)$, $F(V_{t_0}){-}F(M^{t_0}) \le G_{\max}\|E_{\mathrm{srv}}^{t_0}\|_F + \frac{L}{2}\|E_{\mathrm{srv}}^{t_0}\|_F^2$, and the linear normal floor is $\le 2 G_{\max}\zeta_{\mathrm{het}}$ (zero if $r_i{\le}k$, $F_i{=}F$, or $K_i^t{=}K_{\mathrm{ext}}^t$ for all $i$).
\end{theorem}

\paragraph{Scope, regimes, and partial participation.}
\cref{thm:convergence} (\cref{app:proof-thm3}) is an idealized full-participation, local-SGD, non-degenerate-spectrum ($\sigma_k(M^t){\ge}\sigma_{\min}{>}0, w_{\ge k}{>}0$) guarantee rather than a proof for AdamW, partial participation, or rank collapse (validated empirically in \cref{tab:scale-sensitivity}). Under \emph{ideal conservation} ($\beta{=}\gamma{=}1, \varepsilon_t{\equiv}0, \zeta_{\mathrm{het}}{=}0$), $\eta_{\mathrm{loc}} = \Theta(H^{-1} T^{-1/2})$ gives $O(T^{-1/2})$ stationarity when $\frac{1}{T}\sum_t \Gamma_t^2 = O(T^{-1/2})$. Under \emph{damped buffers} ($\beta,\gamma \in (0, 1)$, $\|\Delta_i^t\|_F = O(\eta_{\mathrm{eff}} G)$, $\chi_t \propto \eta_{\mathrm{eff}} G$), \cref{cor:buffer-bounded} gives $\frac{1}{T}\sum_t \Gamma_t^2 = O\!\big(\frac{\E\|E_{t_0}\|_F^2}{T(1-\gamma^2)} + \frac{\eta_{\mathrm{eff}}^2 G^2}{(1-\beta)^2(1-\gamma)^2}\big)$ (plus $O(\varepsilon_{\mathrm{q}}^2/(1{-}\gamma)^2)$ on unscaled grids), while unharvested modes (\cref{prop:kernel-coverage}) and $P_{\mathcal{N}_t^0}(e_{\mathrm{het}}^t)$ leave explicit floors. Under partial participation, \cref{prop:partial-participation} (\cref{app:partial-participation}) isolates cohort-weight drift $\Xi_{\mathrm{part}}^t$ and Horvitz--Thompson weighting ($w_i^t = p_i I_i^t / q_i$).

\subsection{Single-Invocation SecAgg Confidentiality}
\label{sec:security}

\begin{proposition}[Single-invocation aggregate confidentiality]
\label{prop:security}
In every round $t \ge 1$ of \cref{alg:dual-ef}, $(\widetilde{U}^t, \widetilde{V}^t)$ depend only on public $(M^t, E_{\mathrm{srv}}^t)$ and public seeds, and each $i \in \mathcal{A}_t$ submits one vector $u_i^t \in \mathbb{Z}_P^{d_t^{\mathrm{enc}}}$ to one call of threshold SecAgg $\Pi_{\mathrm{SA}}$ ($d_t^{\mathrm{enc}} = (d^o{+}d^i)s_t{+}1$ for $t{>}t_{\mathrm{boot}}$; $\max(d^o, d^i)s_{\mathrm{R}}{+}\min(d^o, d^i)s_{\mathrm{L}}{+}1$ at $t_{\mathrm{boot}}$). For any semi-honest coalition $\mathcal{C}_t = \{\mathsf{Srv}\} \cup \mathcal{C}_t^{\mathrm{cl}}$ within $\Pi_{\mathrm{SA}}$'s threshold, a PPT simulator $\operatorname{Sim}$ satisfies
\begin{equation}
\begin{aligned}
\operatorname{View}_{\mathcal{C}_t}^{\Pi_{\mathrm{Dual\text{-}EF}}}\!\big(1^\lambda, \mathrm{pub}_t, \{u_i^t\}_{i \in \mathcal{A}_t}\big)
&\approx_c \\
&\hspace{-4.2em} \operatorname{Sim}\!\big(1^\lambda, \mathrm{pub}_t, \{u_i^t\}_{i \in \mathcal{C}_t^{\mathrm{cl}}}, \mathsf{Out}_t\big),
\end{aligned}
\label{eq:secagg-sim}
\end{equation}
where $\mathsf{Out}_t = (\mathsf{accept}, \mathcal{U}_t, \sum_{i \in \mathcal{U}_t \setminus \mathcal{C}_t^{\mathrm{cl}}} u_i^t)$ if $|\mathcal{U}_t| \ge t_{\mathrm{th}}$ and $\mathsf{abort}$ otherwise; caches $e_i^t$ and ranks $r_i$ remain local (\cref{app:secagg-proof}).
\end{proposition}


\section{Experiments}
\label{sec:experiments}

\begin{table*}[!t]
\centering
\begin{minipage}[t]{0.475\textwidth}
\centering
\caption{OpenChat-3.5-7B (8-Task CS, $k{=}8$, ranks $[4..32]$, 12R, 12-bit; 3-seed mean $\pm$ SD).}
\label{tab:openchat7b}
\vspace{1pt}
\renewcommand{\arraystretch}{0.76}
\resizebox{\linewidth}{!}{%
\begin{tabular}{lclc}
\toprule
Method & Upload ($t \ge 2$) & R12 Acc (\%) $\uparrow$ & R12 NLL $\downarrow$ \\
\midrule
FedIT ($r_{\max}{=}32$) & $4.00\times$ & \gradbar[style=icml7b,error=0.36]{82.17}\,$\mathbf{82.17}{\scriptstyle\pm 0.36}$ & $0.1069{\scriptstyle\pm 0.0039}$ \\
FedASK (2-Stage) & $1.50\times + \Psi^t$ & \gradbar[style=icml7b,error=0.45]{80.75}\,$80.75{\scriptstyle\pm 0.45}$ & $0.1080{\scriptstyle\pm 0.0025}$ \\
Oblique-1Stage & $1.88\times$ & \gradbar[style=icml7b,error=0.07]{81.29}\,$81.29{\scriptstyle\pm 0.07}$ & $0.1031{\scriptstyle\pm 0.0040}$ \\
No-EF & $\mathbf{1.00\times}$ & \gradbar[style=icml7b,error=0.12]{81.38}\,$81.38{\scriptstyle\pm 0.12}$ & $0.1032{\scriptstyle\pm 0.0044}$ \\
\rowcolor{sagehighlight} \textbf{\method{}} (Ours, $\tau{=}\infty$) & $\mathbf{1.00\times}$ & \gradbar[style=icml7b,theme=teal,error=0.07]{81.46}\,$81.46{\scriptstyle\pm 0.07}$ & $\mathbf{0.1026}{\scriptstyle\pm 0.0041}$ \\
\rowcolor{sagehighlight} \textbf{\methodr{}} (Ours, $\tau{=}4$) & $1.25\times$ & \gradbar[style=icml7b,theme=teal,error=0.31]{81.58}\,$81.58{\scriptstyle\pm 0.31}$ & $\mathbf{0.1026}{\scriptstyle\pm 0.0042}$ \\
\bottomrule
\end{tabular}}
\end{minipage}\hfill
\begin{minipage}[t]{0.505\textwidth}
\centering
\caption{Native Flower \texttt{SecAgg+} ($n{=}8, t_{\mathrm{th}}{=}5, k{=}8$): $p{=}0\%$ (3 runs) and live $p{=}20\%$ crashes ($50$ draws; \cref{app:dropout-native}).}
\label{tab:flower-overhead}
\vspace{1pt}
\renewcommand{\arraystretch}{0.76}
\setlength{\tabcolsep}{3.0pt}
\resizebox{\linewidth}{!}{%
\begin{tabular}{lllc}
\toprule
Native Flower \texttt{SecAgg+} ($n{=}8, k{=}8$) & Time / Commit $\downarrow$ & Wire / Commit $\downarrow$ & Cmt \\
\midrule
\rowcolor{sagehighlight} \textbf{\method{}} (1-Stg, $p{=}0\%$) & \mbox{\gradbar[style=icmltime]{20.91}\,$\mathbf{20.9}{\scriptstyle\pm 1.7}$s} & \mbox{\gradbar[style=icmlwire]{67.06}\,$\mathbf{67.1}$MB} & $100\%$ \\
Tan-Norm-JS (1-Stg, $p{=}0\%$) & \mbox{\gradbar[style=icmltime]{22.16}\,$22.2{\scriptstyle\pm 3.0}$s} & \mbox{\gradbar[style=icmlwire]{118.69}\,$118.7$MB} & $100\%$ \\
FedASK (2-Stg, $p{=}0\%$) & \mbox{\gradbar[style=icmltime]{47.22}\,$47.2{\scriptstyle\pm 3.6}$s} & \mbox{\gradbar[style=icmlwire]{88.50}\,$88.5$MB} & $100\%$ \\
\midrule
\rowcolor{sagehighlight} \textbf{\method{}} (1-Stg, live $p{=}20\%$) & \mbox{\gradbar[style=icmltime]{34.53}\,$\mathbf{34.5}$s} & \mbox{\gradbar[style=icmlwire]{55.82}\,$\mathbf{55.8}$MB} & $\mathbf{96\%}$ \\
Tan-Norm-JS (1-Stg, live $p{=}20\%$) & \mbox{\gradbar[style=icmltime]{36.20}\,$36.2$s} & \mbox{\gradbar[style=icmlwire]{100.49}\,$100.5$MB} & $94\%$ \\
FedASK (2-Stg Relax, $p{=}20\%$) & \mbox{\gradbar[style=icmltime]{111.08}\,$111.1$s} & \mbox{\gradbar[style=icmlwire]{112.43}\,$112.4$MB} & $58\%$ \\
FedASK (2-Stg Strict, $p{=}20\%$) & \mbox{\gradbar[style=icmltime]{357.91}\,$357.9$s} & \mbox{\gradbar[style=icmlwire]{362.27}\,$362.3$MB} & $18\%$ \\
\bottomrule
\end{tabular}}
\end{minipage}
\vspace{-12pt}
\end{table*}

\begin{figure*}[!t]
\centering
\includegraphics[width=0.80\textwidth]{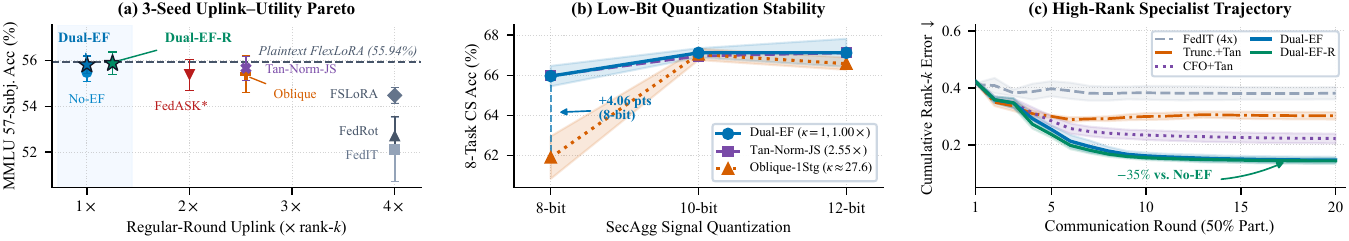}
\vspace{-10pt}
\caption{Three-seed Qwen2.5-1.5B ($k{=}4$, $\pm 1$ SD): (a)~uplink--MMLU Pareto (\cref{tab:main_multitask}, $^*$plus $\Psi^t$); (b)~bit-width stability (\cref{tab:lowbit}); (c)~20R specialist $\mathrm{CumErr}_k$ (\cref{tab:specialist-stress}).}
\label{fig:exp-suite}
\vspace{-12pt}
\end{figure*}

\subsection{Experimental Setup and Interface Taxonomy}
\label{sec:exp-setup}

We fine-tune Qwen2.5-1.5B-Instruct \citep{yang2024qwen25} ($56$ \texttt{q\_proj}/\texttt{v\_proj} layers, 16R, $H{=}8$ AdamW, LR $2{\times}10^{-4}{\to}2{\times}10^{-5}$) on 8-Task Commonsense \citep{fang2025federated}, 57-Subject MMLU \citep{hendrycks2021mmlu} (trained on \texttt{auxiliary\_train}, evaluated on disjoint \texttt{val} plus held-out \texttt{test}; \cref{app:protocol-repro}), and GSM8K CoT \citep{cobbe2021gsm8k}, plus OpenChat-3.5-7B \citep{wang2024openchat} ($64$ layers, 12R) under 12-bit SecAgg (3-seed mean $\pm$ SD for $k{=}4$, 7B, GSM8K). Comparators (\cref{tab:complexity-summary}) span factor-level SecAgg (FedIT, FFA-LoRA, FedRot-LoRA, FSLoRA), selective HE (SHE-LoRA), product-consistent SecAgg (FedASK, Oblique-1Stage, Tan-Norm-JS, No-EF), our \method{} ($\tau{=}\infty$) and \methodr{} ($\tau{=}4$) ($\beta{=}\gamma{=}0.90$), and plaintext server-product baselines (FLoRA, FlexLoRA, FedHera, FedHL, CFO-Oracle-$k$).

\subsection{Multi-Task Utility, Direct Baselines, and Cross-Scale Generalization}
\label{sec:main-results}

\paragraph{Utility--communication frontier and direct baselines (\cref{tab:main_multitask}, \cref{fig:exp-suite}a).}
Product-consistent SecAgg improves over factor averaging while cutting regular uploads up to $4\times$. Freezing $A$ (FFA-LoRA) limits adaptation, while FedIT and FedRot-LoRA trail by $1$--$3.8$ points despite $4.00\times$ upload. Among recent heterogeneous-rank baselines, \method{} ($1.00\times$) and \methodr{} ($1.25\times$ amort.) surpass selective-HE SHE-LoRA ($66.81\%$ CS, $55.29\%$ MMLU) at $11.0\times$ smaller 32-bit ring payload for \method{} ($8.8\times$ amort.\ / $8.7\times$ over 15R for \methodr{}; $2.08$ vs.\ $22.86$\,MiB/rnd; $29.3\times$ vs.\ packed 12-bit; \cref{tab:new-baselines-detail}) while protecting every coordinate. They also match or exceed plaintext FedHera ($66.73\%$ CS, $55.65\%$ MMLU) and FedHL ($66.08\%$ CS, $55.80\%$ MMLU at $k{=}4$; $66.94\%$ vs.\ \method{}'s $67.25\%$ at $k{=}8$) while enforcing cryptographic SecAgg, whereas plaintext aggregation lowers raw NLL; held-out MMLU \texttt{test} ($2{,}850$ ex.) tracks \texttt{val} within $\le 1.0$ pt (\cref{tab:mmlu-test-audit}).

\paragraph{Generative reasoning and 7B scaling (\cref{tab:openchat7b,tab:gsm8k}).}
On 3-seed GSM8K CoT (\cref{tab:gsm8k}), \method{} lifts exact match $+23.4$ points over base to $40.62\%$ with lowest answer NLL ($0.4756$), beating rank-$4$ FedASK by $3.0$ points at half the upload, while \methodr{} leads R08 EM ($42.06\%$). On OpenChat-3.5-7B (\cref{tab:openchat7b}), \method{} reaches $81.46\%$ and \methodr{} leads rank-$8$ SecAgg at $81.58\%$ ($+0.83$ over FedASK) with lowest NLL ($0.1026$). FedIT attains higher raw accuracy only via $4.00\times$ upload and a $4\times$ larger adapter at worse NLL.

\begin{figure}[!t]
\centering
\includegraphics[width=0.73\columnwidth]{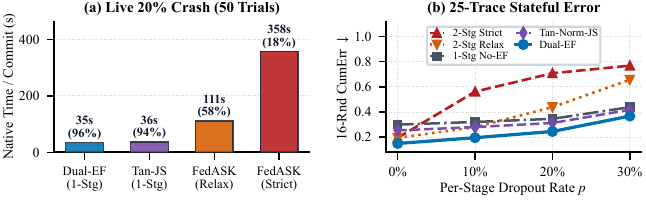}
\vspace{-10pt}
\caption{Dropout resilience ($n{=}8, t_{\mathrm{th}}{=}5, k{=}8$): (a)~native Flower \texttt{SecAgg+} live $p{=}20\%$ crashes ($50$ draws, \cref{tab:flower-overhead}); (b)~25-trace stateful error (\cref{tab:dropout-full}).}
\label{fig:dropout}
\vspace{-12pt}
\end{figure}

\subsection{Quantization, Dual-EF Roles, Scale, and Systems Overhead}
\label{sec:ablations-systems}

\paragraph{Low-bit quantization stability (\cref{fig:exp-suite}b, \cref{tab:lowbit}).}
Non-amplifying reconstruction prevents quantization blow-up at minimal upload. Dropping $12{\to}8$ bits degrades Oblique-1Stage ($\kappa{\approx}27.6$) by $4.7$ points to $61.90\%$, while \method{} keeps $65.96\%$ ($0.6170$ NLL), matching Tan-Norm-JS at $61\%$ less upload (BF16 slightly favors oblique sketching, tying gains to perturbation stability).

\begin{table}[!t]
\centering
\caption{Ablation of client and server EF (3-seed mean $\pm$ SD, 12-bit) on 1.5B ($k{=}4$) and 7B ($k{=}8$); full three-scale ablation and $N{=}20/32/64$ in \cref{tab:fivearm-full,tab:scale-n20-64}.}
\label{tab:ablation-n20}
\small
\renewcommand{\arraystretch}{0.70}
\setlength{\tabcolsep}{2.6pt}
\resizebox{\columnwidth}{!}{%
\begin{tabular}{lcccc}
\toprule
Configuration & Acc (\%) $\uparrow$ & NLL $\downarrow$ & $\mathrm{CumErr}_k$ $\downarrow$ & Harv.\ $\uparrow$ \\
\midrule
\multicolumn{5}{l}{\textit{Qwen2.5-1.5B ($k{=}4$, 16 rounds; 3-seed paired ablation)}} \\
No-EF (\cfodelta{} + Tan) & $\mathbf{67.17}{\scriptstyle\pm 0.41}$ & $0.2607{\scriptstyle\pm 0.0089}$ & $0.1316$ & $0.0\%$ \\
Server-EF only & $67.12{\scriptstyle\pm 0.60}$ & $0.2631{\scriptstyle\pm 0.0082}$ & $0.1360$ & $0.0\%$ \\
Client-EF only & $66.73{\scriptstyle\pm 0.24}$ & $\mathbf{0.2499}{\scriptstyle\pm 0.0060}$ & $\mathbf{0.1025}$ & $3.3\%$ \\
\rowcolor{sagehighlight} \textbf{\method{}} ($\tau{=}\infty$) & $66.90{\scriptstyle\pm 0.19}$ & $0.2505{\scriptstyle\pm 0.0065}$ & $0.1044$ & $3.5\%$ \\
\rowcolor{sagehighlight} \textbf{\methodr{}} ($\tau{=}4$) & $67.08{\scriptstyle\pm 0.38}$ & $0.2500{\scriptstyle\pm 0.0060}$ & $0.1036$ & $\mathbf{17.2\%}$ \\
\midrule
\multicolumn{5}{l}{\textit{OpenChat-3.5-7B ($k{=}8$, 12 rounds; 3-seed paired ablation)}} \\
No-EF (\cfodelta{} + Tan) & $81.46{\scriptstyle\pm 0.19}$ & $0.1031{\scriptstyle\pm 0.0045}$ & $0.7975$ & $0.0\%$ \\
Server-EF only & $81.50{\scriptstyle\pm 0.12}$ & $0.1030{\scriptstyle\pm 0.0044}$ & $0.7967$ & $0.0\%$ \\
Client-EF only & $81.38{\scriptstyle\pm 0.33}$ & $\mathbf{0.1025}{\scriptstyle\pm 0.0041}$ & $0.7898$ & $1.8\%$ \\
\rowcolor{sagehighlight} \textbf{\method{}} ($\tau{=}\infty$) & $81.50{\scriptstyle\pm 0.12}$ & $0.1026{\scriptstyle\pm 0.0042}$ & $0.7899$ & $1.9\%$ \\
\rowcolor{sagehighlight} \textbf{\methodr{}} ($\tau{=}4$) & $\mathbf{81.58}{\scriptstyle\pm 0.31}$ & $0.1026{\scriptstyle\pm 0.0042}$ & $\mathbf{0.7892}$ & $\mathbf{11.3\%}$ \\
\bottomrule
\end{tabular}}
\vspace{-12pt}
\end{table}

\paragraph{Complementary EF roles, scale, and theory checks (\cref{tab:ablation-n20,tab:fivearm-full,tab:scale-n20-64,tab:scale-sensitivity}).}
The five-variant ablation across 1.5B ($k{=}4, 8$) and 7B ($k{=}8$) isolates client vs.\ server roles. Client-EF drives most NLL and $\mathrm{CumErr}_k$ drops over No-EF yet relies on passive rotation ($1.8\%$--$8.8\%$ harvest) and dips slightly in accuracy; Server-EF alone recovers $0\%$ of normal modes. Pairing both in \method{} at equal upload lifts mean accuracy on all three configs ($+0.12$--$+0.17$ pts) and tightens spread on two of three ($\pm 0.19\%$ 1.5B $k{=}4$, $\pm 0.12\%$ 7B) at a tiny NLL/$\mathrm{CumErr}_k$ trade-off vs.\ Client-EF, while supplying $E_{\mathrm{srv}}^t$ for \methodr{}. Refresh lifts harvest $3.1\times$--$6.5\times$ ($17.2\%$/$27.0\%$ 1.5B, $11.3\%$ 7B): downstream gains depend on heterogeneity, rotation, and budget---recovering 1.5B $k{=}4$ accuracy (NLL $0.2500$ vs.\ $0.2499$) and leading 7B ($81.58\%$, $+0.21{\pm}0.07$ over Client-EF; $\mathrm{CumErr}_k$ $0.7892$), while 1.5B $k{=}8$ lowers NLL/$\mathrm{CumErr}_k$ without lifting accuracy. Under local SGD (\cref{thm:convergence}, \cref{tab:scale-sensitivity}), \methodr{} leads ($64.94\%$, $36.3\%$ harvest) and \method{} beats Client-EF on all metrics. Over FedIT, \method{} gains $+1.68$ pts at $N{=}20$ ($50\%$ part.), and \method{}/\methodr{} keep $+2.2$--$2.9$ pts ($\approx 1.0$ lower NLL) at $N{=}32, 64$ ($25\%$ part.) while cutting specialist $\mathrm{CumErr}_k$ $34\%$--$35\%$ (\cref{tab:specialist-stress}).

\paragraph{Native Flower \texttt{SecAgg+}, client overhead, and dropout (\cref{tab:flower-overhead,fig:dropout}).}
In native 8-client Flower~1.32.1 \texttt{SecAgg+} (shape-matched ring payloads), \method{} cuts $p{=}0\%$ latency $2.26\times$ vs.\ FedASK and traffic $1.77\times$ vs.\ Tan-Norm-JS. Over $50$ paired live $20\%$ OS-crash draws (\cref{app:dropout-native}), \method{} ($48/50$, $96.0\%$, Clopper--Pearson 95\% CI $[86.3, 99.5]\%$) runs $3.22\times$ faster/commit than relaxed FedASK ($29/50$) and $10.37\times$ faster than strict FedASK ($9/50$), vs.\ Tan-Norm-JS ($47/50$, $94.0\%$, $[83.5, 98.7]\%$, $3.07\times$/$9.89\times$); \method{} also cuts traffic $1.80\times$ vs.\ Tan-Norm-JS and $6.49\times$ vs.\ strict FedASK ($p{=}10\%, 30\%$ consistent). In per-client profiling (\cref{tab:client-profile}), \cfodelta{} tails add $\le 4.3\%$ step time ($0\%$ for $r_i{\ge}k$) and FP32 caching adds $1.0$--$2.1\%$/rnd; 32R, cache-rank, and low-$w_{\ge k}$ tests appear in \cref{tab:scale-sensitivity}.

\section{Conclusion and Limitations}
\label{sec:conclusion}

\method{} brings heterogeneous federated LoRA into one fixed-width SecAgg call via SVD-aligned \cfodelta{}, non-amplifying tangent reconstruction ($\kappa{=}1.0$), and dual-sided EF at $1.00\times$ rank-$k$ upload. Four boundaries remain: (i)~fixed-width linear operators miss $\ge(d^o{-}k)(d^i{-}k){-}k^2$ normal dimensions and trajectories in $\bigcap_{s\ge t}\mathcal{N}_s$ stay unobservable without rotation or probing (\cref{prop:kernel-coverage}); (ii)~\cref{thm:convergence} assumes idealized full-participation local SGD with non-degenerate spectrum; (iii)~\cfodelta{} tails add $\le 4.3\%$ step time ($2\times$ raw upload at $r_i{=}2, k{=}4$ vs.\ $8\times$ padded) and caching adds $0.52$--$4.16$\,MB ($57$--$122$\,ms); and (iv)~SecAgg provides no record-level DP.

\clearpage
\phantomsection\label{sec:impact}
\section*{Impact Statement}
This work advances privacy-preserving and resource-inclusive federated fine-tuning of large language models by enabling heterogeneous on-device LoRA adapters to aggregate within a single atomic secure-aggregation round. Reducing communication barriers for memory-constrained edge devices while preventing central servers from inspecting individual client factors broadens access to collaborative model customization. Because cryptographic secure aggregation protects individual uploads conditional on the released cohort sum rather than preventing memorization or membership inference from the final global adapter, deployments handling sensitive personal text should combine SecAgg with formal differential privacy and appropriate data governance.

\section*{AI Disclosure Statement}
Large language model assistants were used during preparation of this manuscript solely for language polishing, figure-drawing assistance, and code implementation. All algorithmic designs, theoretical derivations, experimental protocols, empirical evaluations, and scientific claims were produced, verified, and approved by the authors, who take full responsibility for all content.

\bibliography{sage_lora_references}
\bibliographystyle{icml2026}

\newpage
\appendix
\onecolumn


\section{Proof of Theorem~\ref{thm:rank-decomposition} and Scaling Confidence Intervals}
\label{app:proof-thm1}

\subsection{Algebraic Expansion under Truncated-SVD Aligned Initialization}
Let $M^t = U^t \Sigma^t (V^t)^\top$ with effective rank $a_t = \rank(M^t) \ge 1$, $(U^t)^\top U^t = I_{a_t}$, $(V^t)^\top V^t = I_{a_t}$, $P_{U^t} = U^t (U^t)^\top$, and $P_{V^t} = V^t (V^t)^\top$. Under the \cfodelta{} initialization \eqref{eq:cfo-init} with consistent unit LoRA scaling, client $i$ begins round $t$ from $(B_{i,0}^t, A_{i,0}^t)$ with frozen tail $T_i^t = M^t - [M^t]_{\min(r_i, a_t)}$ so that $T_i^t + B_{i,0}^t A_{i,0}^t = M^t$. After $H$ local steps yielding $B_{i,H}^t = B_{i,0}^t + \delta B_i^t$ and $A_{i,H}^t = A_{i,0}^t + \delta A_i^t$, expanding $\Delta_i^t$ in \eqref{eq:cfo-delta} gives
\begin{equation}
\Delta_i^t = (B_{i,0}^t + \delta B_i^t)(A_{i,0}^t + \delta A_i^t) - B_{i,0}^t A_{i,0}^t
= B_{i,0}^t \delta A_i^t + \delta B_i^t A_{i,0}^t + \delta B_i^t \delta A_i^t.
\label{eq:app-delta-expand}
\end{equation}
Applying the normal projector $P_{\mathcal{N}_t^0}(X) = (I - P_{U^t}) X (I - P_{V^t})$ to \eqref{eq:app-delta-expand} yields
\begin{equation}
\Delta_{i,N}^t = (I - P_{U^t}) B_{i,0}^t \delta A_i^t (I - P_{V^t})
+ (I - P_{U^t}) \delta B_i^t A_{i,0}^t (I - P_{V^t})
+ (I - P_{U^t}) \delta B_i^t \delta A_i^t (I - P_{V^t}).
\label{eq:app-normal-three}
\end{equation}
For \emph{every} client rank $r_i \ge 1$, \eqref{eq:cfo-init} places the nonzero columns of $B_{i,0}^t$ inside $\operatorname{span}(U_{:,1:\min(r_i, a_t)}^t) \subseteq \range(U^t)$ (and sets any extra columns to zero when $r_i > a_t$). Hence $(I - P_{U^t}) B_{i,0}^t = 0$ always, eliminating the first term in \eqref{eq:app-normal-three}.

\subsection{Part I: Sub-Rank and Equal-Rank Regime ($r_i \le a_t$)}
When $r_i \le a_t$, $A_{i,0}^t = (\Sigma_{1:r_i}^t)^{1/2} (V_{:,1:r_i}^t)^\top$ has rows strictly inside $\operatorname{span}((V^t)^\top)$, so $A_{i,0}^t (I - P_{V^t}) = 0$. Thus the second term in \eqref{eq:app-normal-three} also vanishes identically, leaving
\begin{equation}
\Delta_{i,N}^t = (I - P_{U^t}) \delta B_i^t \delta A_i^t (I - P_{V^t}).
\end{equation}
Because $I - P_{U^t}$ and $I - P_{V^t}$ are orthogonal projectors ($\|I - P_{U^t}\|_2 \le 1$, $\|I - P_{V^t}\|_2 \le 1$), submultiplicativity of the Frobenius norm gives
\begin{equation}
\|\Delta_{i,N}^t\|_F \le \|(I - P_{U^t}) \delta B_i^t\|_F \|\delta A_i^t (I - P_{V^t})\|_F \le \|\delta B_i^t\|_F \|\delta A_i^t\|_F.
\label{eq:app-part1-prod}
\end{equation}

\paragraph{SGD step-size bound.}
Let $G_{i,h}^t = \nabla_M \ell(W_0 + T_i^t + B_{i,h}^t A_{i,h}^t; \xi_{i,h}^t)$ denote client $i$'s stochastic layer gradient at local step $h \in \{0, \dots, H-1\}$, assuming $\|G_{i,h}^t\|_F \le G_{\max}$ and $\max\{\|B_{i,0}^t\|_2, \|A_{i,0}^t\|_2\} \le F_0$. By the chain rule, $\nabla_B = G_{i,h}^t (A_{i,h}^t)^\top$ and $\nabla_A = (B_{i,h}^t)^\top G_{i,h}^t$. Under step-size restriction $\eta_{\mathrm{loc}} H G_{\max} \le \ln 2$ (or $\eta_{\mathrm{loc}} H G_{\max} \le \frac{1}{2}$), let $M_h := \max\{\|B_{i,h}^t\|_2, \|A_{i,h}^t\|_2\}$. Since $M_{h+1} \le M_h + \eta_{\mathrm{loc}} G_{\max} M_h = (1 + \eta_{\mathrm{loc}} G_{\max}) M_h$, induction yields $M_h \le (1 + \eta_{\mathrm{loc}} G_{\max})^H F_0 \le e^{\eta_{\mathrm{loc}} H G_{\max}} F_0 \le 2 F_0$ for all $0 \le h < H$. Summing the factor updates gives
\begin{equation}
\|\delta B_i^t\|_F \le \sum_{h=0}^{H-1} \eta_{\mathrm{loc}} \|G_{i,h}^t\|_F \|A_{i,h}^t\|_2 \le 2 F_0 G_{\max} H \eta_{\mathrm{loc}}, \qquad
\|\delta A_i^t\|_F \le 2 F_0 G_{\max} H \eta_{\mathrm{loc}}.
\end{equation}
Substituting $\Upsilon_B = \Upsilon_A = 2 F_0 G_{\max}$ into \eqref{eq:app-part1-prod} gives $\|\Delta_{i,N}^t\|_F \le 4 F_0^2 G_{\max}^2 H^2 \eta_{\mathrm{loc}}^2$.

\paragraph{AdamW step-size bound.}
With fresh per-round AdamW moments $m_0 = 0, v_0 = 0$, weight decay $\lambda_w \ge 0$, and numerical stabilizer $\epsilon > 0$, each coordinate update at step $h$ has the form $\Delta \theta_{h} = -\eta_{\mathrm{loc}} \big(\frac{\hat{m}_{h}}{\sqrt{\hat{v}_{h}} + \epsilon} + \lambda_w \theta_h\big)$. Two standard boundedness conditions apply: (a) if factor gradients satisfy $\|\nabla_B\|_F \le G_B$, $\|\nabla_A\|_F \le G_A$ and the elementwise adaptive preconditioner $(\sqrt{\hat{v}_h} + \epsilon)^{-1}$ is bounded by $P_{\max} \le \epsilon^{-1}$ (with bias-correction factor $c_{\beta_1} = (1 - \beta_1)^{-1}$), then $\|\delta B_i^t\|_F \le H \eta_{\mathrm{loc}} (c_{\beta_1} P_{\max} G_B + \lambda_w \|B\|_F) =: \Upsilon_B H \eta_{\mathrm{loc}}$ and similarly $\|\delta A_i^t\|_F \le \Upsilon_A H \eta_{\mathrm{loc}}$; or (b) using the coordinate-wise Adam bound $|\hat{m}_{h} / (\sqrt{\hat{v}_{h}} + \epsilon)| \le \frac{1 - \beta_1}{\sqrt{1 - \beta_2}(1 - \gamma_{\mathrm{adam}})}$ \citep{kingma2014adam}, $\|\delta B_i^t\|_F \le c_{\mathrm{adam}} \sqrt{d^o r_i} H \eta_{\mathrm{loc}}$ and $\|\delta A_i^t\|_F \le c_{\mathrm{adam}} \sqrt{r_i d^i} H \eta_{\mathrm{loc}}$. In either case, \eqref{eq:app-part1-prod} yields $\|\Delta_{i,N}^t\|_F \le \Upsilon_B \Upsilon_A H^2 \eta_{\mathrm{loc}}^2 = O(H^2 \eta_{\mathrm{loc}}^2)$, proving Part~I.

\subsection{Part II: Super-Rank Regime ($r_i > a_t$) and Degenerate Counterexample}
When $r_i > a_t$, partition $B_{i,0}^t = [B_{\parallel}^t,\; 0_{d^o \times (r_i - a_t)}]$ and $A_{i,0}^t = [(A_{\parallel}^t)^\top,\; (R_i^t)^\top]^\top$, with $\delta B_i^t = [\delta B_{\parallel}^t,\; \delta B_{\mathrm{ext}}^t]$ and $\delta A_i^t = [(\delta A_{\parallel}^t)^\top,\; (\delta A_{\mathrm{ext}}^t)^\top]^\top$. Because $A_{\parallel}^t (I - P_{V^t}) = 0$, we have
\begin{equation}
A_{i,0}^t (I - P_{V^t}) = \begin{bmatrix} 0_{a_t \times d^i} \\ R_i^t (I - P_{V^t}) \end{bmatrix} = \begin{bmatrix} 0 \\ R_{i,\perp}^t \end{bmatrix}.
\end{equation}
Substituting this into the second term of \eqref{eq:app-normal-three} yields
\begin{equation}
(I - P_{U^t}) \delta B_i^t A_{i,0}^t (I - P_{V^t}) = (I - P_{U^t}) \delta B_{\mathrm{ext}}^t R_{i,\perp}^t,
\end{equation}
which establishes \eqref{eq:part2-decomp}. For $H = 1$ SGD step with layer gradient $G_i^t$, the initial zero block $B_{\mathrm{ext},0}^t = 0$ implies $\delta A_{\mathrm{ext}}^t = -\eta_{\mathrm{loc}} (B_{\mathrm{ext},0}^t)^\top G_i^t = 0$ and $\delta B_{\mathrm{ext}}^t = -\eta_{\mathrm{loc}} G_i^t (R_i^t)^\top$. Hence
\begin{equation}
\Delta_{i,N}^t = -\eta_{\mathrm{loc}} (I - P_{U^t}) G_i^t (R_i^t)^\top R_i^t (I - P_{V^t}) + \eta_{\mathrm{loc}}^2 (I - P_{U^t}) G_i^t (A_{\parallel}^t)^\top (B_{\parallel}^t)^\top G_i^t (I - P_{V^t}).
\label{eq:app-h1-exact}
\end{equation}
Let $L_1 := (I - P_{U^t}) G_i^t (R_i^t)^\top R_{i,\perp}^t$. Whenever $L_1 \neq 0$ (the generic non-degenerate case when $G_i^t$ has nonzero energy outside $\range(U^t)$ and non-trivial projection onto $\rowsp(R_i^t)$), the triangle inequality implies $\|\Delta_{i,N}^t\|_F = \eta_{\mathrm{loc}} \|L_1\|_F \pm O(\eta_{\mathrm{loc}}^2) = \Theta(\eta_{\mathrm{loc}})$ as $\eta_{\mathrm{loc}} \to 0$.

\paragraph{Explicit degenerate counterexample.}
To see why $r_i > a_t$ does \emph{not} unconditionally imply $\|\Delta_{i,N}^t\|_F = \Theta(\eta_{\mathrm{loc}})$, pick any nonzero rank-$a_t$ matrix $M^t = U^t \Sigma^t (V^t)^\top$, any $r_i > a_t$ with arbitrary $R_i^t$, and consider a local loss whose gradient satisfies $G_i^t = U^t Q^\top$ for some $Q \in \R^{d^i \times a_t}$ (so $\range(G_i^t) \subseteq \range(U^t)$). Then $(I - P_{U^t}) G_i^t = 0$, causing \emph{both} terms in \eqref{eq:app-h1-exact} to vanish ($\Delta_{i,N}^t = 0$ for all $H \ge 1$ if all minibatch gradients remain in $\range(U^t)$). Alternatively, if $(I - P_{U^t}) G_i^t \neq 0$ but $\rowsp(G_i^t) \subseteq \range(V^t)$ while $\rowsp(R_i^t) \subseteq \range(V^t)^\perp$, then $G_i^t (R_i^t)^\top = 0$, again annihilating $L_1$. This completes the proof of \cref{thm:rank-decomposition}. \qed

\begin{table}[t]
\centering
\caption{Ordinary least-squares log-log step-size scaling slopes ($\log \|\Delta_{i,\bullet}^t\|_F$ vs.\ $\log \eta_{\mathrm{loc}}$), 95\% Student-$t$ confidence intervals, and $R^2$ goodness-of-fit on Qwen2.5-1.5B-Instruct ($a_t = 8$, BoolQ local updates).}
\label{tab:gate3-slope-ci}
\small
\resizebox{\textwidth}{!}{%
\begin{tabular}{llccccccc}
\toprule
Optimizer & Steps $H$ & Rank $r_i$ & Regime & $\eta_{\mathrm{loc}}$ Fitting Range & $n$ & Tangent Slope ($\pm$ 95\% CI) & Normal Slope ($\pm$ 95\% CI) & Normal $R^2$ \\
\midrule
SGD & $H=1$ & $4$ & $r_i < a_t$ & $[10^{-4}, 3\times 10^{-3}]$ & $4$ & $1.0000 \pm 0.0000$ & $\mathbf{2.0000 \pm 0.0000}$ & $1.00000$ \\
SGD & $H=1$ & $8$ & $r_i = a_t$ & $[10^{-4}, 3\times 10^{-3}]$ & $4$ & $1.0000 \pm 0.0000$ & $\mathbf{2.0000 \pm 0.0000}$ & $1.00000$ \\
SGD & $H=1$ & $16$ & $r_i > a_t$ & $[10^{-4}, 3\times 10^{-3}]$ & $4$ & $1.0000 \pm 0.0000$ & $\mathbf{1.0000 \pm 0.0000}$ & $1.00000$ \\
\midrule
SGD & $H=5$ & $4$ & $r_i < a_t$ & $[10^{-4}, 3\times 10^{-3}]$ & $4$ & $0.9942 \pm 0.0073$ & $\mathbf{2.0017 \pm 0.0384}$ & $0.99996$ \\
SGD & $H=5$ & $8$ & $r_i = a_t$ & $[10^{-4}, 3\times 10^{-3}]$ & $4$ & $0.9979 \pm 0.0102$ & $\mathbf{1.9943 \pm 0.0309}$ & $0.99997$ \\
SGD & $H=5$ & $16$ & $r_i > a_t$ & $[10^{-4}, 3\times 10^{-3}]$ & $4$ & $0.9937 \pm 0.0209$ & $\mathbf{0.9951 \pm 0.0209}$ & $0.99995$ \\
\midrule
AdamW & $H=1$ & $4$ & $r_i < a_t$ & $[2\times 10^{-5}, 4\times 10^{-4}]$ & $5$ & $0.9993 \pm 0.0008$ & $\mathbf{2.0000 \pm 0.0000}$ & $1.00000$ \\
AdamW & $H=1$ & $8$ & $r_i = a_t$ & $[2\times 10^{-5}, 4\times 10^{-4}]$ & $5$ & $1.0003 \pm 0.0004$ & $\mathbf{2.0000 \pm 0.0000}$ & $1.00000$ \\
AdamW & $H=1$ & $16$ & $r_i > a_t$ & $[2\times 10^{-5}, 4\times 10^{-4}]$ & $5$ & $1.0001 \pm 0.0002$ & $\mathbf{1.0001 \pm 0.0002}$ & $1.00000$ \\
\midrule
AdamW & $H=5$ & $4$ & $r_i < a_t$ & $[2\times 10^{-5}, 4\times 10^{-4}]$ & $5$ & $0.9410 \pm 0.0393$ & $\mathbf{1.8703 \pm 0.0917}$ & $0.99928$ \\
AdamW & $H=5$ & $8$ & $r_i = a_t$ & $[2\times 10^{-5}, 4\times 10^{-4}]$ & $5$ & $0.9333 \pm 0.0419$ & $\mathbf{1.8700 \pm 0.0805}$ & $0.99945$ \\
AdamW & $H=5$ & $16$ & $r_i > a_t$ & $[2\times 10^{-5}, 4\times 10^{-4}]$ & $5$ & $0.9056 \pm 0.0412$ & $\mathbf{0.9277 \pm 0.0319}$ & $0.99965$ \\
\bottomrule
\end{tabular}}
\end{table}

\section{Proof of Proposition~\ref{prop:non-amplifying}}
\label{app:proof-prop1}

Substituting $\overline{Y}^t = \overline{\widetilde{\Delta}}^t \widetilde{V}^t + \mathcal{E}_Y^t$ and $\overline{Z}^t = (\widetilde{U}^t)^\top \overline{\widetilde{\Delta}}^t + \mathcal{E}_Z^t$ into \eqref{eq:tan-recon} gives
\begin{align}
\widehat{\Delta}_T^t
&= \widetilde{U}^t (\widetilde{U}^t)^\top \overline{\widetilde{\Delta}}^t + (I - P_{\widetilde{U}^t}) \overline{\widetilde{\Delta}}^t \widetilde{V}^t (\widetilde{V}^t)^\top
+ \underbrace{\widetilde{U}^t \mathcal{E}_Z^t + (I - P_{\widetilde{U}^t}) \mathcal{E}_Y^t (\widetilde{V}^t)^\top}_{=: \varepsilon_{\mathrm{quant}}^t} \notag\\
&= P_{\mathcal{T}_t}(\overline{\widetilde{\Delta}}^t) + \varepsilon_{\mathrm{quant}}^t.
\end{align}
Let $A_Z := \widetilde{U}^t \mathcal{E}_Z^t$ and $A_Y := (I - P_{\widetilde{U}^t}) \mathcal{E}_Y^t (\widetilde{V}^t)^\top$. Since $(\widetilde{U}^t)^\top (I - P_{\widetilde{U}^t}) = 0$, the trace inner product vanishes:
\begin{equation}
\langle A_Z, A_Y \rangle_F = \operatorname{tr}\!\big((\mathcal{E}_Z^t)^\top (\widetilde{U}^t)^\top (I - P_{\widetilde{U}^t}) \mathcal{E}_Y^t (\widetilde{V}^t)^\top\big) = 0.
\end{equation}
By the Pythagorean theorem in Frobenius norm, $\|\varepsilon_{\mathrm{quant}}^t\|_F^2 = \|A_Z\|_F^2 + \|A_Y\|_F^2$. Because $(\widetilde{U}^t)^\top \widetilde{U}^t = I_{s_t}$ and $(\widetilde{V}^t)^\top \widetilde{V}^t = I_{s_t}$, $\|A_Z\|_F^2 = \operatorname{tr}((\mathcal{E}_Z^t)^\top (\widetilde{U}^t)^\top \widetilde{U}^t \mathcal{E}_Z^t) = \|\mathcal{E}_Z^t\|_F^2$ and $\|A_Y\|_F^2 = \|(I - P_{\widetilde{U}^t}) \mathcal{E}_Y^t\|_F^2 \le \|\mathcal{E}_Y^t\|_F^2$, yielding \eqref{eq:unit-norm-transfer}. By contrast, single-stage oblique bilateral reconstruction \citep{tropp2017practical} factors $\overline{Y}^t = Q_Y R_Y$ (from $\overline{Y}^t = \overline{\Delta}^t \Omega^t, \overline{Z}^t = \Psi^t \overline{\Delta}^t$) and forms $Q_Y (\Psi^t Q_Y)^\dagger \overline{Z}^t$ (equivalently $\overline{Y}^t (\Psi^t \overline{Y}^t)^\dagger \overline{Z}^t$), amplifying perturbation $\mathcal{E}_Z^t$ by the core pseudoinverse norm $\|(\Psi^t Q_Y)^\dagger\|_2 = \sigma_{\min}^{-1}(\Psi^t Q_Y) \gg 1$ ($\approx 27.6$ on our Qwen2.5-1.5B layers). \qed

\section{Proof of Theorem~\ref{thm:conservation}, Corollary~\ref{cor:buffer-bounded}, and Proposition~\ref{prop:kernel-coverage}}
\label{app:proof-thm2}

\paragraph{Proof of Theorem~\ref{thm:conservation}.}
Under full participation with fixed convex weights $\{p_i\}_{i=1}^N$, $\overline{\widetilde{\Delta}}^t = \sum_{i=1}^N p_i (\Delta_i^t + \beta e_i^t) = D_t + \beta C_t$. From the server update \eqref{eq:server-cache} and residual definition $R_{\mathrm{srv}}^t := (S_{\mathrm{eff}}^t - M^{t+1}) - E_{t+1}$,
\begin{equation}
M^{t+1} + E_{t+1} = S_{\mathrm{eff}}^t - R_{\mathrm{srv}}^t = M^t + \gamma E_t + P_{\mathcal{T}_t}(D_t + \beta C_t) + \varepsilon_{\mathrm{quant}}^t - R_{\mathrm{srv}}^t.
\label{eq:app-srv-sum}
\end{equation}
From the client cache update \eqref{eq:client-cache} and linearity of $P_{\mathcal{N}_t}$,
\begin{equation}
C_{t+1} = \sum_{i=1}^N p_i e_i^{t+1} = \sum_{i=1}^N p_i P_{\mathcal{N}_t}(\widetilde{\Delta}_i^t) - R_{\mathrm{cli}}^t = P_{\mathcal{N}_t}(D_t + \beta C_t) - R_{\mathrm{cli}}^t.
\label{eq:app-cli-sum}
\end{equation}
Adding \eqref{eq:app-srv-sum} and \eqref{eq:app-cli-sum} and applying $P_{\mathcal{T}_t}(X) + P_{\mathcal{N}_t}(X) = X$ for $X = D_t + \beta C_t$ gives
\begin{equation}
V_{t+1} = M^{t+1} + E_{t+1} + C_{t+1} = M^t + \gamma E_t + D_t + \beta C_t + \varepsilon_{\mathrm{quant}}^t - R_{\mathrm{srv}}^t - R_{\mathrm{cli}}^t.
\end{equation}
Subtracting $V_t = M^t + E_t + C_t$ yields $V_{t+1} - V_t = D_t + (\gamma - 1)E_t + (\beta - 1)C_t + \varepsilon_{\mathrm{quant}}^t - R_{\mathrm{srv}}^t - R_{\mathrm{cli}}^t$. \qed

\paragraph{Proof of Corollary~\ref{cor:buffer-bounded}.}
For any matrix $X$, truncated SVD satisfies $\|[X]_r\|_F^2 = \sum_{j=1}^r \sigma_j^2(X) \le \sum_{j \ge 1} \sigma_j^2(X) = \|X\|_F^2$, and orthogonal normal projection satisfies $\|P_{\mathcal{N}_t}(X)\|_F \le \|X\|_F$. Thus for each client $i$ and $t \ge t_0$,
\begin{equation}
\|e_i^{t+1}\|_F \le \|P_{\mathcal{N}_t}(\Delta_i^t + \beta e_i^t)\|_F \le \|\Delta_i^t\|_F + \beta \|e_i^t\|_F \le \Delta_{\max} + \beta \|e_i^t\|_F.
\end{equation}
Unrolling from post-bootstrap $e_i^{t_0} = 0$ over $s \ge 0$ steps gives $\|e_i^{t_0+s}\|_F \le \Delta_{\max} \sum_{j=0}^{s-1} \beta^j = \frac{1-\beta^s}{1-\beta}\Delta_{\max}$, and convexity gives $\|C_{t_0+s}\|_F \le \frac{1-\beta^s}{1-\beta}\Delta_{\max} \le \frac{\Delta_{\max}}{1-\beta}$.

For the server buffer, note that $M^t$ has $\rank(M^t) \le k$, whereas $M^{t+1} = [S_{\mathrm{eff}}^t]_k$ minimizes $\|S_{\mathrm{eff}}^t - Y\|_F$ over all matrices $Y$ with $\rank(Y) \le k$ by the Eckart--Young--Mirsky theorem. Comparing against the feasible rank-$\le k$ candidate $Y = M^t$ gives
\begin{equation}
\|E_{t+1}\|_F = \|[S_{\mathrm{eff}}^t - M^{t+1}]_{r_E}\|_F \le \|S_{\mathrm{eff}}^t - [S_{\mathrm{eff}}^t]_k\|_F \le \|S_{\mathrm{eff}}^t - M^t\|_F = \|\gamma E_t + \widehat{\Delta}_T^t\|_F.
\end{equation}
Since $\|\widehat{\Delta}_T^t\|_F \le \|P_{\mathcal{T}_t}(D_t + \beta C_t)\|_F + \|\varepsilon_{\mathrm{quant}}^t\|_F \le \Delta_{\max} + \frac{\beta}{1-\beta}\Delta_{\max} + \varepsilon_{\mathrm{q}} = \frac{\Delta_{\max}}{1-\beta} + \varepsilon_{\mathrm{q}}$, we obtain $\|E_{t+1}\|_F \le \gamma \|E_t\|_F + \frac{\Delta_{\max}}{1-\beta} + \varepsilon_{\mathrm{q}}$. Unrolling from arbitrary post-bootstrap server buffer $E_{t_0} = E_{\mathrm{srv}}^{t_0}$ establishes \eqref{eq:buffer-bounds}. Averaging $\Gamma_{t_0+s}^2 = \E\|E_{t_0+s} + C_{t_0+s}\|_F^2 \le 2\E\|E_{t_0+s}\|_F^2 + 2\E\|C_{t_0+s}\|_F^2$ over $s \in \{0, \dots, T-1\}$ yields the decaying initial-buffer transient $\frac{4}{T}\sum_{s=0}^{T-1}\gamma^{2s}\E\|E_{t_0}\|_F^2 \le \frac{4\E\|E_{t_0}\|_F^2}{T(1-\gamma^2)}$ alongside the steady-state envelope $O\big(\frac{\Delta_{\max}^2}{(1-\beta)^2(1-\gamma)^2} + \frac{\varepsilon_{\mathrm{q}}^2}{(1-\gamma)^2}\big)$. Note also that $\|R_{\mathrm{srv}}^t\|_F \le \|S_{\mathrm{eff}}^t - [S_{\mathrm{eff}}^t]_k\|_F$ and $\|R_{\mathrm{cli},i}^t\|_F \le \|P_{\mathcal{N}_t}(\widetilde{\Delta}_i^t)\|_F$ are uniformly bounded by the same envelopes. \qed

\paragraph{Proof of Proposition~\ref{prop:kernel-coverage}.}
\emph{Part (i):} Suppose a single-round linear measurement operator $\mathcal{A}: \R^{d^o \times d^i} \to \R^m$ ($m = k(d^o + d^i)$, $a_t = k$) permits exact linear recovery of $P_{\mathcal{T}_t}(X)$ for every $X \in \R^{d^o \times d^i}$; i.e., there exists a linear reconstruction map $\mathcal{R}: \R^m \to \mathcal{T}_t$ such that $\mathcal{R}(\mathcal{A}(X)) = P_{\mathcal{T}_t}(X)$ for all $X \in \R^{d^o \times d^i}$. Restricting to $X \in \mathcal{T}_t$ yields $\mathcal{R}(\mathcal{A}(X)) = X$, so $\mathcal{A}|_{\mathcal{T}_t}$ is injective and $\dim\mathcal{A}(\mathcal{T}_t) = \dim(\mathcal{T}_t) = k(d^o + d^i - k)$ (subtracting the $k^2$ overlap between $\operatorname{col}(U^t)$ and $\operatorname{row}(V^t)$). Restricting to $Y \in \mathcal{N}_t$ yields $\mathcal{R}(\mathcal{A}(Y)) = 0$. If $z \in \mathcal{A}(\mathcal{T}_t) \cap \mathcal{A}(\mathcal{N}_t)$, write $z = \mathcal{A}(X) = \mathcal{A}(Y)$ with $X \in \mathcal{T}_t, Y \in \mathcal{N}_t$; applying $\mathcal{R}$ gives $X = \mathcal{R}(\mathcal{A}(X)) = \mathcal{R}(\mathcal{A}(Y)) = 0$, hence $z = 0$ and $\mathcal{A}(\mathcal{T}_t) \cap \mathcal{A}(\mathcal{N}_t) = \{0\}$. Therefore the direct sum lies inside $\R^m$, so
\begin{equation}
m \ge \dim\big(\mathcal{A}(\mathcal{T}_t) \oplus \mathcal{A}(\mathcal{N}_t)\big) = \dim(\mathcal{T}_t) + \rank(\mathcal{A}|_{\mathcal{N}_t}),
\end{equation}
which rearranges to $\rank(\mathcal{A}|_{\mathcal{N}_t}) \le m - k(d^o + d^i - k) = k^2$. By rank--nullity on $\mathcal{N}_t$ ($\dim\mathcal{N}_t = (d^o - k)(d^i - k)$), $\dim(\ker\mathcal{A} \cap \mathcal{N}_t) = \dim(\mathcal{N}_t) - \rank(\mathcal{A}|_{\mathcal{N}_t}) \ge (d^o - k)(d^i - k) - k^2$, establishing \eqref{eq:obs-dim-bound}. (For Qwen2.5-1.5B's $1536{\times}1536$ \texttt{q\_proj} layers at $k{=}4$, $m{=}12{,}288$, $\dim\mathcal{T}_t{=}12{,}272$, $\rank(\mathcal{A}|_{\mathcal{N}_t}) \le 16$, and $\dim(\ker\mathcal{A}\cap\mathcal{N}_t) \ge 2{,}347{,}008$ out of $2{,}347{,}024$. This bound relies on exact tangent recovery and single-round linear measurement, and does not rule out nonlinear encoders or multi-round interactive schemes; for \method{}'s specific operator $\mathcal{L}_t$, the redundant $k^2$ coordinates satisfy $(U^t)^\top Y_i^t = Z_i^t V^t$, so $\rank(\mathcal{L}_t|_{\mathcal{N}_t}) = 0$.)

\emph{Part (ii):} Let $d^o, d^i \ge 2$, $k = 1$, $M^t = e_1 e_1^\top$ (so $U^t = e_1, V^t = e_1$), $E_{\mathrm{srv}}^t = 0$, $e_i^t = \alpha_t e_2 e_2^\top$ ($\alpha_t \ge 0$), $e_j^t = 0$ ($j \neq i$), and suppose at each round $s \ge t$ client $i$ produces $\Delta_i^s = c_s e_2 e_2^\top$ ($c_s \ge 0$, $c_t > 0$) while $\Delta_j^s = 0$ for $j \neq i$. By induction on $s \ge t$, suppose $M^s = e_1 e_1^\top$, $E_{\mathrm{srv}}^s = 0$, $e_i^s = \alpha_s e_2 e_2^\top$, and $e_j^s = 0$ ($j \neq i$). Because $E_{\mathrm{srv}}^s = 0$, \cref{alg:dual-ef} sets $(\widetilde{U}^s, \widetilde{V}^s) = (e_1, e_1)$ regardless of $\tau \ge 1$. Then $\widetilde{\Delta}_i^s = (c_s + \beta \alpha_s) e_2 e_2^\top$ satisfies $\widetilde{\Delta}_i^s e_1 = 0$ and $e_1^\top \widetilde{\Delta}_i^s = 0$, so $Y_i^s = 0$, $Z_i^s = 0$, $\widehat{\Delta}_T^s = 0$, $S_{\mathrm{eff}}^s = e_1 e_1^\top$, $M^{s+1} = [e_1 e_1^\top]_1 = e_1 e_1^\top$, and $E_{\mathrm{srv}}^{s+1} = 0$, while $e_i^{s+1} = (c_s + \beta \alpha_s) e_2 e_2^\top$, $e_j^{s+1} = 0$, and $P_{\mathcal{T}_s}(e_i^s) = 0$. Hence boundedness ($\alpha_s \le \max\{\alpha_t, c_{\max}/(1-\beta)\}$) does not imply entry into $M^s$ along trajectories remaining strictly inside $\bigcap_{s \ge t} \mathcal{N}_s$.

\emph{Part (iii):} Suppose over $s \in \{t, \dots, t+L-1\}$ client $i$ participates with $R_{\mathrm{cli},i}^s = 0$ and $\Delta_i^s = 0$. Then $e_i^{s+1} = \beta P_{\mathcal{N}_s}(e_i^s)$, so $e_i^{t+L} = \beta^L P_{\mathcal{N}_{t+L-1}} \cdots P_{\mathcal{N}_t}(e_i^t)$ and $\|e_i^{t+L}\|_F^2 \le (1-\rho)\beta^{2L}\|e_i^t\|_F^2$. Moreover, orthogonal decomposition $\|P_{\mathcal{T}_s}(\beta e_i^s)\|_F^2 + \|e_i^{s+1}\|_F^2 = \beta^2 \|e_i^s\|_F^2$ implies
\begin{equation}
\sum_{s=t}^{t+L-1} \beta^{2(t+L-1-s)} \|P_{\mathcal{T}_s}(\beta e_i^s)\|_F^2 = \beta^{2L}\|e_i^t\|_F^2 - \|e_i^{t+L}\|_F^2 \ge \rho \beta^{2L} \|e_i^t\|_F^2.
\end{equation}
Since $\beta \in (0, 1]$ implies $\beta^{2(t+L-1-s)} \le 1$, $\sum_{s=t}^{t+L-1} \|P_{\mathcal{T}_s}(\beta e_i^s)\|_F^2 \ge \rho \beta^{2L}\|e_i^t\|_F^2$. More generally, with nonzero injections $\Delta_i^s$, rank-$r_{e,i}$ truncation $R_{\mathrm{cli},i}^s$, and participation indicator $I_i^s \in \{0, 1\}$ (requiring $L$ active participations $s_1 < \dots < s_L$ across which $\|P_{\mathcal{N}_{s_L}}\cdots P_{\mathcal{N}_{s_1}}(X)\|_F^2 \le (1-\rho)\|X\|_F^2$, since $e_i^{s+1} = e_i^s$ on skipped rounds), triangle inequality gives $\|e_i^{s_L+1}\|_F \le \sqrt{1-\rho}\,\beta^L \|e_i^{s_1}\|_F + \sum_{\ell=1}^L \beta^{L-\ell}\big(\|P_{\mathcal{N}_{s_\ell}}(\Delta_i^{s_\ell})\|_F + \|R_{\mathrm{cli},i}^{s_\ell}\|_F\big)$. \qed

\section{Proof of Theorem~\ref{thm:convergence} and LoRA Coercivity Lemma}
\label{app:proof-thm3}

Recall $\mathcal{P}_{i,t}(G) := B_{i,0}^t (B_{i,0}^t)^\top G + G (A_{i,0}^t)^\top A_{i,0}^t$ and $\mathcal{P}_t(G) := \sum_{i=1}^N p_i \mathcal{P}_{i,t}(G)$, where $(B_{i,0}^t, A_{i,0}^t)$ are initialized from $M^t = U^t \Sigma^t (V^t)^\top$ via \cfodelta{} \eqref{eq:cfo-init}. Let $w_{\ge j} := \sum_{i: r_i \ge j} p_i$ ($1 = w_{\ge 1} \ge \dots \ge w_{\ge k} > 0$), $D_L^t := \operatorname{diag}(w_{\ge 1}\sigma_1^t, \dots, w_{\ge k}\sigma_k^t)$, and $K_{\mathrm{ext}}^t := \sum_{i: r_i > k} p_i (R_i^t)^\top R_i^t \succeq 0$.

\begin{lemma}[Tangent coercivity and multi-step drift control of \cfodelta{} LoRA]
\label{lem:lora-coercivity}
Under \cref{ass:smooth,ass:direction} with $\eta_{\mathrm{eff}} G_{\max} \le \ln 2$:
\begin{enumerate}
\item \emph{Exact operator structure and Riemannian coercivity:} $\mathcal{P}_t(G) = \mathcal{P}_t^{\parallel}(G) + G K_{\mathrm{ext}}^t$, where $\mathcal{P}_t^{\parallel}(G) := U^t D_L^t (U^t)^\top G + G V^t D_L^t (V^t)^\top \in \mathcal{T}_t^0$ satisfies $\|\mathcal{P}_t^{\parallel}(G)\|_F \le 2\sigma_{\max}\|P_{\mathcal{T}_t^0}(G)\|_F$, $\|G K_{\mathrm{ext}}^t\|_F^2 \le \kappa_R \|G\|_{K_{\mathrm{ext}}^t}^2$ ($\|G\|_{K_{\mathrm{ext}}^t}^2 := \operatorname{tr}(G K_{\mathrm{ext}}^t G^\top)$), and for every $G \in \R^{d^o \times d^i}$,
\begin{equation}
\langle G, \mathcal{P}_t(G) \rangle_F \ge \mu_t \|P_{\mathcal{T}_t^0}(G)\|_F^2 + \|G\|_{K_{\mathrm{ext}}^t}^2, \qquad \mu_t = w_{\ge k}\sigma_k(M^t) \ge \mu_{\min} > 0.
\label{eq:app-coercivity}
\end{equation}
\item \emph{Explicit $O(H\eta_{\mathrm{loc}})$ local drift (requiring \cfodelta{}):} Writing $\E_t[g_t] = \mathcal{P}_t(\nabla F(M^t)) + e_{\mathrm{het}}^t + d_{\mathrm{loc}}^t$ with $e_{\mathrm{het}}^t := \sum_{i=1}^N p_i (\mathcal{P}_{i,t} - \mathcal{P}_t)(\nabla F_i(M^t))$, the multi-step and bilinear residual $d_{\mathrm{loc}}^t := \E_t[g_t] - \sum_{i=1}^N p_i \mathcal{P}_{i,t}(\nabla F_i(M^t))$ obeys
\begin{equation}
\|d_{\mathrm{loc}}^t\|_F \le C_{\mathrm{loc}} H \eta_{\mathrm{loc}}, \qquad C_{\mathrm{loc}} := 4 F_0^2 G_{\max}\big(2 L F_0^2 + 3 G_{\max}\big),
\label{eq:app-drift-bound}
\end{equation}
where $F_0 := \max\{\sqrt{\sigma_{\max}}, \max_i \|R_i^t\|_2, \sqrt{\sigma_{\max} + \max_i \|R_i^t\|_2^2}\}$. Without \cfodelta{}'s frozen tail $T_i^t$, sub-rank clients evaluate step-$0$ gradients at $W_0 + [M^t]_{r_i}$, adding a non-vanishing $O(L F_0^2 \|M^t - [M^t]_{r_i}\|_F)$ bias to $d_{\mathrm{loc}}^t$.
\end{enumerate}
\end{lemma}

\begin{proof}
For (1), by \eqref{eq:cfo-init}, $\sum_{i=1}^N p_i B_{i,0}^t (B_{i,0}^t)^\top = U^t D_L^t (U^t)^\top$ and $\sum_{i=1}^N p_i (A_{i,0}^t)^\top A_{i,0}^t = V^t D_L^t (V^t)^\top + K_{\mathrm{ext}}^t$. Since $D_L^t \succeq \mu_t I_k$, writing $P_{\mathcal{T}_t^0}(G) = G_{UV} + G_{U\perp} + G_{\perp V}$ with mutually orthogonal blocks $G_{UV} = P_{U^t} G P_{V^t}$, $G_{U\perp} = P_{U^t} G (I - P_{V^t})$, $G_{\perp V} = (I - P_{U^t}) G P_{V^t}$ gives
\begin{align}
\langle G, \mathcal{P}_t(G) \rangle_F
&= \operatorname{tr}\!\big(G^\top U^t D_L^t (U^t)^\top G\big) + \operatorname{tr}\!\big(G V^t D_L^t (V^t)^\top G^\top\big) + \|G\|_{K_{\mathrm{ext}}^t}^2 \notag\\
&\ge \mu_t \big(\|P_{U^t} G\|_F^2 + \|G P_{V^t}\|_F^2\big) + \|G\|_{K_{\mathrm{ext}}^t}^2 \notag\\
&= \mu_t \big(2\|G_{UV}\|_F^2 + \|G_{U\perp}\|_F^2 + \|G_{\perp V}\|_F^2\big) + \|G\|_{K_{\mathrm{ext}}^t}^2
\ge \mu_t \|P_{\mathcal{T}_t^0}(G)\|_F^2 + \|G\|_{K_{\mathrm{ext}}^t}^2.
\end{align}
Moreover, $\|\mathcal{P}_t^{\parallel}(G)\|_F \le \|U^t D_L^t (U^t)^\top G\|_F + \|G V^t D_L^t (V^t)^\top\|_F \le \sigma_{\max}(\|P_{U^t} G\|_F + \|G P_{V^t}\|_F) \le 2\sigma_{\max}\|P_{\mathcal{T}_t^0}(G)\|_F$.

For (2), under \cfodelta{}, $M_{i,0}^t = T_i^t + B_{i,0}^t A_{i,0}^t = M^t$ for every $i$. By the induction bound in \cref{app:proof-thm1}, $\max\{\|B_{i,h}^t\|_2, \|A_{i,h}^t\|_2\} \le 2 F_0$, $\|B_{i,h}^t - B_{i,0}^t\|_F \le 2 F_0 G_{\max} h \eta_{\mathrm{loc}}$, $\|A_{i,h}^t - A_{i,0}^t\|_F \le 2 F_0 G_{\max} h \eta_{\mathrm{loc}}$, and $\|M_{i,h}^t - M^t\|_F \le 8 F_0^2 G_{\max} h \eta_{\mathrm{loc}}$ for all $0 \le h < H$. Expanding $-\Delta_i^t / (H\eta_{\mathrm{loc}}) = \frac{1}{H}\sum_{h=0}^{H-1}\big(B_{i,0}^t (B_{i,h}^t)^\top G_{i,h}^t + G_{i,h}^t (A_{i,h}^t)^\top A_{i,0}^t\big) - \frac{1}{H\eta_{\mathrm{loc}}}\delta B_i^t \delta A_i^t$ and taking $\E_t[\cdot]$ with $\E[G_{i,h}^t \mid \mathcal{F}_{t,h}] = \nabla F_i(M_{i,h}^t)$ yields
\begin{align}
\|d_{\mathrm{loc},i}^t\|_F
&\le \frac{1}{H}\sum_{h=0}^{H-1} \Big(2 F_0^2 \|\nabla F_i(M_{i,h}^t) - \nabla F_i(M^t)\|_F \notag\\
&\qquad + 6 F_0 G_{\max} \max\{\|B_{i,h}^t - B_{i,0}^t\|_F, \|A_{i,h}^t - A_{i,0}^t\|_F\}\Big) + \frac{\E_t\|\delta B_i^t\|_F \|\delta A_i^t\|_F}{H\eta_{\mathrm{loc}}} \notag\\
&\le \big(8 L F_0^4 G_{\max} + 10 F_0^2 G_{\max}^2\big) H \eta_{\mathrm{loc}} \le C_{\mathrm{loc}} H \eta_{\mathrm{loc}}. \qedhere
\end{align}
\end{proof}

\paragraph{Proof of Theorem~\ref{thm:convergence}.}
Let $G_t := \nabla F(M^t)$, $\delta_t := \nabla F(V_t) - G_t$ ($\|\delta_t\|_F \le L \|R_t\|_F$), and $u_t := e_{\mathrm{het}}^t + d_{\mathrm{loc}}^t$. Here $\E_t[\cdot]$ conditions on $(M^t, E_t, \{e_i^t\})$ and the round-$t$ seed matrices $\{R_i^t\}$ (averaging over round-$t$ minibatch noise); by Cauchy--Schwarz and \cref{lem:lora-coercivity}(2), $\|u_t\|_F^2 \le 2\zeta_{\mathrm{het}}^2 + 2 C_{\mathrm{loc}}^2 H^2 \eta_{\mathrm{loc}}^2$ and $\|P_{\mathcal{N}_t^0}(u_t)\|_F \le \|P_{\mathcal{N}_t^0}(e_{\mathrm{het}}^t)\|_F + C_{\mathrm{loc}} H \eta_{\mathrm{loc}}$. From $L$-smoothness at $V_t$,
\begin{align}
\E_t[F(V_{t+1})]
&\le F(V_t) - \eta_{\mathrm{eff}} \langle G_t, \mathcal{P}_t(G_t) \rangle_F - \eta_{\mathrm{eff}} \langle G_t, u_t \rangle_F + \langle G_t, \E_t[\varepsilon_t] \rangle_F \notag\\
&\quad - \eta_{\mathrm{eff}} \langle \delta_t, \mathcal{P}_t(G_t) \rangle_F - \eta_{\mathrm{eff}} \langle \delta_t, u_t \rangle_F + \langle \delta_t, \E_t[\varepsilon_t] \rangle_F \notag\\
&\quad + 2 L \eta_{\mathrm{eff}}^2 \|\mathcal{P}_t(G_t)\|_F^2 + 2 L \eta_{\mathrm{eff}}^2 \|u_t\|_F^2 + L \eta_{\mathrm{eff}}^2 \sigma_g^2 + L \E_t\|\varepsilon_t\|_F^2.
\label{eq:app-expanded-descent}
\end{align}
By \cref{lem:lora-coercivity}(1), $-\eta_{\mathrm{eff}}\langle G_t, \mathcal{P}_t(G_t)\rangle_F \le -\eta_{\mathrm{eff}}\mu_t \|P_{\mathcal{T}_t^0}(G_t)\|_F^2 - \eta_{\mathrm{eff}}\|G_t\|_{K_{\mathrm{ext}}^t}^2$ and $2 L \eta_{\mathrm{eff}}^2 \|\mathcal{P}_t(G_t)\|_F^2 \le 16 L \eta_{\mathrm{eff}}^2 \sigma_{\max}^2 \|P_{\mathcal{T}_t^0}(G_t)\|_F^2 + 4 L \eta_{\mathrm{eff}}^2 \kappa_R \|G_t\|_{K_{\mathrm{ext}}^t}^2$. Decomposing $G_t = P_{\mathcal{T}_t^0}(G_t) + P_{\mathcal{N}_t^0}(G_t)$ (with $\|P_{\mathcal{N}_t^0}(G_t)\|_F \le G_{\max}$) and applying Young's inequality:
\begin{align}
-\eta_{\mathrm{eff}} \langle \delta_t, \mathcal{P}_t(G_t) \rangle_F &\le \frac{\eta_{\mathrm{eff}}\mu_t}{8}\|P_{\mathcal{T}_t^0}(G_t)\|_F^2 + \frac{8\eta_{\mathrm{eff}}\sigma_{\max}^2}{\mu_{\min}}\|\delta_t\|_F^2 + \frac{\eta_{\mathrm{eff}}}{4}\|G_t\|_{K_{\mathrm{ext}}^t}^2 + \eta_{\mathrm{eff}}\kappa_R \|\delta_t\|_F^2, \\
-\eta_{\mathrm{eff}} \langle G_t, u_t \rangle_F &\le \frac{\eta_{\mathrm{eff}}\mu_t}{8}\|P_{\mathcal{T}_t^0}(G_t)\|_F^2 + \frac{2\eta_{\mathrm{eff}}}{\mu_{\min}}\|P_{\mathcal{T}_t^0}(u_t)\|_F^2 + \eta_{\mathrm{eff}} G_{\max}\|P_{\mathcal{N}_t^0}(u_t)\|_F, \label{eq:app-young-u} \\
\langle G_t, \E_t[\varepsilon_t] \rangle_F &\le \frac{\eta_{\mathrm{eff}}\mu_t}{8}\|P_{\mathcal{T}_t^0}(G_t)\|_F^2 + \frac{2}{\eta_{\mathrm{eff}}\mu_{\min}}\E_t\|\varepsilon_t\|_F^2 + G_{\max}\|P_{\mathcal{N}_t^0}(\E_t[\varepsilon_t])\|_F, \\
-\eta_{\mathrm{eff}} \langle \delta_t, u_t \rangle_F + \langle \delta_t, \E_t[\varepsilon_t] \rangle_F &\le \eta_{\mathrm{eff}}\|\delta_t\|_F^2 + \frac{\eta_{\mathrm{eff}}}{2}\|u_t\|_F^2 + \frac{1}{2\eta_{\mathrm{eff}}}\E_t\|\varepsilon_t\|_F^2.
\end{align}
For $\eta_{\mathrm{eff}} \le \min\big\{\frac{\mu_{\min}}{128 L \sigma_{\max}^2}, \frac{1}{8 L \kappa_R}, \frac{1}{4L}\big\}$, we have $16 L \eta_{\mathrm{eff}}^2 \sigma_{\max}^2 \le \frac{\eta_{\mathrm{eff}}\mu_t}{8}$, $4 L \eta_{\mathrm{eff}}^2 \kappa_R \le \frac{\eta_{\mathrm{eff}}}{2}$ (so the $\|G_t\|_{K_{\mathrm{ext}}^t}^2$ coefficient is at most $-\frac{\eta_{\mathrm{eff}}}{4} \le 0$), $2 L \eta_{\mathrm{eff}}^2 \le \frac{\eta_{\mathrm{eff}}}{2}$, and $L \le \frac{1}{4\eta_{\mathrm{eff}}}$. Substituting $\|P_{\mathcal{N}_t^0}(u_t)\|_F \le \|P_{\mathcal{N}_t^0}(e_{\mathrm{het}}^t)\|_F + C_{\mathrm{loc}} H \eta_{\mathrm{loc}}$ into \eqref{eq:app-young-u}, taking total expectations, telescoping over $t = t_0, \dots, t_0 + T - 1$ using $F(V_{t_0+T}) \ge F^\star$ and $\|\delta_t\|_F^2 \le L^2 \|R_t\|_F^2$, and dividing by $\frac{\eta_{\mathrm{eff}} T}{2}$ yields \eqref{eq:stationarity-bound}. Finally, since post-bootstrap $e_i^{t_0} = 0$ implies $V_{t_0} - M^{t_0} = E_{\mathrm{srv}}^{t_0}$, $L$-smoothness at $M^{t_0}$ gives $F(V_{t_0}) - F(M^{t_0}) \le \langle \nabla F(M^{t_0}), E_{\mathrm{srv}}^{t_0} \rangle_F + \frac{L}{2}\|E_{\mathrm{srv}}^{t_0}\|_F^2 \le G_{\max}\|E_{\mathrm{srv}}^{t_0}\|_F + \frac{L}{2}\|E_{\mathrm{srv}}^{t_0}\|_F^2$. \qed

\paragraph{Why isotropic seed averaging (and uniform super-ranks) do not remove $P_{\mathcal{N}_t^0}(e_{\mathrm{het}}^t)$.}
Because $P_{\mathcal{N}_t^0}(\mathcal{P}_{i,t}^{\parallel}(X)) = 0$ for every client $i$, the normal projection of $e_{\mathrm{het}}^t$ arises solely from extra super-rank slots: $P_{\mathcal{N}_t^0}(e_{\mathrm{het}}^t) = \sum_{i=1}^N p_i P_{\mathcal{N}_t^0}(\nabla F_i(M^t)(K_i^t - K_{\mathrm{ext}}^t))$, where $K_i^t := (R_i^t)^\top R_i^t$ for $r_i > a_t$ and $K_i^t = 0$ for $r_i \le a_t$. Two subtleties prevent naive cancellation:
(a)~\emph{Unequal ranks:} even under isotropic seed expectation $\E_{\mathrm{seed}}[K_i^t] = \alpha_i I_{d^i}$ with $\alpha_i = \frac{\max(0, r_i - a_t)}{3 d^i}$, unequal ranks yield unequal scalars $\alpha_i$, so $\E_{\mathrm{seed}}[P_{\mathcal{N}_t^0}(e_{\mathrm{het}}^t)] = \sum_{i=1}^N p_i (\alpha_i - \bar{\alpha}) P_{\mathcal{N}_t^0}(\nabla F_i(M^t))$ need not vanish (e.g., $k{=}1$, $M^t = \sigma e_1 e_1^\top$, $r_1{=}1, r_2{=}2$, $G_1 = -G_2 = g e_2 e_2^\top$ gives $\E_{\mathrm{seed}}[P_{\mathcal{N}_t^0}(e_{\mathrm{het}}^t)] = -\frac{\alpha_2 g}{2} e_2 e_2^\top \neq 0$).
(b)~\emph{Uniform super-ranks ($r_i \equiv r > k$) with independent seeds:} although equal $\alpha_i$ makes $\E_{\mathrm{seed}}[P_{\mathcal{N}_t^0}(e_{\mathrm{het}}^t)] = 0$, independent seeds still give $K_1^t \neq K_2^t$; for two equal-weight clients, $P_{\mathcal{N}_t^0}(e_{\mathrm{het}}^t) = \frac{1}{4}P_{\mathcal{N}_t^0}((G_1 - G_2)(K_1^t - K_2^t))$, so the norm expectation $\E_{\mathrm{seed}}\|P_{\mathcal{N}_t^0}(e_{\mathrm{het}}^t)\|_F$ appearing in \eqref{eq:stationarity-bound} can be strictly positive whenever $P_{\mathcal{N}_t^0}((G_1 - G_2)(K_1^t - K_2^t)) \neq 0$. Retaining $\frac{2 G_{\max}}{T}\sum_{t=t_0}^{t_0+T-1}\E\|P_{\mathcal{N}_t^0}(e_{\mathrm{het}}^t)\|_F$ ($\le 2 G_{\max}\zeta_{\mathrm{het}}$) explicitly in \eqref{eq:stationarity-bound} therefore keeps the theorem exact for arbitrary ranks and objectives, vanishing identically whenever $r_i \le k$ for all $i$, $F_i = F$, or all clients share identical extra-slot Gram matrices $K_i^t = K_{\mathrm{ext}}^t$.

\paragraph{Rank-deficient regimes ($a_t < k$) and consistency with the rank-$1$ counterexample.}
At the rank-$1$ minimizer $M^\star = \operatorname{diag}(2,0)$ of $F(X) = \frac{1}{2}\|X - \operatorname{diag}(2,1)\|_F^2$ ($k=1, r_i=1, \zeta_{\mathrm{het}}=0, \varepsilon_t=0$), $\|\nabla F(M^\star)\|_F = 1$ while $\|P_{\mathcal{T}^0}(\nabla F(M^\star))\|_F = 0$: \eqref{eq:stationarity-bound} remains vacuum-free and drives $\frac{1}{T}\sum_t \E[\mu_t \|P_{\mathcal{T}_t^0}(\nabla F(M^t))\|_F^2] \to 0$ as $\eta_{\mathrm{loc}} \to 0, T \to \infty$. When $a_t < k$ (e.g., rank collapse where $\sigma_k(M^t) = 0$), $\mu_t = 0$ reflects standard bilinear factorization saddles; taking expectation over independent isotropic Kaiming rows $R_i^t$ ($\E_{\mathrm{seed}}[\cdot]$) yields a local virtual descent contribution $-\frac{\eta_{\mathrm{eff}}}{4}\E_{\mathrm{seed}}[\|G_t\|_{K_{\mathrm{ext}}^t}^2] = -\frac{\eta_{\mathrm{eff}}}{12 d^i}\big(\sum_{i: r_i > a_t} p_i (r_i - a_t)\big)\|G_t\|_F^2 < 0$ along normal directions (note that this characterizes the virtual iterate's local descent contribution rather than guaranteeing that the rank-$k$-retracted deployed adapter $M^{t+1}$ unconditionally escapes rank collapse).

\section{Partial Participation, Cache Weighting, and Dropout Semantics}
\label{app:partial-participation}

Under partial participation or mid-round dropout, let $I_i^t := \mathbb{1}\{i \in \mathcal{U}_t\}$ denote completion in an accepted round ($|\mathcal{U}_t| \ge t_{\mathrm{th}}$). Surviving clients $i \in \mathcal{U}_t$ update $e_i^{t+1} = P_{\mathcal{N}_t}(\Delta_i^t + \beta e_i^t) - R_{\mathrm{cli},i}^t$, whereas non-selected or dropped clients $j \notin \mathcal{U}_t$ keep $e_j^{t+1} = e_j^t$. One cannot apply the fixed-weight formula \eqref{eq:virtual-recursion} directly to time-varying survivor weights $\alpha_i^t$ because $\sum_i \alpha_i^t e_i^t \neq \sum_i \alpha_i^{t-1} e_i^t$. The proposition below gives exact error recursions across three weighting conventions (we emphasize that these establish state-tracking recursions rather than full partial-participation convergence rates).

\begin{proposition}[Partial-participation dual-sided error recursions]
\label{prop:partial-participation}
Consider an accepted round $t$ ($|\mathcal{U}_t| \ge t_{\mathrm{th}}$) in \cref{alg:dual-ef}.
\begin{enumerate}
\item \textbf{Unnormalized population weights ($w_i^t = p_i I_i^t$).} With $V_t = M^t + E_t + \sum_{i=1}^N p_i e_i^t$,
\begin{equation}
V_{t+1} - V_t = \sum_{i \in \mathcal{U}_t} p_i \Delta_i^t + (\gamma - 1) E_t + (\beta - 1) \sum_{i \in \mathcal{U}_t} p_i e_i^t + \varepsilon_{\mathrm{quant}}^t - R_{\mathrm{srv}}^t - \sum_{i \in \mathcal{U}_t} p_i R_{\mathrm{cli},i}^t.
\end{equation}
Absent clients ($i \notin \mathcal{U}_t$) incur zero damping loss because their local caches remain frozen.
\item \textbf{Survivor-renormalized weights ($\alpha_i^t = n_i I_i^t / \sum_{u \in \mathcal{U}_t} n_u$).} Relative to $V_t = M^t + E_t + \sum_{i=1}^N p_i e_i^t$, renormalization introduces an explicit cohort-weight shift $\Xi_{\mathrm{part}}^t$:
\begin{align}
V_{t+1} - V_t &= \sum_{i \in \mathcal{U}_t} \alpha_i^t \Delta_i^t + (\gamma - 1) E_t + (\beta - 1)\sum_{i \in \mathcal{U}_t} \alpha_i^t e_i^t + \Xi_{\mathrm{part}}^t + \varepsilon_{\mathrm{quant}}^t - R_{\mathrm{srv}}^t - \sum_{i \in \mathcal{U}_t} p_i R_{\mathrm{cli},i}^t, \notag\\
\Xi_{\mathrm{part}}^t &:= \sum_{i \in \mathcal{U}_t} (p_i - \alpha_i^t)\big[P_{\mathcal{N}_t}(\widetilde{\Delta}_i^t) - e_i^t\big],
\label{eq:survivor-shift}
\end{align}
which vanishes identically under full participation ($\alpha_i^t = p_i$).
\item \textbf{Horvitz--Thompson unbiased weighting ($w_i^t = \frac{p_i}{q_i} I_i^t$ with time-invariant $q_i = \Pr(I_i^t = 1 \mid \mathcal{F}_t) \in (0, 1]$).} Define the fixed-weight inclusion-calibrated virtual iterate $V_t^{\mathrm{HT}} := M^t + E_t + \sum_{i=1}^N \frac{p_i}{q_i} e_i^t$ ($\omega_i = p_i / q_i$). Then per realization,
\begin{equation}
V_{t+1}^{\mathrm{HT}} - V_t^{\mathrm{HT}} = \sum_{i=1}^N \frac{p_i}{q_i} I_i^t \big[\Delta_i^t + (\beta - 1) e_i^t - R_{\mathrm{cli},i}^t\big] + (\gamma - 1) E_t + \varepsilon_{\mathrm{quant}}^t - R_{\mathrm{srv}}^t,
\end{equation}
and conditional on $\mathcal{F}_t$ (when $I_i^t$ is independent of round-$t$ local minibatches and $\Delta_i^t$), $\E_t[V_{t+1}^{\mathrm{HT}} - V_t^{\mathrm{HT}}] = \E_t[D_t] + (\gamma - 1) E_t + (\beta - 1) C_t + \E_t[\varepsilon_{\mathrm{quant}}^t - R_{\mathrm{srv}}^t] - \sum_{i=1}^N p_i \E_t[R_{\mathrm{cli},i}^t]$. (If inclusion probabilities vary with $t$ as $q_{i,t}$, $V_{t+1}^{\mathrm{HT}} - V_t^{\mathrm{HT}}$ incurs an additional weight-drift term $\sum_{i=1}^N p_i (q_{i,t+1}^{-1} - q_{i,t}^{-1}) e_i^{t+1}$.)
\end{enumerate}
\end{proposition}

\begin{proof}
In all three cases, $C_{t+1}^{\omega} - C_t^{\omega} = \sum_{i=1}^N \omega_i (e_i^{t+1} - e_i^t) = \sum_{i \in \mathcal{U}_t} \omega_i [P_{\mathcal{N}_t}(\widetilde{\Delta}_i^t) - R_{\mathrm{cli},i}^t - e_i^t]$, while the server receives $M^{t+1} + E_{t+1} - M^t - E_t = (\gamma - 1)E_t + \sum_{i \in \mathcal{U}_t} w_i^t P_{\mathcal{T}_t}(\widetilde{\Delta}_i^t) + \varepsilon_{\mathrm{quant}}^t - R_{\mathrm{srv}}^t$. Adding the two expressions and using $P_{\mathcal{T}_t}(\widetilde{\Delta}_i^t) + P_{\mathcal{N}_t}(\widetilde{\Delta}_i^t) = \Delta_i^t + \beta e_i^t$ immediately gives Case~1 ($\omega_i = p_i, w_i^t = p_i$), Case~2 ($\omega_i = p_i, w_i^t = \alpha_i^t$, writing $\omega_i P_{\mathcal{N}_t} + w_i^t P_{\mathcal{T}_t} = \alpha_i^t (P_{\mathcal{T}_t} + P_{\mathcal{N}_t}) + (p_i - \alpha_i^t) P_{\mathcal{N}_t}$), and Case~3 ($\omega_i = p_i / q_i, w_i^t = p_i / q_i$ for $i \in \mathcal{U}_t$). Taking $\E_t[\cdot]$ in Case~3 with $\E_t[I_i^t \Delta_i^t] = q_i \E_t[\Delta_i^t]$ yields the conditional mean identity.
\end{proof}

\paragraph{Three dropout states and stale-subspace re-projection.}
\cref{alg:dual-ef} distinguishes three operational states: (a) \emph{pre-round non-selection ($i \notin \mathcal{A}_t$)}: client $i$ holds $e_i^t$ untouched; when later selected at round $t' > t$, $e_i^{t'}$ (formed in $\mathcal{N}_{t_{\mathrm{last}}}$) is projected onto the evolved basis $(\widetilde{U}^{t'}, \widetilde{V}^{t'})$, releasing $P_{\mathcal{T}_{t'}}(\beta e_i^{t'})$ into SecAgg while re-compressing the orthogonal remainder into $\mathcal{N}_{t'}$; (b) \emph{mid-SecAgg dropout ($i \in \mathcal{A}_t \setminus \mathcal{U}_t$, $|\mathcal{U}_t| \ge t_{\mathrm{th}}$)}: client $i$ stages $e_i^{\mathrm{cand}}$ locally and commits it only upon verifying inclusion in $\mathcal{U}_t$, preventing silent update loss if its masked share was excluded during unmasking; and (c) \emph{below-threshold abort ($|\mathcal{U}_t| < t_{\mathrm{th}}$)}: SecAgg aborts before unmasking and all states $(M^t, E_{\mathrm{srv}}^t, \{e_i^t\})$ roll back cleanly.


\section{Formal Single-Round SecAgg Confidentiality and Realization Scope}
\label{app:secagg-proof}

\subsection{Proof of Proposition~\ref{prop:security}}
Let $\mathcal{A}_t \subseteq \{1, \dots, N\}$ be the clients invited at round $t$, $\mathcal{C}_t = \{\mathsf{Srv}\} \cup \mathcal{C}_t^{\mathrm{cl}}$ be the semi-honest coalition within the corruption threshold of the underlying additive secure-aggregation protocol $\Pi_{\mathrm{SA}}$ \citep{bonawitz2017secagg,liu2022sash}, and $\mathcal{H}_t = \mathcal{U}_t \setminus \mathcal{C}_t^{\mathrm{cl}}$ be the honest surviving clients when the round completes ($|\mathcal{U}_t| \ge t_{\mathrm{th}}$).

At round $t$, the public context $\mathrm{pub}_t$ consists of the round/layer identifier, dimensions $(d^o, d^i, s_t)$ (or $(s_{\mathrm{R}}, s_{\mathrm{L}})$ on bootstrap), target rank $k$, public global factors $(B^t, A^t)$ (and public refresh columns $(U_{\mathrm{buf}}^t, V_{\mathrm{buf}}^t)$ extracted deterministically from $E_{\mathrm{srv}}^t$ when $t > t_{\mathrm{boot}}$ and $t \equiv 0 \pmod\tau$), clipping threshold $\chi_t$, fixed-point step $\Delta_t = \chi_t / Q_b$ ($Q_b = 2^{b-1}-1$), and ring modulus $P$. Crucially, every component of $\mathrm{pub}_t$ is determined \emph{prior} to client upload without inspecting any round-$t$ client state. Each client $i \in \mathcal{A}_t$ locally computes unweighted $(Y_i^t, Z_i^t)$ via \eqref{eq:factor-chain-tan} (or the low-cost oriented bootstrap sketch at $t_{\mathrm{boot}}$, concealing private rank $r_i$ and local cache $e_i^t$), clips and quantizes each entry to a signed integer $\mathsf{Q}_{\Delta_t}^{\mathrm{int}}[\clip_{\chi_t}(x)] := \operatorname{clamp}(\lfloor x / \Delta_t \rceil, -Q_b, Q_b) \in [-Q_b, Q_b]$, and \emph{then} multiplies by the integer sample count $n_i$ to form one ring vector
\begin{equation}
u_i^t = \operatorname{concat}\!\Big(n_i\,\mathsf{Q}_{\Delta_t}^{\mathrm{int}}\!\big[\clip_{\chi_t}\!\big(\vecop(Y_i^t, Z_i^t)\big)\big],\; n_i\Big) \in \mathbb{Z}_P^{d_t^{\mathrm{enc}}},
\label{eq:app-fixed-point-enc}
\end{equation}
where $d_t^{\mathrm{enc}} = (d^o + d^i) s_t + 1$ on regular rounds ($t > t_{\mathrm{boot}}$) and $d_t^{\mathrm{enc}} = \max(d^o, d^i)s_{\mathrm{R}} + \min(d^o, d^i)s_{\mathrm{L}} + 1$ on bootstrap, and $P > 2 |\mathcal{A}_t| (\max_i n_i) Q_b + 1$ prevents modular wraparound. Clipping prior to $n_i$-weighting keeps the effective clipping bound equal to $\chi_t$ regardless of $n_i$; upon unmasking $\sum_{i\in\mathcal{U}_t} u_i^t$, the server multiplies the vector sum by $\Delta_t / \sum_{i\in\mathcal{U}_t} n_i$ to recover the exact weighted average $\sum_{i\in\mathcal{U}_t} \alpha_i^t \mathsf{Q}_b(\vecop(Y_i^t, Z_i^t))$ matching our implementation. Because \method{} invokes $\Pi_{\mathrm{SA}}$ \emph{once} on $\{u_i^t\}_{i \in \mathcal{A}_t}$ and performs all subsequent reconstruction \eqref{eq:tan-recon} and SVD splitting \eqref{eq:server-cache} purely as public post-processing on the released output $\mathsf{Out}_t$, the real-world coalition view $\operatorname{View}_{\mathcal{C}_t}^{\Pi_{\mathrm{Dual\text{-}EF}}}$ is a deterministic PPT post-processing of $\operatorname{View}_{\mathcal{C}_t}^{\Pi_{\mathrm{SA}}}(1^\lambda, \mathrm{pub}_t, \{u_i^t\}_{i \in \mathcal{A}_t})$. Applying the single-instance simulation guarantee of $\Pi_{\mathrm{SA}}$ directly yields \eqref{eq:secagg-sim}. \qed

\paragraph{Elimination of inter-stage cohort-binding leakage.}
In two-stage product sketching \citep{wen2025fedask}, Stage~II uses a projection matrix $\Psi^t$ computed from the unmasked Stage-I aggregate. If a client completes Stage~I ($i \in \mathcal{U}_t^{(1)}$) and drops before Stage~II ($i \notin \mathcal{U}_t^{(2)}$), either (i) Stage~II aborts after Stage~I has already revealed the Stage-I sum without producing a model update, or (ii) Stage~II releases a sum over a mismatched cohort $\mathcal{U}_t^{(2)} \subsetneq \mathcal{U}_t^{(1)}$, exposing two aggregates over differing participant sets (releasing Stage-I information on dropped clients under distinct linear operators) while biasing reconstruction ($S_1 \neq S_2$). Single-round \method{} avoids both failure modes structurally.

\section{Computation, Memory, and Communication Complexity}
\label{app:complexity}

Let $m = d^o$, $n = d^i$, $c = |\mathcal{U}_t|$, $H$ be local optimizer steps, $r_i$ be client $i$'s trainable rank, $r_{\max} = \max_i r_i$, $r_{\Sigma} = \sum_{u \in \mathcal{U}_t} r_u$, and $\mathsf{sz}(r) := (m + n) r$ be the scalar count of a rank-$r$ adapter. \cref{tab:complexity-summary} compares per-round communication, local memory, and SecAgg compatibility across representative heterogeneous federated LoRA methods.

\begin{table}[t]
\centering
\caption{Per-layer asymptotic comparison across heterogeneous federated LoRA protocols ($m = d^o, n = d^i, \mathsf{sz}(r) = (m+n)r$). For \method{}, regular probe-free rounds ($t > t_{\mathrm{boot}}, t \not\equiv 0 \pmod\tau$) use $s_t = k$; optional $\tau$-periodic buffer refresh uses $s_t = k + p$ ($p \le k$), giving asymptotic amortized scalar count $\mathsf{sz}(k + p/\tau)$ ($1.25\times$ at $p{=}k,\tau{=}4$; $1.267\times$ across the $15$ regular rounds $t\in\{2,\dots,16\}$ with $4$ refreshes at R04/08/12/16).}
\label{tab:complexity-summary}
\small
\setlength{\tabcolsep}{4.0pt}
\resizebox{\textwidth}{!}{%
\begin{tabular}{lccccc}
\toprule
Method & Client Uplink & Client Downlink & Extra Client Mem. & SecAgg Invoc. & Product Semantics \& Residual \\
\midrule
FedIT (ZeroPad) \citep{zhang2024fedit} & $\mathsf{sz}(r_{\max})$ & $\mathsf{sz}(r_{\max})$ & $\mathsf{sz}(r_i)$ & $1$ & Factor avg.\ ($E_{\mathrm{fac}} \neq 0$) \\
FFA-LoRA \citep{sun2024ffalora} & $m r_{\max}$ & $m r_{\max}$ & $m r_i$ & $1$ & Linear (frozen-$A$ subspace) \\
FSLoRA \citep{fang2025federated} & $\mathsf{sz}(r_{\max})$ & $\mathsf{sz}(r_{\max})$ & $\mathsf{sz}(r_{\max})$ & $1$ & Sparse coord.\ slice ($E_{\mathrm{fac}} \neq 0$) \\
FedRot-LoRA \citep{zhang2026fedrot} & $\mathsf{sz}(r_{\max})$ & $\mathsf{sz}(r_{\max})$ & $\mathsf{sz}(r_i) + r_i^2$ & $1$ & Soft $\mathrm{SO}(r_i)$ + padded avg. \\
SHE-LoRA \citep{liu2026shelora} & $\mathsf{sz}(r_i)$ + CKKS ($11.0\times$ ring) & $\mathsf{sz}(r_i)$ + CKKS & $\mathsf{sz}(r_i)$ + HE keys & \textit{CKKS HE} & Column-swap plain/HE ($1$--$10\%$) \\
FedASK \citep{wen2025fedask} & $\mathsf{sz}(s_{\mathrm{R}})$ & $\mathsf{sz}(k) + m s_{\mathrm{R}}$ & $\mathsf{sz}(k) + \mathsf{sz}(r_i)$ & $2$ (bound) & 2-stage sketch + rank-$k$ SVD \\
Oblique-1Stage \citep{tropp2017practical} & $\max(m,n) s_{\mathrm{R}} + \min(m,n) s_{\mathrm{L}}$ & $\mathsf{sz}(k)$ & $\mathsf{sz}(k) + \mathsf{sz}(r_i)$ & $1$ & 1-stage oblique ($\kappa \gg 1$, pinv) \\
SeFoRA \citep{xia2026sefora} & $\mathsf{sz}(s_{\mathrm{sketch}})$ (random probes) & $\mathsf{sz}(k)$ & $\mathsf{sz}(r_i)$ & \textit{Deferred} & 1-stage random bilateral sketch; no Dual-EF \\
\midrule
\textit{FLoRA (Plaintext)} \citep{wang2024flora} & $\mathsf{sz}(r_i)$ & $\min\{\mathsf{sz}(r_\Sigma), mn\}$ & $\max\{\mathsf{sz}(r_\Sigma), mn\}$ & \textit{Incompat.} & Exact product stack (rank $r_\Sigma$) \\
\textit{FlexLoRA (Plaintext)} \citep{bai2024flexlora} & $\mathsf{sz}(r_i)$ & $\mathsf{sz}(r_i)$ & $\mathsf{sz}(r_i)$ & \textit{Incompat.} & Exact product + server SVD \\
\textit{FedHera (Plaintext)} \citep{xiao2026fedhera} & $\mathsf{sz}(r_i)$ & $\mathsf{sz}(r_{\mathrm{tot},i})$ & $\mathsf{sz}(r_{\mathrm{tot},i})$ & \textit{Incompat.} & Dense agg + ATW gated tail $\lambda_i^t$ \\
\textit{FedHL (Plaintext)} \citep{peng2025fedhl} & $\mathsf{sz}(r_i)$ & $\mathsf{sz}(r_i)$ & $\mathsf{sz}(r_i)$ & \textit{Incompat.} & Dense ref.\ $M^t$ + opt.\ weights $p_i^*$ \\
\midrule
\rowcolor{sagehighlight} \textbf{\method{}} ($\tau = \infty$, Ours) & $\mathbf{\mathsf{sz}(k)}$ & $\mathbf{\mathsf{sz}(k)}$ & $\mathsf{sz}(k) + 2\mathsf{sz}(r_i)$ & $\mathbf{1}$ (\textbf{atomic}) & \textbf{Exact tangent ($\kappa{=}1$) + Dual-EF} \\
\rowcolor{sagehighlight} \textbf{\methodr{}} ($\tau < \infty$, Ours) & $\mathsf{sz}(k + p/\tau)$ & $\mathsf{sz}(k + p/\tau)$ & $\mathsf{sz}(k) + 2\mathsf{sz}(r_i)$ & $\mathbf{1}$ (\textbf{atomic}) & \textbf{Extended tangent ($\kappa{=}1$) + Dual-EF} \\
\bottomrule
\end{tabular}}
\end{table}

Note why FLoRA and FlexLoRA belong to a separate \emph{Plaintext Utility Upper-Bound} interface: under unequal ranks $r_i$, additive SecAgg requires all client vectors to share one public dimension without revealing which rank slice belongs to which participant, and masking $B_i$ and $A_i$ separately destroys $B_i A_i$ via mask cross-terms. Unlike full-product plaintext SVD, \method{} reconstructs the exact linear tangent projection $P_{\mathcal{T}_t}(\overline{\widetilde{\Delta}}^t)$ ($\kappa = 1.0$) while deferring normal modes $P_{\mathcal{N}_t}(\widetilde{\Delta}_i^t)$ and rank-$>k$ server modes into finite-rank damped buffers (\cref{thm:conservation,prop:kernel-coverage}).

\paragraph{End-to-end client \cfodelta{} overhead and 16-round byte accounting (\cref{tab:client-profile}).}
Because \cfodelta{} retains a frozen rank-$\max(0, k - r_i)$ branch $T_i^t$ in the forward pass of sub-rank clients ($r_i < k$), we profiled 8-step local AdamW training (\texttt{micro\_batch=4, grad\_accum=2, seq\_len=384}) across all 56 \texttt{q\_proj}/\texttt{v\_proj} layers of Qwen2.5-1.5B on a dedicated NVIDIA A10 GPU (\cref{tab:client-profile}). For sub-rank clients, the frozen tail adds only $0.52$~MB ($r_i=2, k=4$) to $1.56$~MB ($r_i=2, k=8$) of BF16 weights, increasing peak training VRAM by $\le 3.2$~MB ($\le 0.06\%$) and local training wall-clock time by $+3.27\%$ ($k=4$) to $+4.26\%$ ($k=8$), with $0\%$ tail overhead whenever $r_i \ge k$. Local EF projection plus factor-space QR-SVD takes $56.9$--$122.2$~ms/round in FP32 on A30 ($1.0\%$--$2.1\%$ of $5.9$~s local training; $250$--$289$~ms in FP64 on A10 for $r_i \le 8$). Because SecAgg requires a uniform public upload shape $\mathsf{sz}(k)$ to conceal private ranks $r_i$, a sub-rank $r_i = 2$ client uploads $2.0\times$ its raw factor count at $k=4$ (vs.\ $8.0\times$ under $r_{\max}=16$ zero-padding), whereas $r_i \in \{8, 16\}$ clients achieve $2\times$--$4\times$ uplink compression. Across a full 16-round Qwen2.5-1.5B session ($k=4$, including Round-1 low-cost oriented bootstrap $B = 1{,}390{,}592$ scalars, 15 regular uploads of $D = 544{,}768$ scalars, and 15 $(B^t, A^t)$ BF16 downlinks; ignoring negligible seed/metadata bytes), cumulative client payload is $35.47$~MB ($33.82$~MiB) in 16-bit containers ($2$\,B/scalar) and $54.59$~MB ($52.06$~MiB) in 32-bit SecAgg ring uplinks ($4$\,B/scalar) plus BF16 downlinks ($44.18$~MB / $67.67$~MB, i.e., $+24.6\% / +24.0\%$ for $\tau=4$ \methodr{} with $4$ refreshes), versus $139.46$~MB ($133.00$~MiB) / $209.19$~MB ($199.50$~MiB) for 16-round FedIT, FedRot-LoRA, and FSLoRA.

\begin{table}[t]
\centering
\caption{Measured per-client local training overhead ($H{=}8$ AdamW steps, Qwen2.5-1.5B, 56 layers, dedicated A10 GPU), BF16 state memory, and regular-round SecAgg uplink ratio $\mathsf{sz}(k)/\mathsf{sz}(r_i)$ across client ranks $r_i \in \{2, 4, 8, 16\}$.}
\label{tab:client-profile}
\small
\setlength{\tabcolsep}{4.2pt}
\resizebox{\textwidth}{!}{%
\begin{tabular}{cccccccc}
\toprule
Target $k$ & Client $r_i$ & Train No-\cfodelta{} (s / MB) & Train With-\cfodelta{} (s / MB) & \cfodelta{} Tail $\Delta t$ & Tail / EF Mem.\ (MB) & FP32 / FP64 EF (ms) & Uplink $\mathsf{sz}(k)/\mathsf{sz}(r_i)$ \\
\midrule
$k = 4$ & $r_i = 2$ & $5.88$\,s / $5777.1$ & $6.07$\,s / $5778.1$ & $+3.27\%$ & $0.52$ / $0.52$ & $\sim 35$ / $281.5$ & $2.00\times$ (vs.\ $8\times$ pad) \\
$k = 4$ & $r_i = 4$ & $5.85$\,s / $5784.6$ & $5.86$\,s / $5784.6$ & $+0.18\%$ & $0.00$ / $1.04$ & $60.7$ / $250.2$ & $1.00\times$ (vs.\ $4\times$ pad) \\
$k = 4$ & $r_i = 8$ & $5.88$\,s / $5797.3$ & $5.92$\,s / $5797.3$ & $+0.55\%$ & $0.00$ / $2.08$ & $56.9$ / $288.8$ & $0.50\times$ ($2\times$ comp.) \\
$k = 4$ & $r_i = 16$ & $5.93$\,s / $5822.8$ & $5.95$\,s / $5822.8$ & $+0.43\%$ & $0.00$ / $4.16$ & $122.2$ / $1385.9$ & $0.25\times$ ($4\times$ comp.) \\
\midrule
$k = 8$ & $r_i = 2$ & $5.96$\,s / $5799.6$ & $6.22$\,s / $5802.8$ & $+4.26\%$ & $1.56$ / $0.52$ & $\sim 35$ / $205.0$ & $4.00\times$ (vs.\ $8\times$ pad) \\
$k = 8$ & $r_i = 4$ & $6.02$\,s / $5788.8$ & $6.26$\,s / $5790.9$ & $+3.91\%$ & $1.04$ / $1.04$ & $60.7$ / $250.3$ & $2.00\times$ (vs.\ $4\times$ pad) \\
\bottomrule
\end{tabular}}
\end{table}

\section{Additional Experimental Results and Sensitivity Analyses}
\label{app:extended-experiments}

\subsection{Normal-Cache Recoverability Across Target Ranks}
\cref{tab:gate-c4-full} reports the 10-regime normal-cache recoverability and error-attribution analysis across 8 recorded \texttt{q\_proj}/\texttt{v\_proj} layers of Qwen2.5-1.5B over 16 rounds for $k \in \{4, 8, 32\}$. Three patterns hold across all target ranks. Freezing $(U^t, V^t)$ forces $R_{\mathrm{release}}^t = 0.00\%$ and inflates cumulative error to $0.4038$--$0.4522$. Client-EF ($\beta=0.9$) accounts for most of the cumulative error reduction over Myopic Tan Only, even outperforming stateless Myopic Oracle at $k=4$ and $k=8$. Deterministic $\tau$-periodic buffer-subspace refresh (\methodr{} at $\tau \in \{2, 4\}$) roughly doubles cumulative harvested normal energy and lifts late-round release far above pure tangent evolution and random probing.

\paragraph{End-to-end 56-layer cache-release dynamics.}
We track all $56$ adapted \texttt{q\_proj}/\texttt{v\_proj} layers during 16-round Qwen2.5-1.5B Commonsense training ($k = 4$, $\beta = \gamma = 0.90$; 3-seed mean $66.90 \pm 0.19\%$ Acc and $0.2505$ NLL in \cref{tab:fivearm-full}). Under pure probe-free \method{} ($\tau = \infty$), per-round release $R_{\mathrm{release}}^t$ begins at $4.15\%$ in Round~3 and $2.77\%$ in Round~4, then decays monotonically to $0.83\%$ at Round~8, $0.03\%$ at Round~12, and $<0.01\%$ at Round~16, while the virtual-to-deployed gap $\|V_t - M^t\|_F / \|M^t\|_F$ contracts from $25.1\%$ to $5.7\%$. Because cosine annealing shrinks $\|D_t\|_F$ by $10\times$ between Rounds~1 and~16, the cohort-aggregate cache ratio $\overline{R}_{\mathrm{cache,agg}}^{16} := (\frac{1}{N}\sum_i \|e_i^{16}\|_F) / \|D_{16}\|_F$ reaches $11.63$ ($3$-seed range $11.32$--$11.63$; note that $\overline{R}_{\mathrm{cache,agg}}^t \ge R_{\mathrm{cache}}^t$ in \eqref{eq:release-metrics} because cross-client cancellation yields $\|D_t\|_F = \|\sum_i p_i \Delta_i^t\|_F \le \sum_i p_i \|\Delta_i^t\|_F$). Enabling $\tau = 4$ server-buffer refresh (\methodr{}) produces release bursts at every refresh round---$27.14\%$ at Round~4, $20.48\%$ at Round~8, $16.31\%$ at Round~12, and $13.84\%$ at Round~16---lowering $\overline{R}_{\mathrm{cache,agg}}^{16}$ to $8.63$ and raising Round-16 accuracy on $s{=}20261204$ from $66.69\%$ to $67.38\%$ (3-seed mean $67.08 \pm 0.38\%$).

\begin{table}[t]
\centering
\caption{Complete 16-round normal-cache recoverability and cumulative rank-$k$ approximation error ($\|M^{16} - [S_{\mathrm{cum}}]_k\|_F / \|[S_{\mathrm{cum}}]_k\|_F$) across 8 Qwen2.5-1.5B modules for $k \in \{4, 8, 32\}$. Harv.\% denotes cumulative released cache energy relative to total injected normal energy; VGap denotes mean $\|V_t - M^t\|_F / \|M^t\|_F$.}
\label{tab:gate-c4-full}
\small
\resizebox{\textwidth}{!}{%
\begin{tabular}{lcccccccccccc}
\toprule
& \multicolumn{4}{c}{$k = 4$} & \multicolumn{4}{c}{$k = 8$} & \multicolumn{4}{c}{$k = 32$} \\
\cmidrule(lr){2-5}\cmidrule(lr){6-9}\cmidrule(lr){10-13}
Regime & $\mathrm{Err}_{[S]_k}$ & $\bar R_{\mathrm{rel}}$ & Harv.\% & VGap & $\mathrm{Err}_{[S]_k}$ & $\bar R_{\mathrm{rel}}$ & Harv.\% & VGap & $\mathrm{Err}_{[S]_k}$ & $\bar R_{\mathrm{rel}}$ & Harv.\% & VGap \\
\midrule
Myopic Tan Only & 0.3191 & 0.0\% & 0.0\% & 0.00 & 0.2618 & 0.0\% & 0.0\% & 0.00 & 0.2804 & 0.0\% & 0.0\% & 0.00 \\
Myopic Oracle & 0.2358 & 0.0\% & 0.0\% & 0.00 & 0.1438 & 0.0\% & 0.0\% & 0.00 & 0.1236 & 0.0\% & 0.0\% & 0.00 \\
Frozen Subspace ($\beta{=}1$) & 0.4522 & 0.0\% & 0.0\% & 0.66 & 0.4127 & 0.0\% & 0.0\% & 0.53 & 0.4038 & 0.0\% & 0.0\% & 0.42 \\
Server-EF Only ($\gamma{=}0.9$) & 0.3109 & 0.0\% & 0.0\% & 0.10 & 0.2581 & 0.0\% & 0.0\% & 0.08 & 0.2801 & 0.0\% & 0.0\% & 0.05 \\
Client-EF Only ($\beta{=}0.9$) & 0.1876 & 2.5\% & 6.2\% & 0.33 & 0.1359 & 3.7\% & 7.2\% & 0.26 & 0.1453 & 10.1\% & 18.2\% & 0.19 \\
\textbf{\method{} ($\beta{=}0.9, \tau{=}\infty$)} & 0.1840 & 2.6\% & 6.3\% & 0.35 & 0.1277 & 3.8\% & 7.4\% & 0.27 & 0.1432 & 10.3\% & 18.4\% & 0.20 \\
\textbf{\method{} ($\beta{=}1.0, \tau{=}\infty$)} & \textbf{0.1703} & 2.9\% & 9.6\% & 0.49 & \textbf{0.0756} & 4.2\% & 11.8\% & 0.37 & \textbf{0.1221} & 10.1\% & \textbf{28.0\%} & 0.26 \\
Random Refresh ($\tau{=}4$) & 0.1841 & 3.0\% & 7.2\% & 0.35 & 0.1272 & 4.5\% & 9.1\% & 0.27 & 0.1426 & 11.0\% & 19.8\% & 0.20 \\
\rowcolor{sagehighlight} \textbf{\methodr{}} (Buf, $\tau{=}4$) & 0.1850 & 5.5\% & 13.5\% & 0.35 & 0.1167 & 6.7\% & 14.2\% & 0.27 & 0.1407 & 11.8\% & 21.3\% & 0.20 \\
\rowcolor{sagehighlight} \textbf{\methodr{}} (Buf, $\tau{=}2$) & 0.1831 & \textbf{6.5\%} & \textbf{15.0\%} & 0.34 & 0.1047 & \textbf{8.5\%} & \textbf{17.6\%} & 0.27 & 0.1384 & \textbf{13.0\%} & 23.3\% & 0.20 \\
\bottomrule
\end{tabular}}
\end{table}

\subsection{Native Flower \texttt{SecAgg+} Live-Dropout Benchmark and 16-Round Stateful Dropout Modeling}
\label{app:dropout-native}
We evaluate dropout resilience via two complementary protocols:
(i)~\textbf{Native end-to-end Flower~1.32.1 \texttt{SecAgg+} execution with live OS-process crashes} (\cref{tab:flower-overhead}), run over $n{=}8$ real Flower SuperNodes using stock \texttt{flwr.client.mod.secaggplus\_mod} and \texttt{SecAggPlusWorkflow} ($t_{\mathrm{th}}{=}5$, $k{=}8$, complete-graph \texttt{num\_shares=1.0}, \texttt{reconstruction\_threshold=5}, \texttt{clipping\_range=1.0}, ring modulus $P=2^{32}$, shape-matched Qwen2.5-1.5B 56-layer ring payloads, TCP wire bytes metered by a relay, $0$ automatic retries per trial). Note that stock Flower~1.32.1 \texttt{secaggplus\_mod} scales client updates by sample weights prior to fixed-point quantization whereas our LLM training runs use \eqref{eq:app-fixed-point-enc}'s post-quantization $n_i$-weighting; accordingly, \cref{tab:flower-overhead} benchmarks protocol-level live OS crashes, Shamir mask recovery, and TCP wire traffic on shape-matched ring vectors. At $p{=}0\%$ (3 repeats, \texttt{timeout-sec=25.0}), \method{} takes $20.91 \pm 1.74$\,s ($67.06$\,MB) vs.\ $22.16 \pm 3.01$\,s ($118.69$\,MB) for Tan-Norm-JS and $47.22 \pm 3.62$\,s ($88.50$\,MB) for two-stage FedASK. At live $p{=}20\%$ ($50$ paired Bernoulli draws, \texttt{timeout-sec=18.0}, where dropped clients call \texttt{os.\_exit(137)} immediately before masked upload and Stage-I dropouts are excluded from Stage-II setup for FedASK), single-stage \method{} commits $48/50$ ($96.0\%$, exact Clopper--Pearson 95\% CI $[86.3\%, 99.5\%]$, matching theoretical $\Pr(\mathrm{Bin}(8,0.8) \ge 5) = 94.4\%$) at $34.53$\,s and $55.82$\,MB per commit, vs.\ Tan-Norm-JS at $47/50$ ($94.0\%$, $[83.5\%, 98.7\%]$; $36.20$\,s, $100.49$\,MB/commit). On the same $50$ draws, two-stage FedASK commits $29/50$ under relaxed cohort mismatch ($58.0\%$, $[43.2\%, 71.8\%]$; $111.08$\,s, $112.43$\,MB/commit) and only $9/50$ under strict cohort-bound binding ($18.0\%$, $[8.6\%, 31.4\%]$; $357.91$\,s, $362.27$\,MB/commit), yielding non-overlapping 95\% CIs and $3.22\times / 10.37\times$ throughput gains for \method{} ($3.07\times / 9.89\times$ for Tan-Norm-JS) driven primarily by eliminating the second sequential SecAgg barrier (with \method{} additionally cutting wire traffic $1.80\times$ vs.\ Tan-Norm-JS). Additional $20$-trial live sweeps confirm this gap: at $p{=}10\%$, \method{} commits $20/20$ ($100\%$, $[83.2\%, 100.0\%]$, $29.31$\,s, $60.41$\,MB) vs.\ FedASK strict $7/20$ ($35.0\%$, $[15.4\%, 59.2\%]$, $175.16$\,s, $220.07$\,MB) and relaxed $18/20$ ($90.0\%$, $[68.3\%, 98.8\%]$, $68.12$\,s, $85.58$\,MB); at $p{=}30\%$, \method{} maintains $18/20$ ($90.0\%$, $[68.3\%, 98.8\%]$, $38.00$\,s, $56.02$\,MB).
(ii)~\textbf{25-trace 16-round Monte Carlo stateful dropout trajectory modeling} (\cref{tab:dropout-full}), which evaluates multi-round commit rates across all $375$ post-bootstrap regular rounds ($25$ traces $\times 15$ regular rounds $t \in \{2, \dots, 16\}$, excluding Round-1 bootstrap) and cumulative rank-$k$ error ($\mathrm{CumErr}$ vs.\ full-participation $[S_{\mathrm{cum}}]_k$) across $p \in [0, 0.30]$ ($n{=}8, t_{\mathrm{th}}{=}5, k{=}8$, 25 identical traces/rate). Throughput columns in \cref{tab:dropout-full} are modeled from base 10-client ($k{=}4$) Flower \texttt{SecAgg+} round latencies ($26.7$\,s / $50.8$\,s), whereas \cref{tab:flower-overhead} reports direct $n{=}8, k{=}8$ live-crash timings; accordingly, \cref{tab:dropout-full} primarily characterizes multi-round commit rates and stateful error tracking. Unlike stateless No-EF, \method{} carries surviving and non-selected client caches $e_i^t$ and server cache $E_{\mathrm{srv}}^t$ across rounds (rolling back cleanly whenever $|\mathcal{U}_t| < t_{\mathrm{th}}$), achieving the lowest 16-round cumulative trajectory error at every dropout rate.

\begin{table}[t]
\centering
\caption{25-trace 16-round Monte Carlo stateful dropout trajectory evaluation ($n = 8$, SecAgg threshold $t_{\mathrm{th}} = 5$, $k = 8$; commit rates computed over the $375$ post-bootstrap regular rounds, i.e., $25$ traces $\times 15$ regular rounds excluding Round-1 bootstrap; throughput columns modeled from native Flower \texttt{SecAgg+} timings, distinct from the live OS-crash measurements in \cref{tab:flower-overhead}). $\mathrm{CumErr}$ denotes 16-round relative error vs.\ full-participation $[S_{\mathrm{cum}}]_k$.}
\label{tab:dropout-full}
\small
\resizebox{\textwidth}{!}{%
\begin{tabular}{llcccc}
\toprule
Per-Stage Dropout $p$ & Protocol & Commit Rate (\%) $\uparrow$ & Time / Commit (s) $\downarrow$ & Traffic / Commit (MB) $\downarrow$ & $\mathrm{CumErr}$ $\downarrow$ \\
\midrule
$p = 0.00$ & 2-Stage Strict Bound & 100.0 & 50.8 & 115.6 & 0.1949 \\
$p = 0.00$ & 1-Stage Tan-Norm-JS & 100.0 & 28.8 & 111.7 & 0.2537 \\
$p = 0.00$ & No-EF (1-Stage Tan) & 100.0 & \textbf{26.7} & \textbf{44.1} & 0.2994 \\
\rowcolor{sagehighlight} $p = 0.00$ & \textbf{\method{}} ($\beta{=}0.90$) & \textbf{100.0} & \textbf{26.7} & \textbf{44.1} & \textbf{0.1499} \\
\midrule
$p = 0.10$ & 2-Stage Strict Bound & 46.7 & 246.7 & 246.0 & 0.5613 \\
$p = 0.10$ & 2-Stage Relaxed ($S_2$) & 95.2 & 120.9 & 120.6 & 0.2789 \\
$p = 0.10$ & 1-Stage Tan-Norm-JS & \textbf{98.9} & 62.8 & 112.9 & 0.2801 \\
$p = 0.10$ & No-EF (1-Stage Tan) & \textbf{98.9} & \textbf{60.6} & \textbf{44.5} & 0.3207 \\
\rowcolor{sagehighlight} $p = 0.10$ & \textbf{\method{}} ($\beta{=}0.90$) & \textbf{98.9} & \textbf{60.6} & \textbf{44.5} & \textbf{0.1957} \\
\midrule
$p = 0.20$ & 2-Stage Strict Bound & 23.5 & 620.4 & 480.3 & 0.7077 \\
$p = 0.20$ & 2-Stage Relaxed ($S_2$) & 68.8 & 211.6 & 163.8 & 0.4380 \\
$p = 0.20$ & 1-Stage Tan-Norm-JS & \textbf{96.0} & 84.5 & 116.4 & 0.3126 \\
$p = 0.20$ & No-EF (1-Stage Tan) & \textbf{96.0} & \textbf{82.3} & \textbf{45.9} & 0.3457 \\
\rowcolor{sagehighlight} $p = 0.20$ & \textbf{\method{}} ($\beta{=}0.90$) & \textbf{96.0} & \textbf{82.3} & \textbf{45.9} & \textbf{0.2452} \\
\midrule
$p = 0.30$ & 2-Stage Strict Bound & 11.7 & 1231.7 & 869.6 & 0.7677 \\
$p = 0.30$ & 2-Stage Relaxed ($S_2$) & 32.5 & 444.2 & 313.6 & 0.6556 \\
$p = 0.30$ & 1-Stage Tan-Norm-JS & \textbf{81.1} & 105.8 & 137.8 & 0.4170 \\
$p = 0.30$ & No-EF (1-Stage Tan) & \textbf{81.1} & \textbf{103.1} & \textbf{54.4} & 0.4382 \\
\rowcolor{sagehighlight} $p = 0.30$ & \textbf{\method{}} ($\beta{=}0.90$) & \textbf{81.1} & \textbf{103.1} & \textbf{54.4} & \textbf{0.3674} \\
\bottomrule
\end{tabular}}
\end{table}

\subsection{Fixed-Point Quantization Sweep and Hyperparameter Sensitivity}
\begin{figure}[t]
\centering
\includegraphics[width=0.68\textwidth]{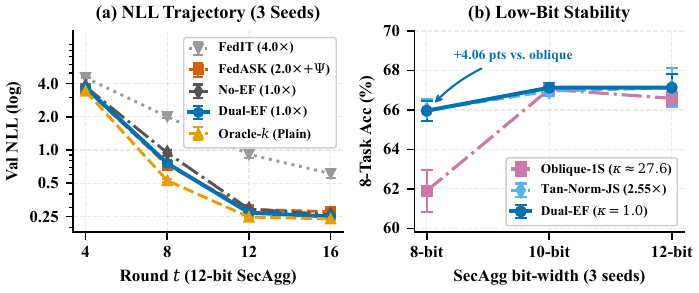}
\vspace{-6pt}
\caption{Supplementary 3-seed Qwen2.5-1.5B dynamics (8-Task CS, $k{=}4$, $\pm 1$ SD): (a)~12-bit validation NLL trajectory across rounds; (b)~8/10/12-bit fixed-point quantization stability (\cref{tab:lowbit}).}
\label{fig:app-quant-nll}
\end{figure}

\cref{tab:lowbit} and \cref{fig:app-quant-nll} detail the 3-seed fixed-point SecAgg quantization sweep across $b \in \{8, 10, 12\}$ bits alongside 12-bit validation NLL dynamics and single-seed unquantized BF16 numerical references ($s = 20261204$). Every method uses symmetric signed grid quantization with $Q_b = 2^{b-1} - 1 \in \{127, 511, 2047\}$ levels, public dynamic clipping threshold $\chi_t = \max(0.5\sigma_1(M^t), 0.02)$ for delta/tangent projections ($\chi_1 = 0.05$ at Round-1 bootstrap; $\max(2.5\|B^t\|_\infty, 0.25)$ for full-factor uploads), step size $\Delta_t = \chi_t / Q_b$, and nearest-integer rounding with saturation clamping $\mathsf{Q}_b(x) = \Delta_t \operatorname{clamp}(\lfloor x/\Delta_t \rceil, -Q_b, Q_b)$. Here $b$-bit denotes \emph{per-client signal quantization resolution}; inside additive SecAgg over $\mathbb{Z}_P$ ($P = 2^{32}$ in Flower \texttt{SecAgg+}), quantized integers are embedded in $\lceil \log_2 P \rceil = 32$-bit ring elements to prevent modular wraparound across cohort sums \eqref{eq:app-fixed-point-enc}.

\subsection{Open-Ended Generative Math Reasoning (GSM8K)}
\label{app:gsm8k}
To complement discriminative multiple-choice evaluation (8-Task Commonsense and 57-Subject MMLU), \cref{tab:gsm8k} reports full $3$-seed autoregressive chain-of-thought generation on \textbf{GSM8K} \citep{cobbe2021gsm8k} ($7{,}473$ training problems partitioned by reasoning-step difficulty across $N=8$ clients with ranks $[2,2,4,4,8,8,16,16]$, $k=4$, 16 rounds, 12-bit SecAgg; evaluated via greedy decoding with \texttt{max\_new\_tokens=256} on $256$ held-out test problems).

\begin{table}[t]
\centering
\caption{Open-ended autoregressive chain-of-thought generation on GSM8K (Qwen2.5-1.5B-Instruct, $k{=}4$, client ranks $[2,2,4,4,8,8,16,16]$, 16 rounds, 12-bit SecAgg; full $3$-seed mean $\pm$ SD across $s \in \{20261204, 20261205, 20261206\}$).}
\label{tab:gsm8k}
\small
\setlength{\tabcolsep}{4.5pt}
\resizebox{\textwidth}{!}{%
\begin{tabular}{lccccc}
\toprule
Method & Upload ($t \ge 2$) & Global Rank & R08 EM (\%) $\uparrow$ & R16 EM (\%) $\uparrow$ & R16 Answer NLL $\downarrow$ \\
\midrule
Zero-Shot Base (Qwen2.5-1.5B) & -- & -- & -- & \gradbar[style=icmlgsm,theme=gray]{17.19}\,$17.19$ & $0.8122$ \\
FFA-LoRA (Frozen-$A$) & $1.47\times$ & $16$ & $21.48 \pm 1.56$ & \gradbar[style=icmlgsm,error=1.41]{21.09}\,$21.09 \pm 1.41$ & $0.7163 \pm 0.0029$ \\
FedIT (ZeroPad, $r_{\max}{=}16$) & $4.00\times$ & $16$ & $39.97 \pm 3.25$ & \gradbar[style=icmlgsm,error=1.85]{42.32}\,$\mathbf{42.32 \pm 1.85}$ & $0.4853 \pm 0.0007$ \\
FedRot-LoRA ($\mathrm{SO}(r_i)$, $\lambda{=}0.4$) & $4.00\times$ & $16$ & $39.19 \pm 0.45$ & \gradbar[style=icmlgsm,error=1.17]{39.06}\,$39.06 \pm 1.17$ & $0.4879 \pm 0.0013$ \\
FedASK (2-Stage SecAgg + $\Psi^t$) & $2.00\times + \Psi^t$ & $4$ & $41.54 \pm 2.74$ & \gradbar[style=icmlgsm,error=3.03]{37.63}\,$37.63 \pm 3.03$ & $0.4821 \pm 0.0019$ \\
\rowcolor{sagehighlight} \textbf{\method{}} (Ours, $\tau{=}\infty$) & $\mathbf{1.00\times}$ & $4$ & $38.54 \pm 1.48$ & \gradbar[style=icmlgsm,theme=teal,error=1.56]{40.62}\,$40.62 \pm 1.56$ & $\mathbf{0.4756 \pm 0.0025}$ \\
\rowcolor{sagehighlight} \textbf{\methodr{}} (Ours, $\tau{=}4$) & $1.25\times$ (amort.) & $4$ & $\mathbf{42.06 \pm 0.81}$ & \gradbar[style=icmlgsm,theme=teal,error=3.28]{39.71}\,$39.71 \pm 3.28$ & $0.4768 \pm 0.0038$ \\
\bottomrule
\end{tabular}}
\end{table}

\begin{table}[t]
\centering
\caption{Fixed-point SecAgg bit-width sweep (Qwen2.5-1.5B, 8-Task Commonsense, $k{=}4$, 16 rounds; 3-seed mean $\pm$ SD for 8/10/12-bit; BF16$^\ddagger$ rows report single-seed $s{=}20261204$ unquantized references).}
\label{tab:lowbit}
\small
\begin{tabular}{llccc}
\toprule
Precision & Method ($\kappa$, Upload) & R16 Acc (\%) $\uparrow$ & R16 NLL $\downarrow$ & PostErr $\downarrow$ \\
\midrule
8-bit & Oblique-1Stage ($\kappa{\approx}27.6$, $2.55\times$) & $61.90 \pm 1.06$ & $1.6829 \pm 0.0278$ & $0.2659$ \\
8-bit & Tan-Norm-JS ($2.55\times$) & $\mathbf{65.98 \pm 0.55}$ & $0.6338 \pm 0.0713$ & $\mathbf{0.1432}$ \\
\rowcolor{sagehighlight} 8-bit & \textbf{\method{} ($\kappa{=}1.0$, $1.00\times$)} & $65.96 \pm 0.51$ & $\mathbf{0.6170 \pm 0.0382}$ & $0.1590$ \\
\midrule
10-bit & Oblique-1Stage ($\kappa{\approx}27.6$, $2.55\times$) & $67.04 \pm 0.28$ & $0.2547 \pm 0.0051$ & $0.1069$ \\
10-bit & Tan-Norm-JS ($2.55\times$) & $66.96 \pm 0.25$ & $0.2564 \pm 0.0081$ & $\mathbf{0.0718}$ \\
\rowcolor{sagehighlight} 10-bit & \textbf{\method{} ($\kappa{=}1.0$, $1.00\times$)} & $\mathbf{67.12 \pm 0.23}$ & $\mathbf{0.2524 \pm 0.0044}$ & $0.0731$ \\
\midrule
12-bit & Oblique-1Stage ($\kappa{\approx}27.6$, $2.55\times$) & $66.58 \pm 0.31$ & $\mathbf{0.2490 \pm 0.0044}$ & $0.0763$ \\
\rowcolor{sagehighlight} 12-bit & \textbf{\method{} ($\kappa{=}1.0$, $1.00\times$)} & $\mathbf{67.12 \pm 0.70}$ & $0.2502 \pm 0.0028$ & $\mathbf{0.0701}$ \\
\midrule
BF16$^\ddagger$ & Oblique-1Stage (1-seed ref.) & $67.06$ & $0.2411$ & $0.0676$ \\
BF16$^\ddagger$ & \method{} (1-seed ref.) & $66.38$ & $0.2448$ & $0.0690$ \\
\bottomrule
\end{tabular}
\end{table}

\paragraph{Damping factor $\beta$ and client cache rank $r_{e,i}$ sensitivity.}
On Qwen2.5-1.5B (8-task commonsense, $k = 4$, 16 rounds, 12-bit SecAgg, $s = 20261204$), sweeping $\beta = \gamma \in \{0.80, 0.90, 0.95, 1.00\}$ at $r_{e,i} = r_i, r_E = 2k$ yields R16 accuracy / NLL / cohort-aggregate cache ratio $\overline{R}_{\mathrm{cache,agg}}^{16} = (\frac{1}{N}\sum_i \|e_i^{16}\|_F)/\|D_{16}\|_F$ of $66.88\% / 0.2444 / 4.09\times$ ($\beta=0.80$), $67.25\% / 0.2471 / 11.70\times$ ($\beta=0.90$), $67.56\% / 0.2456 / 20.15\times$ ($\beta=0.95$), and $67.25\% / 0.2445 / 35.78\times$ ($\beta=1.00$, where undamped cache magnitude grows $3.06\times$ larger than $\beta=0.90$). Sweeping client cache rank $r_{e,i} \in \{0.5 r_i, 1.0 r_i, 2.0 r_i\}$ at $\beta = 0.90$ yields $66.75\% / 0.2482$ ($0.5 r_i$), $67.25\% / 0.2471$ ($1.0 r_i$), and $66.75\% / 0.2464$ ($2.0 r_i$). Although multi-round cache accumulation can exceed single-round rank $\rank(P_{\mathcal{N}_t}(\Delta_i^t)) \le r_i$ in principle, these measurements empirically indicate that $r_{e,i} = r_i$ suffices with diminishing returns at $2r_i$.

\subsection{High-Rank Exclusive-Specialist Stress Test (Partial Participation)}
\label{app:specialist-stress}
To test whether \method{} and \methodr{} preserve unique super-rank client knowledge under partial participation, we construct an asymmetric $N{=}8$ split on Qwen2.5-1.5B ($k{=}4$, 20 rounds, 12-bit SecAgg, 3 seeds $s \in \{20261204, 20261205, 20261206\}$). Six generalists with ranks $[2,2,4,4,8,8]$ train exclusively on BoolQ, PIQA, Social-IQA, and HellaSwag, while two super-rank specialists ($r_i{=}16$) hold exclusive data for ARC-Challenge, ARC-Easy, OpenBookQA, and WinoGrande; after full-cohort bootstrap at Round~1, each regular round samples $3$ generalists and $1$ specialist ($50\%$ participation). As \cref{tab:specialist-stress} shows, \cfodelta{} in No-EF lifts overall accuracy ($66.08\% \to 66.69\%$) and specialist accuracy ($67.54\% \to 68.25\%$) above FedIT ($66.19\%$ and $67.58\%$). Adding dual-sided error feedback lowers 20-round self-trajectory compression error $\mathrm{CumErr}_k$ by $34.1\%$ for \method{} and $35.4\%$ for \methodr{} relative to No-EF ($2.65\times$ below FedIT), reduces validation NLL ($0.2091 \to 0.2083$ and $0.2081$), and narrows cross-seed accuracy spread ($\pm 0.44\% \to \pm 0.25\%$ and $\pm 0.10\%$), while keeping overall and specialist accuracy close to No-EF rather than pushing specialist classification accuracy higher.

\begin{table}[t]
\centering
\caption{High-rank exclusive-specialist stress test (Qwen2.5-1.5B, $N{=}8$: 6 generalists $[2,2,4,4,8,8]$ vs.\ 2 super-rank specialists $r_i{=}16$ on disjoint 4-task subsets; $k{=}4$, $50\%$ participation, 20 rounds, 12-bit SecAgg; full 3-seed mean $\pm$ SD). $\mathrm{CumErr}_k$ measures each method's compression fidelity against its own unquantized live update sum $[S_{\mathrm{cum}}]_k$.}
\label{tab:specialist-stress}
\small
\setlength{\tabcolsep}{4.0pt}
\resizebox{\textwidth}{!}{%
\begin{tabular}{lccccc}
\toprule
Method (Upload) & Overall Acc (\%) $\uparrow$ & Overall NLL $\downarrow$ & Gen-4 Acc (\%) $\uparrow$ & Spec-4 Acc (\%) $\uparrow$ & $\mathrm{CumErr}_k$ $\downarrow$ \\
\midrule
FedIT ($4.00\times$) & $66.19 \pm 0.45$ & $0.2101 \pm 0.0012$ & $64.79 \pm 0.72$ & $67.58 \pm 0.63$ & \gradbar[style=icmlerr,error=0.0214]{0.3811}\,$0.3811 \pm 0.0214$ \\
Truncated + Tan ($1.00\times$) & $66.08 \pm 0.37$ & $0.2117 \pm 0.0013$ & $64.62 \pm 0.62$ & $67.54 \pm 0.26$ & \gradbar[style=icmlerr,error=0.0128]{0.3019}\,$0.3019 \pm 0.0128$ \\
No-EF (\cfodelta{} + Tan, $1.00\times$) & $\mathbf{66.69 \pm 0.44}$ & $0.2091 \pm 0.0014$ & $65.12 \pm 0.78$ & $\mathbf{68.25 \pm 0.25}$ & \gradbar[style=icmlerr,error=0.0170]{0.2225}\,$0.2225 \pm 0.0170$ \\
\rowcolor{sagehighlight} \textbf{\method{}} ($\tau{=}\infty$, $1.00\times$) & $66.62 \pm 0.25$ & $0.2083 \pm 0.0014$ & $\mathbf{65.25 \pm 0.66}$ & $68.00 \pm 0.25$ & \gradbar[style=icmlerr,error=0.0116]{0.1466}\,$0.1466 \pm 0.0116$ \\
\rowcolor{sagehighlight} \textbf{\methodr{}} ($\tau{=}4$, $1.25\times$) & $66.52 \pm 0.10$ & $\mathbf{0.2081 \pm 0.0011}$ & $64.88 \pm 0.00$ & $68.17 \pm 0.19$ & \gradbar[style=icmlerr,error=0.0103]{0.1438}\,$\mathbf{0.1438 \pm 0.0103}$ \\
\bottomrule
\end{tabular}}
\end{table}

\subsection{Complementary Roles of Client and Server EF: Five-Variant Ablation Across Scales}
\label{app:fivearm-full}
To isolate the complementary roles of client-side normal caching ($e_i^t$) and server-side spectral-tail caching ($E_{\mathrm{srv}}^t$), \cref{tab:fivearm-full} reports a paired five-variant ablation (No-EF, Server-EF, Client-EF, \method{}, and \methodr{}) across three $3$-seed configurations sharing identical initialization, training seeds, participation, and $12$-bit SecAgg quantization: Qwen2.5-1.5B at $k{=}4$ ($16$ rounds), Qwen2.5-1.5B at $k{=}8$ ($16$ rounds), and OpenChat-3.5-7B at $k{=}8$ ($12$ rounds). Three consistent patterns emerge across scales:
(1)~Client-EF drives the primary reduction in answer NLL and $\mathrm{CumErr}_k$ over No-EF, but relies solely on passive subspace rotation ($1.75\%$--$8.79\%$ harvested normal energy) and shows a slight accuracy dip on all three configurations.
(2)~Server-EF alone cannot recover unobserved client normal modes ($0.00\%$ harvest) because $P_{\mathcal{N}_t}(\Delta_i^t)$ never enters the server upload.
(3)~Pairing both buffers in \method{} at identical $1.00\times$ bandwidth lifts mean accuracy over Client-EF on all three configurations (paired $3$-seed $\Delta\mathrm{Acc}$: $+0.17{\pm}0.18$ at $1.5$B $k{=}4$, $+0.12{\pm}0.11$ at $1.5$B $k{=}8$, $+0.13{\pm}0.22$ on $7$B) and tightens cross-seed dispersion on two of three settings ($\pm 0.19\%$ vs.\ $\pm 0.24\%$ at $1.5$B $k{=}4$, $\pm 0.12\%$ vs.\ $\pm 0.33\%$ on $7$B; $\pm 0.38\%$ vs.\ $\pm 0.27\%$ at $1.5$B $k{=}8$) at a tiny trade-off in raw NLL and $\mathrm{CumErr}_k$ (paired $\Delta\mathrm{NLL} = +0.0001$ to $+0.0007$; $\Delta\mathrm{CumErr}_k = +0.0001$ to $+0.0020$), while Server-EF supplies the public residual subspace $E_{\mathrm{srv}}^t$ needed for \methodr{}'s deterministic $\tau{=}4$ refresh. Enabling refresh multiplies harvested normal energy $3.1\times$--$6.5\times$ ($17.20\%$ on $1.5$B $k{=}4$, $27.00\%$ on $1.5$B $k{=}8$, $11.33\%$ on $7$B): downstream task gains depend on heterogeneity, rotation, and refresh budget---recovering the $1.5$B $k{=}4$ accuracy dip ($67.08\%$, paired $+0.35{\pm}0.40$ over Client-EF) while nearly matching Client-EF's lowest NLL ($0.2500$ vs.\ $0.2499$), achieving the highest accuracy ($81.58\%$, paired $+0.21{\pm}0.07$ over Client-EF across all three seeds) and lowest $\mathrm{CumErr}_k$ ($0.7892$) on OpenChat-3.5-7B, whereas at $1.5$B $k{=}8$ higher harvest lowers NLL ($0.2353$) and $\mathrm{CumErr}_k$ ($0.1100$) without lifting accuracy ($66.29\%$). Client BF16 cache memory averages $1.95$\,MB on $1.5$B ($12.19$\,MB on $7$B) and server buffer $E_{\mathrm{srv}}^t$ uses $2.08$--$13.00$\,MB; \cref{tab:fivearm-full} reports unoptimized FP64 reference per-round overheads ($350$--$1076$\,ms/round), whereas FP32 execution reduces client EF time to $56.9$--$122.2$\,ms/round (\cref{tab:client-profile}).

\begin{table}[t]
\centering
\caption{Five-variant EF ablation across two model scales and two target ranks ($3$-seed mean $\pm$ SD across $s \in \{20261204, 20261205, 20261206\}$, 8-Task Commonsense, 12-bit SecAgg). Inj.\ $E$ and Rel.\ $E$ report cumulative layer-mean injected and released normal-cache squared Frobenius energy; Harv.\ is $\mathrm{Rel.}\ E / \mathrm{Inj.}\ E$; Mem.\ reports mean BF16 cache storage (client / server, MB); Time reports FP64 reference per-round extra overhead (client EF / server agg, ms).}
\label{tab:fivearm-full}
\small
\setlength{\tabcolsep}{3.0pt}
\resizebox{\textwidth}{!}{%
\begin{tabular}{lcccccccc}
\toprule
Scale / Variant & Acc (\%) $\uparrow$ & NLL $\downarrow$ & $\mathrm{CumErr}_k$ $\downarrow$ & Inj.\ $E$ & Rel.\ $E$ & Harv.\ (\%) $\uparrow$ & Mem.\ (C/S MB) & Time (C/S ms) \\
\midrule
\multicolumn{9}{l}{\textit{Qwen2.5-1.5B ($k{=}4$, $16$ rounds, $56$ layers; paired $3$-seed)}} \\
No-EF & $\mathbf{67.17 \pm 0.41}$ & $0.2607 \pm 0.0089$ & $0.1316 \pm 0.0027$ & $0.298$ & $0.000$ & $0.00 \pm 0.00$ & $0.00 / 0.00$ & $4 / 391$ \\
Server-EF only & $67.12 \pm 0.60$ & $0.2631 \pm 0.0082$ & $0.1360 \pm 0.0028$ & $0.299$ & $0.000$ & $0.00 \pm 0.00$ & $0.00 / 2.08$ & $4 / 402$ \\
Client-EF only & $66.73 \pm 0.24$ & $\mathbf{0.2499 \pm 0.0060}$ & $\mathbf{0.1025 \pm 0.0034}$ & $0.292$ & $0.010$ & $3.28 \pm 0.22$ & $1.95 / 0.00$ & $352 / 197$ \\
\rowcolor{sagehighlight} \textbf{\method{}} ($\tau{=}\infty$) & $66.90 \pm 0.19$ & $0.2505 \pm 0.0065$ & $0.1044 \pm 0.0036$ & $0.294$ & $0.010$ & $3.46 \pm 0.29$ & $1.95 / 2.08$ & $352 / 208$ \\
\rowcolor{sagehighlight} \textbf{\methodr{}} ($\tau{=}4$) & $67.08 \pm 0.38$ & $0.2500 \pm 0.0060$ & $0.1036 \pm 0.0032$ & $0.283$ & $\mathbf{0.049}$ & $\mathbf{17.20 \pm 0.39}$ & $1.95 / 2.08$ & $350 / 227$ \\
\midrule
\multicolumn{9}{l}{\textit{Qwen2.5-1.5B ($k{=}8$, $16$ rounds, $56$ layers; paired $3$-seed)}} \\
No-EF & $66.69 \pm 0.17$ & $0.2395 \pm 0.0023$ & $0.1287 \pm 0.0062$ & $0.138$ & $0.000$ & $0.00 \pm 0.00$ & $0.00 / 0.00$ & $5 / 619$ \\
Server-EF only & $\mathbf{66.77 \pm 0.18}$ & $0.2399 \pm 0.0009$ & $0.1325 \pm 0.0063$ & $0.138$ & $0.000$ & $0.00 \pm 0.00$ & $0.00 / 4.16$ & $5 / 920$ \\
Client-EF only & $66.44 \pm 0.27$ & $0.2356 \pm 0.0003$ & $0.1101 \pm 0.0072$ & $0.134$ & $0.012$ & $8.79 \pm 0.70$ & $1.95 / 0.00$ & $587 / 310$ \\
\rowcolor{sagehighlight} \textbf{\method{}} ($\tau{=}\infty$) & $66.56 \pm 0.38$ & $0.2360 \pm 0.0009$ & $0.1111 \pm 0.0072$ & $0.135$ & $0.016$ & $12.00 \pm 0.75$ & $1.95 / 4.16$ & $586 / 612$ \\
\rowcolor{sagehighlight} \textbf{\methodr{}} ($\tau{=}4$) & $66.29 \pm 0.30$ & $\mathbf{0.2353 \pm 0.0004}$ & $\mathbf{0.1100 \pm 0.0065}$ & $0.128$ & $\mathbf{0.035}$ & $\mathbf{27.00 \pm 0.30}$ & $1.95 / 4.16$ & $588 / 734$ \\
\midrule
\multicolumn{9}{l}{\textit{OpenChat-3.5-7B ($k{=}8$, $12$ rounds, $64$ layers; paired $3$-seed)}} \\
No-EF & $81.46 \pm 0.19$ & $0.1031 \pm 0.0045$ & $0.7975 \pm 0.0244$ & $0.324$ & $0.000$ & $0.00 \pm 0.00$ & $0.00 / 0.00$ & $6 / 438$ \\
Server-EF only & $81.50 \pm 0.12$ & $0.1030 \pm 0.0044$ & $0.7967 \pm 0.0244$ & $0.324$ & $0.000$ & $0.00 \pm 0.00$ & $0.00 / 13.00$ & $6 / 686$ \\
Client-EF only & $81.38 \pm 0.33$ & $\mathbf{0.1025 \pm 0.0041}$ & $0.7898 \pm 0.0260$ & $0.323$ & $0.006$ & $1.75 \pm 0.03$ & $12.19 / 0.00$ & $1074 / 302$ \\
\rowcolor{sagehighlight} \textbf{\method{}} ($\tau{=}\infty$) & $81.50 \pm 0.12$ & $0.1026 \pm 0.0042$ & $0.7899 \pm 0.0258$ & $0.323$ & $0.006$ & $1.89 \pm 0.02$ & $12.19 / 13.00$ & $1073 / 551$ \\
\rowcolor{sagehighlight} \textbf{\methodr{}} ($\tau{=}4$) & $\mathbf{81.58 \pm 0.31}$ & $0.1026 \pm 0.0042$ & $\mathbf{0.7892 \pm 0.0257}$ & $0.322$ & $\mathbf{0.036}$ & $\mathbf{11.33 \pm 0.23}$ & $12.19 / 13.00$ & $1076 / 661$ \\
\bottomrule
\end{tabular}}
\end{table}

\subsection{Comparison with Recent Heterogeneous Baselines and Held-Out MMLU Evaluation}
\label{app:new-baselines}
We evaluate three recent heterogeneous-rank federated LoRA baselines under identical local training budgets ($H{=}8$ AdamW, identical Non-IID client partitions, and $3$ random seeds):
(i)~\textbf{FedHera} \citep{xiao2026fedhera} combines dense server-side product aggregation with Adaptive Tail Warm-up (ATW, \S4.4, Eqs.~11--12): at round $t$, the server measures each client's plaintext cosine alignment $s_i^t = \langle B_i^t A_i^t, M^t \rangle_F / (\|B_i^t A_i^t\|_F \|M^t\|_F)$ and gates sub-rank frozen tails via $\lambda_i^t = \operatorname{clip}_{[0,1]}\!\big(1 - \exp(-(1 + s_i^t \cdot 0.9^{t - 1 - t_i^{\mathrm{last}}})\, t / 2)\big)$, yielding a small early-round origin gap ($\max_t \|W_{i,\mathrm{eff}}^{t,0} - (W_0+M^t)\|_F / \|M^t\|_F = 0.0652$) compared to \cfodelta{}'s exact $0.0000$.
(ii)~\textbf{FedHL} \citep{peng2025fedhl} aggregates exact client deltas around the dense server reference $M^t$ using inverse-truncation weighting $p_i^\star \propto (D_i + \epsilon)^{-1}$, where $D_i := \sum_\ell \|M_\ell^t - [M_\ell^t]_{r_i}\|_F^2$ and $\epsilon = \max(\overline{D}, 10^{-4})$ (the first-order residual-energy form corresponding to \citealp{peng2025fedhl}, App.~Eq.~21; literal substitution of their Eq.~8 into Eq.~15 instead yields $D_i^2$ with a fixed constant $\epsilon > 0$), incurring a $0.3381$ early-round origin gap on sub-rank clients due to truncated initialization.
(iii)~\textbf{SHE-LoRA} \citep{liu2026shelora} selects $1\%$--$10\%$ Wanda-salient columns of $A_i$ for CKKS homomorphic encryption (TenSEAL \texttt{poly\_deg=8192}, leaving $90\%$--$99\%$ of factors in plaintext for server SVD). To compare communication across protocol layers, we report three quantities on 56-layer Qwen2.5-1.5B:
(a)~\emph{Theoretical scalar count}: \method{} sends $544{,}768$ scalars/round at $k{=}4$ ($1{,}089{,}536$ at $k{=}8$; $61\%$ fewer projected scalars than Tan-Norm-JS);
(b)~\emph{Encoded payload bytes}: \method{}'s $32$-bit SecAgg ring vector ($\mathbb{Z}_{2^{32}}$) requires $2.08$\,MiB at $k{=}4$ ($4.16$\,MiB at $k{=}8$; ideal packed $12$-bit signal payload is $0.78$\,MiB / $1.56$\,MiB), whereas SHE-LoRA's analytic encoded client uplink requires $22.86$\,MiB ($1.86$\,MiB FP16 plaintext $+ 21.00$\,MiB CKKS ciphertexts, excluding key setup and framing), giving aligned encoded-payload ratios of $11.0\times$ vs.\ \method{} at $k{=}4$, $8.80\times$ asymptotic amortized ($8.69\times$ over $15$ regular rounds) vs.\ \methodr{} ($\tau{=}4$), and $5.50\times$ vs.\ \method{} at $k{=}8$ ($29.3\times / 14.7\times$ vs.\ packed $12$-bit signals);
(c)~\emph{Measured end-to-end TCP wire traffic}: metered via a Flower~1.32.1 \texttt{SecAgg+} relay (\cref{tab:flower-overhead}), totaling $67.06$\,MB across $8$ clients ($8.38$\,MB/client bidirectional including masks, shares, and framing at $k{=}8, p{=}0\%$).

\paragraph{Held-out MMLU \texttt{test} evaluation (\cref{tab:new-baselines-detail,tab:mmlu-test-audit}).}
All MMLU experiments train on Hendrycks' official \texttt{auxiliary\_train} split ($99{,}842$ examples) and evaluate macro-averaged accuracy on the disjoint $57$-subject \texttt{val} split ($943$ examples). To confirm generalization beyond \texttt{val}, \cref{tab:mmlu-test-audit} evaluates eight representative protocols jointly on both \texttt{val} and a stratified $2{,}850$-example subset ($50$/subject) of the official MMLU \texttt{test} split ($s{=}20261204$, with $3$-seed \texttt{test} means in parentheses for FedHera, FedHL, and SHE-LoRA). Across all eight methods, official \texttt{test} accuracy remains within $\le 1.0$ point of \texttt{val} ($52.84\%$--$56.49\%$), with minor single-seed rank swaps among closely spaced SecAgg methods (No-EF $56.49\%$ vs.\ \method{}/\methodr{} $56.11\%$ on \texttt{test}, while \methodr{} achieves the lowest SecAgg \texttt{test} NLL at $0.2664$).

\begin{table}[t]
\centering
\caption{Rank-$k$ deployment parity vs.\ unconstrained dense server evaluation for FedHera, FedHL, and SHE-LoRA (Qwen2.5-1.5B; $3$-seed mean $\pm$ SD for $k{=}4$, $s{=}20261204$ for $k{=}8$; $\max_t\mathrm{OGap}$ denotes peak early origin gap).}
\label{tab:new-baselines-detail}
\small
\setlength{\tabcolsep}{4.2pt}
\resizebox{\textwidth}{!}{%
\begin{tabular}{lcccccc}
\toprule
Baseline (Interface) & CS $k{=}4$ Rank-$k$ (Acc / NLL) & CS $k{=}4$ Dense (Acc / NLL) & CS $k{=}8$ Rank-$k$ / Dense & MMLU Val Rank-$k$ / Dense & $\max_t\mathrm{OGap}$ & Payload ($k{=}4$) \\
\midrule
SHE-LoRA (CKKS $1$--$10\%$) & $66.81{\scriptstyle\pm 0.11}$ / $0.2475$ & $66.58{\scriptstyle\pm 0.30}$ / $0.2462$ & $66.38$ / $66.44$ & $55.29$ / $55.24$ & $0.0000$ & $22.86$\,MiB ($11.0\times$ ring) \\
FedHera (Plaintext ATW) & $66.73{\scriptstyle\pm 0.43}$ / $0.2401$ & $66.48{\scriptstyle\pm 0.13}$ / $0.2335$ & $66.19$ / $65.94$ & $55.65$ / $55.92$ & $0.0652$ & Plaintext \\
FedHL (Plaintext Inv-Energy $p_i^*$) & $66.08{\scriptstyle\pm 0.55}$ / $0.2341$ & $66.29{\scriptstyle\pm 0.13}$ / $0.2266$ & $66.94$ / $66.06$ & $55.80$ / $55.76$ & $0.3381$ & Plaintext \\
\bottomrule
\end{tabular}}
\end{table}

\begin{table}[t]
\centering
\caption{Joint MMLU \texttt{val} ($943$) and official held-out \texttt{test} ($2{,}850$ examples, $50$/subject) evaluation on Qwen2.5-1.5B (trained on \texttt{auxiliary\_train}, $k{=}4$, $s{=}20261204$, paired NVIDIA L20 run; $3$-seed \texttt{test} means in parentheses for FedHera, FedHL, and SHE-LoRA; hardware parity detailed in \cref{app:protocol-repro}).}
\label{tab:mmlu-test-audit}
\small
\setlength{\tabcolsep}{4.8pt}
\resizebox{\textwidth}{!}{%
\begin{tabular}{lcccccc}
\toprule
Method ($k{=}4$, $s{=}20261204$) & Privacy Interface & Regular Uplink & MMLU \texttt{val} Acc (943) & MMLU \texttt{val} NLL & Official \texttt{test} Acc (2850) & Official \texttt{test} NLL \\
\midrule
FedIT (ZeroPad) & 1-Stage SecAgg & $4.00\times$ & $51.89\%$ & $0.5753$ & $52.84\%$ & $0.5923$ \\
FedASK (2-Stage) & 2-Stage SecAgg & $2.00\times + \Psi^t$ & $54.87\%$ & $0.2846$ & $55.58\%$ & $0.2970$ \\
SHE-LoRA (CKKS $1$--$10\%$) & Selective HE & $11.0\times$ ring & $55.71\%$ & $0.2728$ & $55.65\%$ ($56.05{\scriptstyle\pm 0.88}\%$) & $0.2788$ ($0.2795$) \\
No-EF (\cfodelta{} + Tan) & 1-Stage SecAgg & $\mathbf{1.00\times}$ & $55.91\%$ & $0.2655$ & $\mathbf{56.49\%}$ & $0.2763$ \\
\rowcolor{sagehighlight} \textbf{\method{}} ($\tau{=}\infty$, Ours) & 1-Stage SecAgg & $\mathbf{1.00\times}$ & $\mathbf{56.55\%}$ & $0.2563$ & $56.11\%$ & $0.2677$ \\
\rowcolor{sagehighlight} \textbf{\methodr{}} ($\tau{=}4$, Ours) & 1-Stage SecAgg & $1.25\times$ & $56.21\%$ & $0.2561$ & $56.11\%$ & $0.2664$ \\
\textit{FedHera (ATW)} & \textit{Plaintext} & \textit{Plaintext} & $55.64\%$ & $0.2618$ & $55.89\%$ ($56.16{\scriptstyle\pm 0.50}\%$) & $0.2695$ ($0.2685$) \\
\textit{FedHL (Inv-Energy $p_i^*$)} & \textit{Plaintext} & \textit{Plaintext} & $56.42\%$ & $\mathbf{0.2507}$ & $56.42\%$ ($56.67{\scriptstyle\pm 0.52}\%$) & $\mathbf{0.2557}$ ($0.2561$) \\
\bottomrule
\end{tabular}}
\end{table}

\subsection{Large Client Scale ($N{=}20, 32, 64$) and Theory-to-Practice Sensitivity}
\label{app:scale-sensitivity}
\cref{tab:scale-n20-64,tab:scale-sensitivity} evaluate four stress regimes bridging idealized theory (\cref{thm:convergence}) and practical deployment on Qwen2.5-1.5B (8-Task Commonsense, 12-bit SecAgg, $s{=}20261204$):
(1)~\textbf{Client scale and low participation ($N{=}20, 32, 64$):} At $N{=}20$ ($m{=}10$/round, $50\%$ participation), \method{} gains $+1.68$ points over FedIT ($67.06\%$ vs.\ $65.38\%$) at $4\times$ lower regular upload. Scaling further to $N{=}32$ ($m{=}8$/round, $25\%$ participation) and $N{=}64$ ($m{=}16$/round, $25\%$ participation) with edge-skewed client ranks ($50\%$ $r_i{=}2$, $25\%$ $r_i{=}4$, $12.5\%$ $r_i{=}8$, $12.5\%$ $r_i{=}16$, final mean staleness $2.6$--$3.7$ rounds), \method{} and \methodr{} sustain a $2.2$--$2.9$-point accuracy lead and $\approx 1.0$ NLL reduction over FedIT while cutting $\mathrm{CumErr}_k$ by $16\%$ over No-EF.
(2)~\textbf{Local-SGD validation (\cref{thm:convergence} optimizer):} Replacing AdamW with local SGD ($\eta_{\mathrm{loc}}: 0.15 \to 0.015$, matching \cref{ass:direction}'s optimizer class) yields final-round layer-mean $\sigma_k(M^{16}) \ge 0.0032$ and $\mu_{16} \ge 0.0024$ (an empirical summary rather than an all-round uniform spectral certificate); here \method{} ($64.62\%$, $0.2149$ NLL, $0.5972$ $\mathrm{CumErr}_k$, $27.95\%$ harvest) beats Client-EF ($64.19\%$, $0.2154$, $0.5983$, $25.88\%$) on every metric, and \methodr{} achieves the top accuracy ($64.94\%$) and harvest ($36.34\%$).
(3)~\textbf{Low-rank degeneracy ($k{=}2$ and low-$w_{\ge k}{=}0.25$):} Under extreme rank compression ($k{=}2$) or when $75\%$ of clients fall below target rank ($[2]^6 + [4]^2$ at $k{=}4$, where $\mu_t$ contracts to $0.0012$), \method{} and \methodr{} remain stable; notably, under $w_{\ge k}{=}0.25$, \methodr{} harvests $87.56\%$ of normal energy, reduces client cache norm $\|e\|_F$ from $0.0014$ to $0.0005$, and achieves the highest accuracy ($64.56\%$) and lowest NLL ($1.1223$).
(4)~\textbf{Cache-rank sensitivity and $32$-round long-run boundedness:} Increasing $(r_{e,i}, r_E)$ from $(2, k)$ to $(r_i, 4k)$ monotonically lowers $\mathrm{CumErr}_k$ ($0.1418 \to 0.1377$) and lifts accuracy ($66.62\% \to 66.88\%$) with diminishing returns past our default $(r_i, 2k)$. Over $32$ rounds ($2\times$ horizon), damped caches contract smoothly without drift (\cref{cor:buffer-bounded}) while preserving a $23\%$--$24\%$ $\mathrm{CumErr}_k$ advantage over No-EF.

\begin{table}[t]
\centering
\caption{Client-scale and low-participation evaluation ($N{=}20, 32, 64$; Qwen2.5-1.5B, 8-Task Commonsense, $k{=}4$, $16$ rounds, 12-bit SecAgg, $s{=}20261204$). Up.\ MiB reports cumulative per-client packed $12$-bit signal uplink ($1.5$\,B/scalar $\div 1024^2$; multiply by $2.67\times$ for $32$-bit SecAgg ring uplink). For FedIT, $\mathrm{CumErr}_k$ is \textit{n/a} because it averages zero-padded rank-$16$ factors without rank-$k$ product retraction.}
\label{tab:scale-n20-64}
\small
\renewcommand{\arraystretch}{0.94}
\setlength{\tabcolsep}{5.5pt}
\begin{tabular}{lcccc}
\toprule
\multicolumn{5}{l}{\textit{(a) $N{=}20$, $50\%$ participation ($m{=}10$/rnd, $k{=}4$, $16$ rounds)}} \\
Method & Regular Uplink & Acc (\%) $\uparrow$ & NLL $\downarrow$ & Up.\ MiB $\downarrow$ \\
\midrule
FedIT & $4.00\times$ & $65.38$ & $0.5062$ & $50.0$ \\
Oblique-1Stage & $2.55\times$ & $66.62$ & $0.2488$ & $31.9$ \\
No-EF & $\mathbf{1.00\times}$ & $67.00$ & $0.2527$ & $\mathbf{13.8}$ \\
\rowcolor{sagehighlight} \textbf{\method{}} ($\tau{=}\infty$) & $\mathbf{1.00\times}$ & $\mathbf{67.06}$ & $\mathbf{0.2475}$ & $\mathbf{13.8}$ \\
\bottomrule
\end{tabular}

\vspace{6pt}
\begin{tabular}{lccccc}
\toprule
\multicolumn{6}{l}{\textit{(b) $N{=}32$ and $N{=}64$, $25\%$ participation (edge-skewed ranks, $k{=}4$, $16$ rounds)}} \\
Scale / Method (Regular Uplink) & Acc (\%) $\uparrow$ & NLL $\downarrow$ & $\mathrm{CumErr}_k$ $\downarrow$ & Harv.\ (\%) $\uparrow$ & Up.\ MiB $\downarrow$ \\
\midrule
\multicolumn{6}{l}{\textit{$N{=}32$, $m{=}8$/rnd (mean staleness $2.6$ rounds)}} \\
FedIT ($4.00\times$) & $60.88$ & $2.6412$ & \textit{n/a} & $0.00$ & $50.0$ \\
No-EF ($1.00\times$) & $63.38$ & $1.7154$ & $0.1134$ & $0.00$ & $\mathbf{13.8}$ \\
Client-EF ($1.00\times$) & $\mathbf{63.75}$ & $\mathbf{1.5956}$ & $0.0955$ & $3.27$ & $\mathbf{13.8}$ \\
\rowcolor{sagehighlight} \textbf{\method{}} ($1.00\times$) & $63.56$ & $1.6279$ & $0.0955$ & $3.08$ & $\mathbf{13.8}$ \\
\rowcolor{sagehighlight} \textbf{\methodr{}} ($1.25\times$) & $63.38$ & $1.6049$ & $\mathbf{0.0950}$ & $\mathbf{9.29}$ & $17.0$ \\
\midrule
\multicolumn{6}{l}{\textit{$N{=}64$, $m{=}16$/rnd (mean staleness $3.7$ rounds)}} \\
FedIT ($4.00\times$) & $60.75$ & $2.6666$ & \textit{n/a} & $0.00$ & $50.0$ \\
No-EF ($1.00\times$) & $62.94$ & $1.6954$ & $0.0867$ & $0.00$ & $\mathbf{13.8}$ \\
Client-EF ($1.00\times$) & $63.06$ & $\mathbf{1.6214}$ & $0.0728$ & $3.22$ & $\mathbf{13.8}$ \\
\rowcolor{sagehighlight} \textbf{\method{}} ($1.00\times$) & $\mathbf{63.12}$ & $1.6606$ & $0.0728$ & $2.99$ & $\mathbf{13.8}$ \\
\rowcolor{sagehighlight} \textbf{\methodr{}} ($1.25\times$) & $63.06$ & $1.6310$ & $\mathbf{0.0724}$ & $\mathbf{5.81}$ & $17.0$ \\
\bottomrule
\end{tabular}
\end{table}

\begin{table}[t]
\centering
\caption{Theory-to-practice sensitivity regimes (Qwen2.5-1.5B, 8-Task Commonsense, 12-bit SecAgg, $s{=}20261204$). $\sigma_k$ and $\mu_t = w_{\ge k}\sigma_k$ denote final-round layer means; $\|e\|, \|E_{\mathrm{srv}}\|$ denote final mean cache Frobenius norms; VGap denotes $\|V_t - M^t\|_F / \|M^t\|_F$; Up.\ MiB reports cumulative per-client packed $12$-bit signal uplink ($2.67\times$ for $32$-bit ring).}
\label{tab:scale-sensitivity}
\small
\renewcommand{\arraystretch}{0.94}
\setlength{\tabcolsep}{4.0pt}
\resizebox{\textwidth}{!}{%
\begin{tabular}{lcccccccc}
\toprule
Regime / Method & Acc (\%) $\uparrow$ & NLL $\downarrow$ & $\mathrm{CumErr}_k$ $\downarrow$ & Harv.\ (\%) $\uparrow$ & $\sigma_k / \mu_t$ & $\|e\| / \|E_{\mathrm{srv}}\|$ & VGap & Up.\ MiB \\
\midrule
\multicolumn{9}{l}{\textit{Local-SGD Five-Variant Validation (\cref{thm:convergence} optimizer class, $k{=}4$, $16$ rounds)}} \\
No-EF & $64.62$ & $0.2165$ & $0.5996$ & $0.00$ & $.0035/.0026$ & $.0000/.0000$ & $0.000$ & $13.8$ \\
Server-EF & $64.19$ & $0.2178$ & $0.5999$ & $0.00$ & $.0036/.0027$ & $.0000/.0008$ & $0.034$ & $13.8$ \\
Client-EF & $64.19$ & $0.2154$ & $0.5983$ & $25.88$ & $.0032/.0024$ & $.0019/.0000$ & $0.050$ & $13.8$ \\
\rowcolor{sagehighlight} \textbf{\method{}} ($\tau{=}\infty$) & $64.62$ & $\mathbf{0.2149}$ & $\mathbf{0.5972}$ & $27.95$ & $.0035/.0026$ & $.0018/.0007$ & $0.060$ & $13.8$ \\
\rowcolor{sagehighlight} \textbf{\methodr{}} ($\tau{=}4$) & $\mathbf{64.94}$ & $0.2153$ & $\mathbf{0.5972}$ & $\mathbf{36.34}$ & $.0035/.0026$ & $.0015/.0009$ & $0.061$ & $17.0$ \\
\midrule
\multicolumn{9}{l}{\textit{Low-Rank Degeneracy A: Ultra-low global rank $k{=}2$ ($16$ rounds)}} \\
No-EF & $\mathbf{67.75}$ & $0.3491$ & $0.1691$ & $0.00$ & $.0549/.0549$ & $.0000/.0000$ & $0.000$ & $7.6$ \\
Client-EF & $67.38$ & $0.2949$ & $\mathbf{0.1203}$ & $1.61$ & $.0544/.0544$ & $.0195/.0000$ & $0.078$ & $7.6$ \\
\rowcolor{sagehighlight} \textbf{\method{}} ($\tau{=}\infty$) & $67.25$ & $\mathbf{0.2929}$ & $0.1207$ & $1.60$ & $.0543/.0543$ & $.0196/.0024$ & $0.078$ & $7.6$ \\
\rowcolor{sagehighlight} \textbf{\methodr{}} ($\tau{=}4$) & $67.38$ & $0.2947$ & $\mathbf{0.1203}$ & $\mathbf{9.13}$ & $.0542/.0542$ & $.0169/.0052$ & $0.079$ & $9.2$ \\
\midrule
\multicolumn{9}{l}{\textit{Low-Rank Degeneracy B: Low rank-coverage weight $w_{\ge k}{=}0.25$ ($[2]^6{+}[4]^2, k{=}4$, $16$ rounds)}} \\
No-EF & $64.31$ & $1.1627$ & $0.0466$ & $0.00$ & $.0050/.0012$ & $.0000/.0000$ & $0.000$ & $13.8$ \\
\rowcolor{sagehighlight} \textbf{\method{}} ($\tau{=}\infty$) & $64.38$ & $1.1486$ & $\mathbf{0.0444}$ & $27.85$ & $.0051/.0013$ & $.0014/.0011$ & $0.005$ & $13.8$ \\
\rowcolor{sagehighlight} \textbf{\methodr{}} ($\tau{=}4$) & $\mathbf{64.56}$ & $\mathbf{1.1223}$ & $0.0445$ & $\mathbf{87.56}$ & $.0051/.0013$ & $.0005/.0006$ & $0.005$ & $17.0$ \\
\midrule
\multicolumn{9}{l}{\textit{Cache-Rank Sensitivity (\method{}, $k{=}4$, $16$ rounds)}} \\
$(r_{e,i}{=}2, r_E{=}k)$ & $66.62$ & $0.2468$ & $0.1418$ & $3.48$ & $.0179/.0135$ & $.0093/.0018$ & $0.040$ & $13.8$ \\
$(r_{e,i}{=}4, r_E{=}2k)$ & $66.69$ & $\mathbf{0.2452}$ & $0.1394$ & $3.71$ & $.0180/.0135$ & $.0111/.0022$ & $0.046$ & $13.8$ \\
$(r_{e,i}{=}r_i, r_E{=}4k)$ & $\mathbf{66.88}$ & $0.2463$ & $\mathbf{0.1377}$ & $\mathbf{3.84}$ & $.0181/.0136$ & $.0133/.0022$ & $0.057$ & $13.8$ \\
\midrule
\multicolumn{9}{l}{\textit{Long-Horizon $32$-Round Boundedness ($k{=}4$, $2\times$ standard horizon)}} \\
No-EF & $\mathbf{66.50}$ & $0.2054$ & $0.1635$ & $0.00$ & $.0198/.0148$ & $.0000/.0000$ & $0.000$ & $26.3$ \\
Client-EF & $66.00$ & $0.2065$ & $\mathbf{0.1236}$ & $2.69$ & $.0203/.0152$ & $.0046/.0000$ & $0.019$ & $26.3$ \\
\rowcolor{sagehighlight} \textbf{\method{}} ($\tau{=}\infty$) & $66.19$ & $0.2056$ & $0.1253$ & $3.08$ & $.0202/.0152$ & $.0046/.0004$ & $\mathbf{0.018}$ & $26.3$ \\
\rowcolor{sagehighlight} \textbf{\methodr{}} ($\tau{=}4$) & $66.44$ & $\mathbf{0.2052}$ & $0.1241$ & $\mathbf{13.09}$ & $.0203/.0152$ & $.0039/.0014$ & $0.019$ & $32.5$ \\
\bottomrule
\end{tabular}}
\end{table}

\subsection{Experimental Protocol, Hardware Settings, and Controlled Mechanism Verification}
\label{app:protocol-repro}

\paragraph{Dataset splits, NLL metric, Tan-Norm-JS, and $[S_{\mathrm{cum}}]_k$ reference.}
(1)~\emph{Splits:} 8-Task Commonsense pools BoolQ, PIQA, SocialIQA, HellaSwag, WinoGrande, ARC-Easy, ARC-Challenge, and OpenBookQA with task-skewed Non-IID training splits ($60\%$ primary client, $20\%$ secondary client, $20\%$ uniform remainder) and a fixed stratified validation set of $200$ examples/task ($1{,}600$ total; $100$/task $= 800$ on 7B). 57-Subject MMLU partitions Hendrycks' official \texttt{auxiliary\_train} split ($99{,}842$ training examples) across clients by source-domain skew, evaluates macro-averaged accuracy on the disjoint 57-subject \texttt{val} split ($943$ examples, capped at $20$/subject), and additionally verifies final models on a stratified $2{,}850$-example subset ($50$/subject) of the official held-out MMLU \texttt{test} split (zero leakage between train, val, and test). GSM8K partitions $7{,}473$ training problems by reasoning-step count and evaluates greedy CoT generation (\texttt{max\_new\_tokens=256}) on $256$ held-out test problems.
(2)~\emph{Answer-token NLL:} Prompt tokens are masked (\texttt{label=-100}); per-choice NLL is length-normalized cross-entropy strictly over answer-option tokens, predicted class is $\arg\min_c \mathrm{NLL}(c)$, and reported NLL is the mean gold-choice NLL across validation examples.
(3)~\emph{Tan-Norm-JS baseline and GQA low-cost orientation:} Both Oblique-1Stage and Tan-Norm-JS use $p_{\mathrm{R}}{=}4, p_{\mathrm{L}}{=}10$ ($s_{\mathrm{R}}{=}a_t{+}4, s_{\mathrm{L}}{=}a_t{+}10$) with low-cost transpose orientation on rectangular layers: on Qwen2.5-1.5B GQA ($28$ \texttt{q\_proj} of $1536{\times}1536$ and $28$ \texttt{v\_proj} of $256{\times}1536$, where $\sum d^o / \sum(d^o{+}d^i) = 1792 / 4864 = 0.3684$, giving FFA-LoRA $1.47\times$), transposing \texttt{v\_proj} places the wider left probe $s_{\mathrm{L}}$ on $\min(d^o, d^i) = 256$ and $s_{\mathrm{R}}$ on $\max(d^o, d^i) = 1536$, yielding exact per-layer upload $\max(d^o, d^i)s_{\mathrm{R}} + \min(d^o, d^i)s_{\mathrm{L}}$ ($49{,}664/19{,}456 = 2.55\times$ at $k{=}4$, i.e., $60.8\% \approx 61\%$ less uplink for \method{}; $69{,}120/38{,}912 = 1.78\times$ at $k{=}8$). Tan-Norm-JS appends orthogonalized normal probes $\Omega = [V^t, V_\perp^t]$, $\Psi = [(U^t)^\top; (U_\perp^t)^\top]$, reconstructs the tangent block via \eqref{eq:tan-recon}, solves the normal core $C = U_\perp^\top Q_\perp$ ($Y_\perp = Q_\perp R_\perp$) with relative Tikhonov ridge $\lambda = (0.05\,\sigma_{\max}(C))^2$ via $X = V_C \operatorname{diag}\!\big(\frac{\sigma_j}{\sigma_j^2 + \lambda}\big) U_C^\top Z_\perp$, and applies empirical-Bayes James--Stein shrinkage $\lambda_{\mathrm{JS}} = \max\!\big(0, 1 - \frac{\sum_j (\sigma_j/(\sigma_j^2+\lambda))^2 \|Z_\perp - C X\|_F^2 / \max(p_{\mathrm{L}} - q, 1)}{\|X\|_F^2}\big)$ to $Q_\perp (\lambda_{\mathrm{JS}} X)$ \citep{james1961estimation}.
(4)~\emph{Reference $[S_{\mathrm{cum}}]_k$:} Accumulates exact unquantized cohort deltas $S_{\mathrm{cum}}^t = S_{\mathrm{cum}}^{t-1} + \sum_{i \in \mathcal{U}_t}\alpha_i^t \Delta_i^t$ over $8$ representative \texttt{q\_proj}/\texttt{v\_proj} layers (fixed shared logged updates in \cref{tab:gate-c4-full,tab:dropout-full}; each method's own unquantized live updates in \cref{tab:specialist-stress}, which therefore measures self-trajectory compression fidelity rather than proximity to a shared oracle trajectory) and computes layer-averaged $\|M^t - [S_{\mathrm{cum}}^t]_k\|_F / \|[S_{\mathrm{cum}}^t]_k\|_F$.
(5)~\emph{Quantization order, refresh schedule, and 50\%-participation thresholds:} All delta/tangent uploads clip and quantize unweighted tensors via \eqref{eq:app-fixed-point-enc} prior to $n_i$-weighting using $\chi_t = \max(0.5\sigma_1(M^t), 0.02)$ ($\chi_1 = 0.05$ at bootstrap; $\max(2.0\sigma_1(M^t), 0.05)$ for full-matrix oblique $S^t$). Buffer refresh triggers on regular rounds ($t > t_{\mathrm{boot}}$) with $t \equiv 0 \pmod\tau$ (R04/08/12/16 at $t_{\mathrm{boot}}{=}1, \tau{=}4$: $1.25\times$ asymptotic amortized, $1.267\times$ across the $15$ regular rounds). In $N{=}20$ $50\%$ participation (\cref{tab:scale-n20-64}), $m=10$ clients participate without mid-round drop ($|\mathcal{U}_t| = 10 \ge t_{\mathrm{th}}$, uniform $1/10$ weights); in the $N{=}8$ specialist test (\cref{tab:specialist-stress}), $m=4$ clients participate per regular round ($3$ generalists + $1$ specialist, $t_{\mathrm{th}} = 3$, full-cohort bootstrap at $t=1$).

\paragraph{Hardware environment and evaluation parity.}
All LLM experiments run in BF16 with FP64 server aggregation math on NVIDIA A30, L20, and A10 GPUs; native Flower~1.32.1 \texttt{SecAgg+} experiments run over multi-process CPU nodes. Within every controlled ablation and comparison (\cref{tab:openchat7b,tab:ablation-n20,tab:fivearm-full,tab:mmlu-test-audit,tab:scale-n20-64,tab:scale-sensitivity,tab:mechanism-verify}), all compared methods share identical random seeds ($s \in \{20261204, 20261205, 20261206\}$), data partitions, and GPU hardware. In \cref{tab:main_multitask}, FedHera, FedHL, and SHE-LoRA were evaluated on NVIDIA L20 while the remaining baselines were evaluated on NVIDIA A30 (where \method{} MMLU \texttt{val} scores across the three seeds are $56.23\%, 55.73\%, 55.49\% \to 55.82 \pm 0.38\%$); \cref{tab:mmlu-test-audit} provides a same-GPU (NVIDIA L20) comparison across all eight representative protocols on both \texttt{val} and held-out \texttt{test}. Small $0.05$--$0.32$-point shifts between A30 and L20 runs (\cref{tab:main_multitask} $67.12\%$ vs.\ \cref{tab:fivearm-full} $66.90\%$ on CS; $56.23\%$ vs.\ $56.55\%$ on seed-$0$ MMLU) reflect cross-GPU numerical differences rather than algorithmic differences.

\paragraph{Bootstrap-retry test and controlled visibility-to-task-recovery experiment.}
First, we test \cref{alg:dual-ef}'s bootstrap retry mechanism ($d^o{=}d^i{=}32, k{=}4, N{=}8, t_{\mathrm{th}}{=}5$) under a forced Round-1 abort ($4 < 5$) followed by Round-2 success ($8 \ge 5$). An unguarded \texttt{if $t=1$} check remains deadlocked at $\|M^t\|_F \equiv 0$ for all $t \ge 2$, whereas \cref{alg:dual-ef}'s $\mathsf{bootstrapped}$ retry guard cleanly rolls back attempt 1 to $(0, 0, 0)$, initializes $\rank(M^3) = 4$ ($\|M^3\|_F = 1.2182$) on attempt 2, and satisfies \cref{thm:conservation}'s virtual conservation law to machine precision ($5.58{\times}10^{-16}$) on all regular rounds $t \ge 3$.

Second, to test when structural error reduction translates into downstream task loss recovery versus when \cref{prop:kernel-coverage}(ii) blocks recovery, we run a 5-seed controlled toy benchmark on $F(M) = \frac{1}{N}\sum_{i=1}^N \frac{1}{2}\|M - W_i^\star\|_F^2$ ($d{=}32, k{=}2, N{=}4$, two $r_i{=}2$ generalists and two $r_i{=}6$ super-rank specialists, $M^0 = 1.6 e_1 e_1^\top + 0.9 e_2 e_2^\top$, $24$ rounds, $\beta{=}\gamma{=}0.90$) where every client executes $H{=}1$ step of \cfodelta{} LoRA factor SGD ($B_{i,1} = B_{i,0} - \eta G_i A_{i,0}^\top$, $A_{i,1} = A_{i,0} - \eta B_{i,0}^\top G_i$, $\Delta_i = B_{i,1} A_{i,1} - B_{i,0} A_{i,0}$, $\eta{=}0.04$) under two regimes (\cref{tab:mechanism-verify}):
(i)~\emph{Coupled visibility} ($50\%$ random cohort participation, independent extra rows $A_{\mathrm{ext},0} \sim \mathcal{N}(0, d^{-1})$): specialists hold unique normal signal $3.5 e_3 e_3^\top$ (initially $100\%$ inside $\mathcal{N}_0$) while generalists include tangent-visible coupling $1.1(e_2 e_3^\top + e_3 e_2^\top)$ that enters $E_{\mathrm{srv}}^t$ and rotates $(U^t, V^t)$ toward $e_3$. Here caching cuts $\mathrm{CumErr}_k$ by $54\%$--$59\%$, raises recovered entry $M_{3,3}$ from $0.5835$ to $0.6573$--$0.6648$, and reduces specialist loss $F_{\mathrm{spec}}$ from $4.6524$ to $4.4493$--$4.4683$ (global loss $2.5271 \to 2.4396$--$2.4473$). Consistent with \cref{tab:ablation-n20}, Client-EF achieves the lowest endpoint loss and $\mathrm{CumErr}_k$, while \methodr{} ($\tau{=}4$) lifts harvested normal energy from $4.1\%$ to $69.0\%$ and improves slightly over \method{} ($\tau{=}\infty$) without surpassing Client-EF on final loss.
(ii)~\emph{Permanent $\ker(\mathcal{L}_t)$ negative control}: we remove the generalist coupling and explicitly construct the full $4$-row super-rank extra block strictly inside $\mathcal{N}_0$ as $A_{\mathrm{ext},0} = [e_3^\top;\, 0;\, 0;\, 0] \in \R^{4 \times d}$ (first extra row $e_3^\top \perp [e_1, e_2]$ and remaining three rows zero; an unstructured random row $R$ would otherwise leak into tangent modes via $e_3^\top R^\top R [e_1, e_2] \neq 0$). This guarantees $\Delta_{\mathrm{spec}}^t = -\eta G_{\mathrm{spec}} A_{\mathrm{ext},0}^\top A_{\mathrm{ext},0} \in \mathcal{N}_t$ for every $t \ge 0$, matching \cref{prop:kernel-coverage}(ii): all four methods exhibit $0.00\%$ release, $M_{3,3} = 0.0000$, and identical unrecovered specialist loss ($6.1254$).

\begin{table}[t]
\centering
\caption{Controlled visibility-to-task-recovery toy verification (5-seed mean $\pm$ SD; $d{=}32, k{=}2, N{=}4$, ranks $[2,2,6,6]$, $H{=}1$ \cfodelta{} LoRA factor SGD, $24$ rounds). Caching lowers downstream specialist loss in the coupled-visibility regime tested here (Regime~I, with Client-EF achieving the lowest endpoint loss and \methodr{} lifting harvested energy to $69.0\%$), whereas permanently kernel-orthogonal updates with $\mathcal{N}_0$-aligned extra slots cannot be recovered by any variant (Regime~II, \cref{prop:kernel-coverage}(ii)).}
\label{tab:mechanism-verify}
\small
\setlength{\tabcolsep}{4.5pt}
\resizebox{\textwidth}{!}{%
\begin{tabular}{lccccc}
\toprule
Regime / Method & Global Loss $F(M^T)$ $\downarrow$ & Specialist Loss $F_{\mathrm{spec}}$ $\downarrow$ & Recovered $M_{3,3}$ $\uparrow$ & $\mathrm{CumErr}_k$ $\downarrow$ & Harv.\ \% $\uparrow$ \\
\midrule
\multicolumn{6}{l}{\textit{Regime I: Coupled Visibility (tangent coupling rotates $(U^t, V^t)$ into $e_3$)}} \\
No-EF & $2.5271 \pm 0.0905$ & $4.6524 \pm 0.2031$ & $0.5835$ & $0.0527$ & $0.00\%$ \\
Client-EF & $\mathbf{2.4396 \pm 0.0975}$ & $\mathbf{4.4493 \pm 0.2347}$ & $\mathbf{0.6648}$ & $\mathbf{0.0216}$ & $4.18\%$ \\
\method{} ($\tau{=}\infty$) & $2.4473 \pm 0.0960$ & $4.4683 \pm 0.2292$ & $0.6573$ & $0.0241$ & $4.12\%$ \\
\rowcolor{sagehighlight} \textbf{\methodr{}} ($\tau{=}4$) & $2.4437 \pm 0.0981$ & $4.4594 \pm 0.2350$ & $0.6609$ & $0.0243$ & $\mathbf{69.00\%}$ \\
\midrule
\multicolumn{6}{l}{\textit{Regime II: Permanent $\ker(\mathcal{L}_t)$ Negative Control (\cref{prop:kernel-coverage}(ii))}} \\
All 4 methods (identical) & $3.0629 \pm 0.0000$ & $6.1254 \pm 0.0000$ & $0.0000$ & $0.7650$ & $0.00\%$ \\
\bottomrule
\end{tabular}}
\end{table}

\clearpage
\section{Complete Round Procedure}
\label{app:round-algorithm}

\cref{alg:dual-ef} specifies the complete per-round execution of \method{}, including the explicit retry-safe seeded orthonormal bootstrap (guarded by $\mathsf{bootstrapped}$ so below-threshold aborts retry cleanly rather than stalling at $M^t \equiv 0$, with post-bootstrap regular rounds starting at $t_0 := t_{\mathrm{boot}} + 1$), optional $\tau$-periodic deterministic buffer-subspace refresh, \cfodelta{} initialization, single-invocation atomic SecAgg upload, and below-threshold rollback semantics.

\begin{algorithm}[htbp]
\caption{\method{}: Probe-Free Secure Dual-EF}
\label{alg:dual-ef}
\small
\begin{algorithmic}[1]
\REQUIRE Rank $k$, client ranks $\{r_i\}$, damping $\beta, \gamma \in [0, 1)$, buffer ranks $r_{e,i}{=}r_i, r_E{=}2k$, refresh period $\tau \in \mathbb{N} \cup \{\infty\}$ (width $p \le k$), SecAgg threshold $t_{\mathrm{th}}$.
\ENSURE Deployed rank-$k$ global adapter $M^{T+1} = B^{T+1} A^{T+1}$.
\STATE Initialize $M^1 = 0$, $E_{\mathrm{srv}}^1 = 0$, client caches $e_i^1 = 0$ ($\forall i \in \{1, \dots, N\}$), $\mathsf{bootstrapped} \gets \mathsf{false}$, $t_{\mathrm{boot}} \gets \bot$.
\FOR{round $t = 1, \dots, T$}
    \IF{\textbf{not} $\mathsf{bootstrapped}$}
        \STATE Server broadcasts public PRNG seed $\zeta_t$ generating orthonormal bases $\Omega^t \in \R^{d^i \times s_{\mathrm{R}}}, \Psi^t \in \R^{s_{\mathrm{L}} \times d^o}$ ($s_{\mathrm{R}}{=}k{+}p_{\mathrm{R}}, s_{\mathrm{L}}{=}k{+}p_{\mathrm{L}}$) and shared initial row seed $A_0^{\mathrm{pub}} \in \R^{k \times d^i}$.
        \STATE Each $i \in \mathcal{A}_t$ sets $B_{i,0}^t = 0$, $A_{i,0}^t$ from $A_0^{\mathrm{pub}}$ (padded by Kaiming rows if $r_i > k$), runs $H$ local steps to get $\Delta_i^t = B_{i,H}^t A_{i,H}^t$, and submits its low-cost oriented bootstrap sketch encoded via \eqref{eq:app-fixed-point-enc} to 1 SecAgg invocation ($e_i^{\mathrm{cand}} \gets 0$).
        \IF{SecAgg aborts ($|\mathcal{U}_t| < t_{\mathrm{th}}$)}
            \STATE Roll back $(M^{t+1}, E_{\mathrm{srv}}^{t+1}) \gets (0, 0)$ and $e_i^{t+1} \gets 0$ ($\forall i$); keep $\mathsf{bootstrapped} \gets \mathsf{false}$ (retry bootstrap on round $t{+}1$).
        \ELSE
            \STATE Server decodes $(\overline{Y}^t, \overline{Z}^t)$, reconstructs $\widehat{\Delta}^t = \overline{Y}^t (\Psi^t \overline{Y}^t)^\dagger \overline{Z}^t$, sets $M^{t+1} = [\widehat{\Delta}^t]_k$, $E_{\mathrm{srv}}^{t+1} = \mathcal{T}_{r_E}(\widehat{\Delta}^t - M^{t+1})$, and $e_i^{t+1} \gets 0$ ($\forall i$).
            \IF{$\rank(M^{t+1}) > 0$}
                \STATE Set $\mathsf{bootstrapped} \gets \mathsf{true}$ and $t_{\mathrm{boot}} \gets t$ (regular rounds start at $t_0 = t_{\mathrm{boot}} + 1$).
            \ENDIF
        \ENDIF
    \ELSE
        \STATE Server computes canonical SVD $M^t = U^t \Sigma^t (V^t)^\top$ ($a_t = \rank(M^t) \ge 1$).
        \IF{$t \equiv 0 \pmod\tau$ \textbf{and} $E_{\mathrm{srv}}^t \neq 0$}
            \STATE Extract top-$p$ orthonormal $U_{\mathrm{buf}}^t \perp U^t$, $V_{\mathrm{buf}}^t \perp V^t$ from $(I{-}P_{U^t}) E_{\mathrm{srv}}^t$ and $E_{\mathrm{srv}}^t (I{-}P_{V^t})$; set $\widetilde{U}^t{=}[U^t, U_{\mathrm{buf}}^t]$, $\widetilde{V}^t{=}[V^t, V_{\mathrm{buf}}^t]$.
        \ELSE
            \STATE Set probe-free bases $\widetilde{U}^t = U^t$, $\widetilde{V}^t = V^t$.
        \ENDIF
        \STATE Broadcast $(B^t, A^t)$ (and $(U_{\mathrm{buf}}^t, V_{\mathrm{buf}}^t)$ if $t \equiv 0 \pmod\tau$ and $E_{\mathrm{srv}}^t \neq 0$) to $\mathcal{A}_t$.
        \FOR{each client $i \in \mathcal{A}_t$ in parallel}
            \STATE Initialize $(B_{i,0}^t, A_{i,0}^t, T_i^t)$ via \eqref{eq:cfo-init}; run $H$ local steps to get $\Delta_i^t$ in \eqref{eq:cfo-delta}.
            \STATE Form $\widetilde{\Delta}_i^t = \Delta_i^t + \beta e_i^t$, compute $(Y_i^t, Z_i^t)$ by \eqref{eq:factor-chain-tan}, stage $e_i^{\mathrm{cand}} = \mathcal{T}_{r_{e,i}}(P_{\mathcal{N}_t}(\widetilde{\Delta}_i^t))$ by \eqref{eq:client-cache}, and upload $u_i^t$ encoded via \eqref{eq:app-fixed-point-enc} in 1-round SecAgg.
        \ENDFOR
        \IF{SecAgg aborts ($|\mathcal{U}_t| < t_{\mathrm{th}}$)}
            \STATE Roll back $(M^{t+1}, E_{\mathrm{srv}}^{t+1}) \gets (M^t, E_{\mathrm{srv}}^t)$ and $e_i^{t+1} \gets e_i^t$ ($\forall i$).
        \ELSE
            \STATE Survivors $i \in \mathcal{U}_t$ commit $e_i^{t+1} \gets e_i^{\mathrm{cand}}$; $j \notin \mathcal{U}_t$ keep $e_j^{t+1} \gets e_j^t$.
            \STATE Server decodes $(\overline{Y}^t, \overline{Z}^t)$, forms $\widehat{\Delta}_T^t$ by \eqref{eq:tan-recon} (zero pseudoinverse, $\kappa{=}1.0$), $S_{\mathrm{eff}}^t = M^t + \gamma E_{\mathrm{srv}}^t + \widehat{\Delta}_T^t$, and $(M^{t+1}, E_{\mathrm{srv}}^{t+1})$ by \eqref{eq:server-cache}.
        \ENDIF
    \ENDIF
\ENDFOR
\end{algorithmic}
\end{algorithm}

\end{document}